\documentclass[11pt,a4paper]{article}
\usepackage[margin=2.5cm]{geometry}
\usepackage[font=small,labelfont=bf,figurename=Fig.]{caption}
\usepackage[breakable]{tcolorbox}

\usepackage{amsmath,amssymb,amsfonts,amsthm,makeidx,graphicx}
\usepackage{txfonts}
\usepackage{helvet}
\usepackage{braket}
\usepackage{dsfont} % for double stroke font, as in \mathds
\usepackage{tikz}
\usetikzlibrary{shapes.misc,decorations.pathmorphing,patterns,calc}
\definecolor{strandred}{RGB}{225,30,30}
\definecolor{strandblue}{RGB}{0,110,235}
\definecolor{strandgreen}{RGB}{95,175,40}
\tikzset{
  strand/.style={line width=0.8pt, line cap=round, line join=round},
  prop/.style={line width=0.8pt},
  sigmaprop/.style={black, line width=0.8pt, decorate, decoration={snake, amplitude=0.6mm, segment length=2mm}},
  phiprop/.style={black, line width=0.8pt},
  blob/.style={draw, line width=0.7pt, fill=gray!20, postaction={pattern=north east lines, pattern color=black!70}},
  vtx/.style={circle, fill=black, inner sep=0pt, minimum size=3.5pt},
}
\tikzset{snake it/.style={decorate, decoration=snake}}
\tikzset{cross/.style={cross out, draw=black, minimum size=2*(#1-\pgflinewidth), inner sep=0pt, outer sep=0pt},
cross/.default={1pt}}

\usepackage[colorlinks, linkcolor=blue, citecolor=blue, urlcolor=blue]{hyperref}

\newcounter{mrwbox}

\newtcolorbox{mrwboxframe}[1]{breakable, arc=0pt, boxrule=0.6pt,
  colback=gray!6, colframe=gray!55, colbacktitle=gray!25, coltitle=black,
  fonttitle=\bfseries\small, fontupper=\footnotesize, title={#1}}
\NewDocumentEnvironment{BoxTypeA}{o m}
  {\refstepcounter{mrwbox}\IfValueT{#1}{\label{#1}}\begin{mrwboxframe}{#2}}
  {\end{mrwboxframe}}

\theoremstyle{definition}
\newtheorem{definition}{Definition}
\theoremstyle{plain}
\newtheorem{lemma}{Lemma}
\newtheorem{proposition}{Proposition}

\allowdisplaybreaks[4]

\DeclareMathOperator{\Tr}{Tr}
\DeclareMathOperator{\tr}{tr}

\newcommand{\be}{\begin{equation}}
\newcommand{\ee}{\end{equation}}
\newcommand{\ba}{\begin{equation}\begin{aligned}}
\newcommand{\ea}{\end{aligned}\end{equation}}

\newcommand{\f}{\frac}
\newcommand{\p}{\partial}
\newcommand{\la}{\langle}
\newcommand{\ra}{\rangle}
\providecommand{\texorpdfstring}[2]{#1}
\newcommand{\dd}{{\rm d}^d}
\newcommand{\rmd}{{\rm d}}
\newcommand{\id}{\mathds{1}}
\newcommand{\im}{\mathrm{i}}

\renewcommand{\a}{\alpha}
\renewcommand{\b}{\beta}

\renewcommand{\d}{\delta}
\newcommand{\eps}{\epsilon}
\newcommand{\z}{\zeta}
\renewcommand{\k}{\kappa}
\renewcommand{\l}{\lambda}
\newcommand{\m}{\mu}
\newcommand{\n}{\nu}
\renewcommand{\r}{\rho}
\newcommand{\om}{\omega}
\newcommand{\s}{\sigma}
\newcommand{\vph}{\varphi}
\newcommand{\G}{\Gamma}
\newcommand{\D}{\Delta}
\renewcommand{\L}{\Lambda}
\newcommand{\Si}{\Sigma}

\newcommand{\cB}{\mathcal{B}}
\newcommand{\cE}{\mathcal{E}}
\newcommand{\cF}{\mathcal{F}}
\newcommand{\cG}{\mathcal{G}}
\newcommand{\cH}{\mathcal{H}}
\newcommand{\cJ}{\mathcal{J}}
\newcommand{\cK}{\mathcal{K}}
\newcommand{\cN}{\mathcal{N}}
\newcommand{\cO}{\mathcal{O}}
\newcommand{\cP}{\mathcal{P}}
\newcommand{\cR}{\mathcal{R}}
\newcommand{\cS}{\mathcal{S}}
\newcommand{\cV}{\mathcal{V}}

\newcommand{\wtD}{\widetilde{\Delta}}
\newcommand{\lt}{\tilde{\lambda}}
\newcommand{\tG}{\tilde{G}}
\newcommand{\vpht}{\tilde{\varphi}}
\newcommand{\htilde}{\tilde{h}}

\newcommand{\mba}{\mathbf{a}}
\newcommand{\mbb}{\mathbf{b}}
\newcommand{\mbc}{\mathbf{c}}
\newcommand{\mbd}{\mathbf{d}}
\newcommand{\mbe}{\mathbf{e}}
\newcommand{\mbf}{\mathbf{f}}
\newcommand{\mbm}{\mathbf{m}}
\newcommand{\mbn}{\mathbf{n}}
\newcommand{\mbs}{\mathbf{s}}

\begin{document}

\title{\bf Multiscalar Field Theories at Large $N$:\\ Combinatorial, Functional and Conformal Methods
% \thanks{Invited contribution to \emph{[title of the work]}, Elsevier (to appear).}
}
\author{Dario Benedetti\\[1ex]
  {\normalsize \it  CPHT, CNRS, \'Ecole polytechnique, Institut Polytechnique de Paris, 91120 Palaiseau, France}}
\date{}
\maketitle

\begin{abstract}
The large-$N$ limit is one of the few controlled non-perturbative approximations in quantum field theory. This review presents the large-$N$ limit of Euclidean scalar field theories with quartic interactions, in vector, matrix and tensor incarnations, from the point of view of the methods that make it tractable rather than of the results obtained. We first discuss the combinatorics that selects the dominant Feynman diagrams (cactus, planar and melonic graphs). We then describe two complementary functional tools: the intermediate-field (Hubbard--Stratonovich) method for vector models, and the two-particle-irreducible (2PI) effective action, which extends to tensor models. Such tools help us in studying at large $N$ the Schwinger--Dyson and Bethe--Salpeter equations, as well as the renormalization and fixed points of vector and tensor models.
We next explain how conformal methods come into play at fixed points, through the self-consistent solution of the Schwinger--Dyson equation and the conformal partial wave expansion of the Bethe--Salpeter equation. Finally, we collect a number of oddities of the strict large-$N$ limit, namely accidental unitarity, spurious lines of fixed points, unstable conformal solutions and apparent violations of the Coleman-Mermin-Wagner-Hohenberg theorem, as cautionary tales on the need to go beyond leading order.

%\medskip\noindent\textbf{Keywords:} Large-$N$ expansion, vector models, matrix models, tensor models, melonic limit, Hubbard--Stratonovich transformation, 2PI effective action, Schwinger--Dyson equation, Bethe--Salpeter equation, renormalization group fixed points, conformal field theory, conformal partial waves
\end{abstract}

\setcounter{tocdepth}{2}
\tableofcontents
\bigskip

%%%%%%%%%%%%%%%%%%%%%%%%%%%%%%%%%%%%%%%%%%%%%%%%%%%%%%%%
\section{Introduction}\label{sec:intro}
%%%%%%%%%%%%%%%%%%%%%%%%%%%%%%%%%%%%%%%%%%%%%%%%%%%%%%%%

Strongly coupled quantum field theories are hard, and controlled approximations to them are rare. 
In this review we will consider one of the few such approximations that is neither perturbative in the coupling nor tied to a particular dimension: the large-$N$ limit, in which the number of field components is sent to infinity while a suitably rescaled coupling is held fixed.  
The main idea can be heuristically motivated with a simple intuition from the central limit theorem
of probability theory; quoting from \cite{Moshe:2003xn}:

``If the field has $N$ components, in the large-$N$ limit scalar (in the group sense)
composite fields are sums of many terms and therefore may have small fluctuations (at least if the
different terms are sufficiently uncorrelated). Therefore, if we are able to construct an effective field
theory for the scalars, integrating out the original degrees of freedom, we can solve the field theory
not only in the large $N$ limit, but also in a systematic $1/N$ expansion. On the technical level, one
notes that in vector representations the number of independent scalars is finite and independent of $N$,
unlike what happens for matrix representations. This explains why vector models have been solved
much more generally than matrix models."

In the years since \cite{Moshe:2003xn} a new class of models has emerged, which at large $N$ has infinitely many independent invariants and yet it is solvable in quite some generality: tensor models, with rank (or order) larger than two \cite{Gurau:book}.

This review follows the large-$N$ limit of scalar field theories, mostly with quartic interactions, through three classes of models (vector, matrix and tensor) and three families of methods (combinatorial, functional and conformal). We mostly restrict to scalar fields, without gauge fields or supersymmetry. The emphasis is on the methods and on how they fit together, rather than on a catalogue of results. For general reviews on large-$N$ quantum field theory, focusing on other aspects, see for example \cite{Moshe:2003xn,Coleman:1985rnk,Brezin:1994eb,Aharony:1999ti,tHooft:2002ufq,Marino:2012zq,Klebanov:2018fzb}.

\paragraph{Outline.}

Section~\ref{sec:general} defines the benchmark multiscalar model, its perturbative expansion and its renormalization, and identifies the difficulties that the large-$N$ limit is meant to overcome. Section~\ref{sec:combinatorics} analyses the combinatorics of the $N$-dependence of Feynman graphs for vector, matrix and tensor models, and identifies the dominant graphs (cactus, planar, melonic). Section~\ref{sec:HS} introduces the intermediate-field method and applies it to the $O(N)$ vector model. Section~\ref{sec:functional} presents the 2PI effective action and the Bethe--Salpeter equation, which are used to treat the vector and tensor models on the same footing and to derive the renormalization group flow of the tensor model. Section~\ref{sec:conformal} reviews the conformal methods (CFT basics, shadow transform, double-trace flows, conformal partial waves) used to extract non-perturbative CFT data. Section~\ref{sec:oddities} discusses several peculiarities of the strict large-$N$ limit, and Section~\ref{sec:conclusions} provides some conclusions and outlook.

%%%%%%%%%%%%%%%%%%%%%%%%%%%%%%%%%%%%%%%%%%%%%%%%%%%%%%%%
\section{Our benchmark: multiscalar field theory with quartic interactions}
\label{sec:general}
%%%%%%%%%%%%%%%%%%%%%%%%%%%%%%%%%%%%%%%%%%%%%%%%%%%%%%%%

All the models discussed in this article are special cases of a generic Euclidean field theory for a collection of real scalar fields
$\Phi(x) = \{ \vph_\mba(x) \}$, with $x\in\mathbb{R}^d$ and $\mba=1,\ldots,\cN$, invariant under Euclidean transformations and under the $\mathbb{Z}_2$ symmetry $\Phi(x)\to -\Phi(x)$. Further symmetries, and with them the structure of the index $\mba$, will be specified in Section~\ref{sec:combinatorics}.
Occasionally we will use the notation $\int_x = \int \dd x$ in position space, and $\int_p = \int \f{\dd p}{(2\pi)^d}$ in momentum space.

\subsection{Gaussian measure and choice of covariance}
\label{sec:Gauss}

The free theory is defined by a normalized Gaussian measure $d\m_C [\vph]$ with covariance $C_{\mba\mbb}(x,y)$, characterized by its generating function (e.g.\ \cite{Gurau:2014vwa})
\be \label{eq:Gauss-norm}
\int d\m_C [\vph]\, e^{J\cdot \vph} = e^{\frac{1}{2}J\cdot C\cdot J}\, ,
\ee
where the dot denotes integration over positions together with contraction of indices, e.g.\ $J\cdot C\cdot J = \int_{x,y} \, J_\mba(x) C_{\mba\mbb}(x,y) J_\mbb(y)$, with summation over repeated indices understood.
Taking derivatives with respect to $J$, one finds that the moments of the measure vanish for an odd number of fields, while for an even number of fields they are given by Wick's theorem, i.e.\ by the sum over all the pairings of the fields, each pair $(i,j)$ contributing a factor $C_{\mba_i\mba_j}(x_i,x_j)$.
Formally, the measure can be written as
\be \label{eq:gauss-measure}
d\m_C [\vph] = \frac{1}{\sqrt{\det C}}\, e^{-\frac{1}{2}\vph\cdot C^{-1}\cdot \vph}\, [d\vph] \, ,
\ee
with $[d\vph]$ normalized such that $\int [d\vph]\, e^{-\f12  \vph\cdot\vph}=1$. However, for some choices of covariance the inverse $C^{-1}$ might require regularization.\footnote{For example, in the long-range case introduced below one should rather write $\int_{x,y} C^{-1}(x,y) (\vph(x)-\vph(y))^2$, because of the non-integrable singularity of $C^{-1}(x,y)$ at $x=y$.}

We will only consider models whose covariance is of the form $C_{\mba\mbb}(x,y)=\d_{\mba\mbb} C(x,y)$, i.e.\ the $\cN$ fields are independent and identically distributed centered Gaussian fields, with
\be \label{eq:cov-zeta}
\tilde{C}(p) = \f{1}{p^{2\z}} \quad \Leftrightarrow  \quad C(x,y) = \f{c(\D_\vph)}{|x-y|^{2\D_\vph}} \,, \qquad c(\D)=\frac{\Gamma(\D)}{2^{d-2\D}\pi^{d/2}\Gamma(\frac{d}{2}-\D)} \,,
\qquad \D_\vph = \f{d-2\z}{2} \,,
\ee
where $\D_\vph$ is the scaling dimension of the field, and we notice that $C^{-1}$ is obtained from $C$ by $\z\to-\z$, i.e.\ by $\D_\vph\to d-\D_\vph$, a fact that will be interpreted in Section~\ref{sec:CFT} in terms of shadow operators.
The case $\z=1$, for which $C^{-1}(x,y) = -\p^2_x \d(x-y)$, defines the standard massless free field, while $0<\z<1$ defines a generalized free field (or fractional Gaussian field), for which $C^{-1}(x,y) = c(d-\D_\vph)/|x-y|^{d+2\z}$ is nonlocal (it is a fractional Laplacian).
In the interacting case, the models with $\z=1$ and $\z<1$ are also known as short-range and long-range models, respectively.
Long-range models, such as the long-range Ising model with Hamiltonian $\cH \propto \sum_{i\neq j} (\s_i-\s_j)^2/|i-j|^{d+2\z}$, have a long history in statistical physics: they exhibit spontaneous symmetry breaking even in one dimension \cite{Dyson:1968up}, they lead to universality classes with continuously varying critical exponents \cite{Fisher:1972zz,Benedetti:2020rrq,Benedetti:2024mqx,Behan:2023ile,Rong:2024vxo,Zheng:2026eti}, and they display interesting crossover phenomena \cite{Sak:1973,Brezin:2014,Behan:2017dwr,Behan:2017emf,Benedetti:2024wgx,Benedetti:2025nzp}; they also appear as boundary and defect field theories \cite{Paulos:2015jfa}, and they admit experimental realizations \cite{Defenu:2021glw}.

The interacting theory is defined formally by the partition function
\be \label{eq:Z}
 Z[J] = e^{W[J]}
=\int d\m_{C} [\vph]\, e^{-S_{\rm int}[\vph]+J\cdot\vph}\ ,
\ee
where for the interaction we will choose a local polynomial of order four in the fields. Euclidean and $\mathbb{Z}_2$ invariance restrict it to
\be \label{eq:Sint-general}
S_{\rm int}[\vph]  \, = \,  \int \dd x \, \bigg[
\frac{1}{2}\, \kappa_{\mba \mbb}\vph_{\mba}(x) \vph_{\mbb}(x) + 	\frac{1}{4!} \, \lambda_{\mba \mbb \mbc \mbd}	\vph_{\mba}(x) \vph_{\mbb}(x) \vph_{\mbc}(x) \vph_{\mbd}(x) \bigg] \, ,
\ee
with $\kappa_{\mba \mbb}$ symmetric and $\lambda_{\mba \mbb \mbc \mbd}$ completely symmetric. In the models we will consider, the symmetry group allows only one quadratic invariant, so that $\kappa_{\mba \mbb}=\k\,\d_{\mba \mbb}$.
This class of models contains many cases of physical interest \cite{Pelissetto:2000ek}, among which ferromagnetic transitions, the liquid-vapor transition, the superfluid transition of ${}^4$He, the critical behavior of polymers, frustrated magnets and structural phase transitions, as well as the long-range versions of these systems.

\subsection{Perturbation theory and the \texorpdfstring{$\eps$}{epsilon} expansion}
\label{sec:pert}

\begin{figure}[hbt]
\centering
\includegraphics{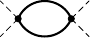}
\quad
\includegraphics{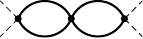}
\quad
\includegraphics{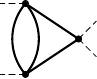}
\caption{One- and two-loop contributions to the bare expansion of the four-point function.}
\label{fig:1-2-loops}
\end{figure}

Correlation functions are obtained by derivatives of \eqref{eq:Z}: $\la \vph_{\mba_1}(x_1) \cdots \vph_{\mba_n}(x_n) \ra =  Z[0]^{-1}\, \d^n Z[J]/\d J_{\mba_1}(x_1)\cdots\d J_{\mba_n}(x_n)|_{J=0}$, the normalization by $ Z[0]$ removing vacuum diagrams, while derivatives of $W[J]$ give connected correlators.
Expanding in powers of the interaction around the Gaussian theory (at $\k=0$, the quadratic term being treated as a perturbation), and using Wick's theorem, one obtains the usual Feynman rules: a factor $\d_{\mba\mbb}C$ for each line, a factor $-\l_{\mba \mbb \mbc \mbd}\int\dd x$ for each internal four-valent vertex, a factor $-\k_{\mba \mbb}\int\dd x$ for each internal two-valent vertex, and a symmetry factor for each graph. The lowest-order contributions are shown in Fig.~\ref{fig:1-2-loops}.

Following Wilson and Fisher, we look for nontrivial fixed points of the renormalization group in a regime in which the quartic interaction is \emph{weakly relevant}, i.e.\ has dimension $\D_{\vph^4} = d-\eps$ with $\eps\ll 1$. This is achieved by setting
\be \label{eq:eps-def}
d=4-\eps \quad \text{(short-range)}\,, \qquad \text{ or }\qquad \z=\f{d+\eps}{4} \quad \text{(long-range)} \, .
\ee
Recall that operators of dimension $\D>d$, $\D<d$ and $\D=d$ are respectively irrelevant, relevant and marginal, or, in the language of perturbation theory, non-renormalizable, super-renormalizable and just-renormalizable.

At $\eps=0$ the model is marginal and exhibits logarithmic divergences. Consider a connected amputated Feynman graph $\cG$ with $V(\cG)$ four-valent vertices, $E(\cG)$ edges and $r(\cG)$ external points; for the moment assume that there are no two-valent vertices. Under a global rescaling of all momenta by a factor $t$, its amplitude scales as
\be \label{eq:power-counting}
 t^{ d \left[ E(\cG) - V (\cG)+ 1 \right] - 2\zeta E (\cG)}  =
 \begin{cases}  t^{ \left( 4 -  r(\cG) \right)   -\eps\, \left( 1 - \frac{ r(\cG)} {2} +V(\cG)\right)} & \text{(short-range)}  \, ,\\
 t^{d \left( 1 - \frac{ r(\cG)} {4} \right)  + \eps \frac{ r(\cG)} {4} -\eps\, V(\cG)} & \text{(long-range)}\, ,
\end{cases}
\ee
where we used that $L(\cG)=E(\cG) - V (\cG)+ 1$ is the number of loops and that $2E(\cG) = 4V(\cG)-r(\cG)$.
At $\eps=0$ the superficial degree of divergence does not depend on the number of vertices: two-point graphs are power divergent, four-point graphs are logarithmically divergent, and graphs with six or more external points are superficially convergent.
The power divergences can be removed by a local mass counterterm, or ignored in dimensional regularization. In the short-range case, a logarithmic divergence remains in the two-point function, requiring a wave function renormalization; in the long-range case, instead, once the power divergence is subtracted the two-point graphs are convergent, that is, \emph{there is no wave function renormalization}.\footnote{First noticed in \cite{Fisher:1972zz}, this statement has been proven rigorously for the $O(N)$ model in dimensions $d=1,2,3$ \cite{Lohmann:2017}.}
The $\k$ vertices, representing the $\vph^2$ perturbation of the critical theory, can be treated for power-counting purposes as quartic vertices with two external legs at zero momentum. Hence, in the long-range case the only superficially divergent graphs are the four-point graphs with only $\l$ vertices, and the two-point graphs with exactly one $\k$ vertex, both logarithmically divergent. The ultraviolet is naturally regularized by $\eps>0$, while the infrared requires a regulator, such as a mass, or a choice of non-exceptional external momenta.

For the purpose of renormalization, we consider the amputated one-particle-irreducible (1PI) four-point function, also known as proper vertex, which is given by a sum over Feynman diagrams that cannot be disconnected by cutting one line, and with one to four special vertices where the four amputated external legs would otherwise be attached.
At one loop, at the subtraction scale $\m$, it reads
\be \label{eq:Gamma4-1loop}
\Gamma^{(4)}_{\mba \mbb \mbc \mbd}(\l,\m,\eps) \, = \,
\lambda_{\mba \mbb \mbc \mbd}-\frac{1}{2} \big(\lambda_{\mba \mbb \mbe \mbf}\lambda_{\mbe \mbf \mbc \mbd} + \lambda_{\mba \mbc \mbe \mbf}\lambda_{\mbe \mbf \mbd \mbb}  + \lambda_{\mba \mbd \mbe \mbf}\lambda_{\mbe \mbf \mbb \mbc}  \big) \, \mu^{-\epsilon} \f{B(\eps)}{\eps}
+ O(\l^3) \, ,
\ee
with $B(0)$ finite and nonzero. Defining the dimensionless running coupling $\lt_{\mba \mbb \mbc \mbd} = \mu^{- \epsilon} \, \Gamma^{(4)}_{\mba \mbb \mbc \mbd}(\l,\m,\eps)$, its beta function, i.e.\ its scale derivative at fixed bare couplings, is
\be \label{eq:beta-general}
\beta_{\mba\mbb\mbc\mbd}(\lt) = \mu \partial_{\mu} \lt_{\mba \mbb \mbc \mbd} = -\eps \lt_{\mba\mbb\mbc\mbd} + \f{B(\eps)}{2}\, \big(\lt_{\mba \mbb \mbe \mbf}\lt_{\mbe \mbf \mbc \mbd} + \lt_{\mba \mbc \mbe \mbf}\lt_{\mbe \mbf \mbd \mbb}  + \lt_{\mba \mbd \mbe \mbf}\lt_{\mbe \mbf \mbb \mbc}  \big) \, + O(\lt^3) \, .
\ee
At $\k=0$ and $\eps=0$ the classical model is scale invariant, but the divergences introduce a scale $\m$ on which observables depend; this is the origin of anomalous dimensions.
A fixed point is a solution $\lt^\star$ of $\beta_{\mba\mbb\mbc\mbd}(\lt^\star) = 0$, at which $\m^{-\eps}\Gamma^{(4)}$ is scale invariant.
Linearizing the flow around it, $\lt_A = \lt_A^\star + \d\l_A$ (with $A$ a collective label for the couplings), we have $\m \p_\m \d\l_A = \d\l_B\, \cB^B{}_A$, with $\cB^B{}_A=\p \b_A/\p \lt_B |_{\lt=\lt^\star}$. Diagonalizing $\cB = U \Omega U^{-1}$, the eigenvalues $\omega_A$ are the critical exponents, and the scaling operators $\cO_A = (U^{-1})_A{}^B [\cO_B]$, built from the renormalized operators $[\cO_B]\sim \p S/\p \lt_B$, have dimension $\D_A = d + \omega_A$; they are relevant if $\omega_A<0$ and irrelevant if $\omega_A>0$.

This program faces several challenges. Even at small $\eps$, the fixed-point condition is a nontrivial tensor equation, so that one has to focus on specific symmetry classes of models. For any given model, the results obtained from a truncated beta function are only reliable for infinitesimal $\eps$. Finally, the number of diagrams grows factorially with the perturbative order $n$, and some individual diagrams also grow as $n!$ (renormalons), so that the series is not summable \cite{LeGuillou:1990pt}.
As we will see, in specific models, the large-$N$ limit allows one to work at finite $\eps$; moreover, the diagrams surviving at large $N$ form a family that grows only exponentially with $n$ (although the renormalon problem survives).

%%%%%%%%%%%%%%%%%%%%%%%%%%%%%%%%%%%%%%%%%%%%%%%%%%%%%%%%
\section{Combinatorics of large-\texorpdfstring{$N$}{N} limits}
\label{sec:combinatorics}
%%%%%%%%%%%%%%%%%%%%%%%%%%%%%%%%%%%%%%%%%%%%%%%%%%%%%%%%

Depending on the symmetry group $G$ of the model, and on the representation of $G$ that the scalar fields are in, the number of scalars $\cN$ will typically be a polynomial in $N$, a number associated to the size of $G$.
Below we will consider the cases of fields in the fundamental representation of $G=O(N)^q$, with $q=1,2,3$, for which we have simply $\cN=N^q$.
Other groups or representations lead to different relations, for example the antisymmetric and traceless-symmetric matrix representations of $O(N)$ give $\cN=N(N-1)/2$ and $\cN=N(N+1)/2-1$, respectively.
In all these cases, where both group and representation are taken to grow together, one talks of large-$N$ limit, using the natural label associated to the group. However, it is also possible to consider models in which the group remains fixed, while the size of the representation grows, for example the spin-$j$ representation of $G=SO(3)$ \cite{Amit:1979ev,Benedetti:2020iku}, for which $\cN=2j+1$.

General references for this section are \cite{Coleman:1985rnk,Brezin:1994eb,tHooft:2002ufq,Moshe:2003xn,Klebanov:2018fzb,Benedetti:2023mli}.
The starting observation is that the amplitudes of the general model of Section~\ref{sec:general} factorize into a Feynman integral times a tensor factor. For the proper vertex we have:
\be \label{eq:amp-factorization}
\Gamma^{(4)}_{\mba \mbb \mbc \mbd}(p_1,p_2,p_3,p_4) \, = \, - \sum_{\cG} \, T_{\mba \mbb \mbc \mbd}(-\l;\cG,\cN) \,  I_{\cG}(p_1,p_2,p_3,p_4;d) \, ,
\ee
where $T_{\mba \mbb \mbc \mbd}(\l;\cG,\cN)$ is built by contracting the copies of $\l_{\mba \mbb \mbc \mbd}$ associated to the vertices of $\cG$, leaving uncontracted only the four indices associated to the external legs, while $I_{\cG}(p_1,p_2,p_3,p_4;d)$ is the Feynman integral of $\cG$, which depends on $d$ and on the propagator. For example, at one loop, the tensor factor is the combination in parentheses in \eqref{eq:Gamma4-1loop}, while the Feynman integral is
\be
\mu^{-\epsilon} \f{B(\eps)}{\eps} =  \int \f{\dd q}{(2\pi)^d} \f{1}{q^{2\z}(p+q)^{2\z}}\Big|_{|p|=\m} \, .
\ee
The symmetries and the combinatorics of a model, and hence the structure of its large-$N$ limit, are entirely encoded in the tensor factors. Therefore, for their analysis we can even set $d=0$, i.e.\ consider the associated combinatorial (zero-dimensional) field theory, where we also set $C=1$.

%%%%%%%%%%%%%%%%%%%%%%%%%%%%%%%%%%%%%%%%%%%%%%%%%%%%%%%%
\subsection{Vector models}
\label{sec:vector}
%%%%%%%%%%%%%%%%%%%%%%%%%%%%%%%%%%%%%%%%%%%%%%%%%%%%%%%%

The simplest large-$N$ limit is obtained by demanding invariance under the orthogonal group $O(N)$, with $\cN=N$ and the fields $\vph_a$ transforming in the fundamental representation, $\vph_a \to R_{ab} \vph_b$, with $R^t R =R\, R^t=\id$.
This is the largest symmetry that can be imposed on $N$ real scalars, and its only invariant without derivatives is $\vph^2 \equiv \vph_a\vph_a$ (together with its powers). Therefore,
\be \label{eq:vector-coupling}
\k_{ab} = \k \, \d_{ab} \,, \qquad
\l_{abcd} = 2 \l \left( \d_{ab} \d_{cd} +\d_{ac} \d_{bd} + \d_{ad} \d_{bc} \right) \,,
\ee
and the interaction reads
\be \label{eq:S-ON}
S_{\rm int}[\vph]  \, = \,  \int \dd x \, \bigg[ \frac{1}{2}\, \kappa \, \vph^2 + 	\frac{1}{4} \, \lambda	\,\big(\vph^2 \big)^2 \bigg] \, .
\ee
The $O(N)$ model is the most studied multiscalar field theory, with physical applications for $N=0,1,2,3,4$ \cite{Pelissetto:2000ek}. For $N\to \infty$ it reduces to the spherical model \cite{Stanley:1968gx}, a fact that motivated Wilson to study its $1/N$ expansion \cite{Wilson:1972cf}.
The large-$N$ limit of this model has since become a standard tool in theoretical physics.

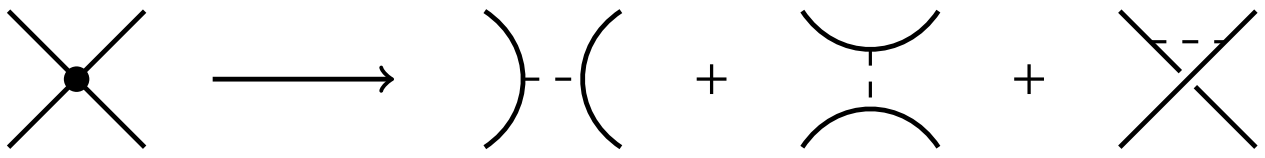
\begin{figure}[hbt]
\centering
% vertex-decomp: the O(N) quartic vertex as the sum of its three pairings;
% the dashed line keeps track of the original vertex
\begin{tikzpicture}[scale=0.75, line width=0.9pt]
  \def\a{0.6}
  % vertex
  \draw (-\a,\a) -- (\a,-\a) (\a,\a) -- (-\a,-\a);
  \fill (0,0) circle (3.2pt);
  \draw[->] (1.2,0) -- (2.8,0);
  % s-channel pairing
  \begin{scope}[shift={(4.2,0)}]
    \draw (-\a,\a) .. controls (-0.15,0.3) and (-0.15,-0.3) .. (-\a,-\a);
    \draw (\a,\a) .. controls (0.15,0.3) and (0.15,-0.3) .. (\a,-\a);
    \draw[dashed, line width=0.6pt] (-0.26,0) -- (0.26,0);
  \end{scope}
  \node at (5.6,0) {$+$};
  % t-channel pairing
  \begin{scope}[shift={(7.0,0)}]
    \draw (-\a,\a) .. controls (-0.3,0.15) and (0.3,0.15) .. (\a,\a);
    \draw (-\a,-\a) .. controls (-0.3,-0.15) and (0.3,-0.15) .. (\a,-\a);
    \draw[dashed, line width=0.6pt] (0,0.26) -- (0,-0.26);
  \end{scope}
  \node at (8.4,0) {$+$};
  % u-channel pairing (crossing)
  \begin{scope}[shift={(9.8,0)}]
    \draw (-\a,\a) -- (\a,-\a);
    \draw[white, line width=4pt] (0.18,0.18) -- (-0.18,-0.18);
    \draw (\a,\a) -- (-\a,-\a);
    \draw[dashed, line width=0.6pt] (-0.33,0.33) -- (0.33,0.33);
  \end{scope}
\end{tikzpicture}
\caption{Decomposition of the $O(N)$-invariant quartic vertex into the three pairings of its half-edges. Solid lines carry the $O(N)$ index; the dashed line keeps track of the original vertex.}
\label{fig:vertex-decomp}
\end{figure}

In order to keep track of the powers of $N$, we decompose each vertex into the three possible pairings of its four half-edges, as in Fig.~\ref{fig:vertex-decomp}, with the solid lines representing the Kronecker deltas in \eqref{eq:vector-coupling}, and adding a dashed line to remember the position of the original vertex. 
Moreover, we restrict to $d=0$, and set $\k=0$ and $C=1$.
Then $\la \vph_a \vph_b \ra_0 = \d_{ab}$, and each closed solid line (an index circuit) gives a trace of the identity, i.e.\ a factor $N$.

\begin{figure}[hbt]
\centering
\includegraphics[width=0.3\textwidth]{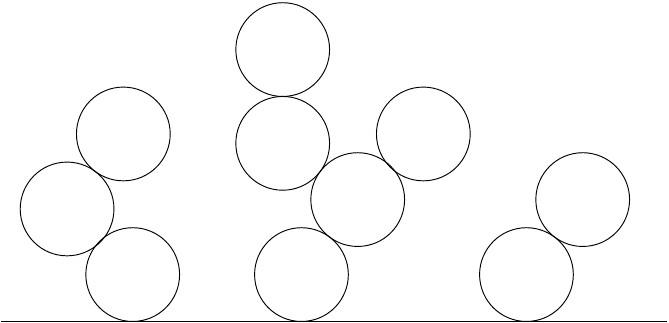}
\caption{A cactus diagram contributing to the two-point function at leading order in $1/N$ in vector models.}
\label{fig:cactus}
\end{figure}

Without a rescaling of the coupling, the powers of $N$ would be unbounded, because there can be arbitrarily many index circuits in a graph. To see how to rescale the coupling and obtain a good limit, consider the free energy $\cF=-\ln  Z[0]=-W[0]$, given by the sum over connected vacuum graphs. In each such graph, the number of index circuits minus the number of vertices is at most one.
This is best seen by contracting each circuit to a tiny circle, treated as a new type of vertex (known as \emph{loop vertex}), and treating the dashed lines as edges of a new graph $\cG^o$: denoting $\cV(\cG^o)$ and $\cE(\cG^o)$ the numbers of loop vertices and edges of the latter, we have
\be
\#\text{circuits} - \#\text{vertices} = \cV(\cG^o)-\cE(\cG^o)= 1- \omega(\cG^o) \,,
\ee
where $\omega(\cG^o)\geq 0$ is the \emph{cyclomatic number} (number of independent loops) of the new graph $\cG^o$.
We are therefore led to introduce the bare 't Hooft coupling $g =\l N$, kept finite in the $N\to\infty$ limit,  in terms of which\footnote{With $g =\l N^\a$ we would instead find $\cF = \sum_{\cG} N^{1-\omega+(1-\a)\cE} g^\cE A(\cG)$, so that either there would be no large-$N$ limit ($\a<1$), or only a finite number of diagrams would contribute at each order ($\a>1$).}
\be \label{eq:F-vector}
\cF = \sum_{\cG^o\, \text{connected}} N^{\cV-\cE} g^\cE A(\cG^o) = \sum_{\omega\in \mathbb{N}_0} N^{1-\omega} f_{\omega}(g) \,.
\ee
For $2n$-point functions we lose $n$ circuits, hence
\be
\la \vph_{a_1} \ldots \vph_{a_{2n}} \ra_{\rm c}  =  \sum_{\omega\geq 0} N^{1-\omega-n} f_{\omega,n}(g) \,.
\ee
The leading order corresponds to $\omega=0$, i.e.\ to graphs that are trees in the loop-vertex representation; in the original representation these are the \emph{cactus diagrams} of Fig.~\ref{fig:cactus}. A first glimpse of the simplicity of the vector large-$N$ limit is that the two-point function receives at leading order only mass corrections. Cactus diagrams are easily counted, as shown in Box~\ref{box:catalan}.

\begin{BoxTypeA}[box:catalan]{Box 1: Cacti, trees and Catalan numbers} 

\noindent Cacti are trees, and trees are easy to count. In the zero-dimensional $O(N)$ model, consider the expectation value $\la \vph^2 \ra\equiv N \, G(g)$. At leading order in $1/N$ it is given by the sum of cactus diagrams, which can be organized as (representing the $\vph^2$ insertion as a cross, and $G(g)$ as a blob):
\ba
N \, G(g)  &=  \vcenter{\hbox{% cactus-SDE: <phi^2> at leading order as a sum of cactus diagrams
% (the cross marks the phi^2 insertion, hatched disks are full insertions)
\begin{tikzpicture}[scale=0.42, baseline={([yshift=-0.6ex]current bounding box.center)}]
  \def\r{0.75}
  \def\b{0.3}
  \tikzset{ins/.style={cross=3pt, line width=0.8pt}}
  % left-hand side
  \draw[prop] (0,0) circle (0.9);
  \draw[blob] (0,0.9) circle (0.34);
  \draw (0,-0.9) node[ins] {};
  \node at (1.9,0) {$=$};
  % first term
  \draw[prop] (3.5,-0.15) circle (\r);
  \draw (3.5,-0.15-\r) node[ins] {};
  \node at (5.1,0) {$+$};
  % second term
  \begin{scope}[shift={(6.9,-0.6)}]
    \draw[prop] (0,0) circle (\r);
    \draw (0,-\r) node[ins] {};
    \draw[prop] (0,2*\r) circle (\r);
    \draw[blob] (0,3*\r) circle (\b);
  \end{scope}
  \node at (8.7,0) {$+$};
  % third term
  \begin{scope}[shift={(11.2,-0.6)}]
    \draw[prop] (0,0) circle (\r);
    \draw (0,-\r) node[ins] {};
    \draw[prop] (140:2*\r) circle (\r);
    \draw[prop] (40:2*\r) circle (\r);
    \draw[blob] ($(140:2*\r)+(140:\r)$) circle (\b);
    \draw[blob] ($(40:2*\r)+(40:\r)$) circle (\b);
  \end{scope}
  \node at (14.9,0) {$+\ \cdots$};
\end{tikzpicture}}} \\
& = N \, (1 - g G(g) + g^2\, G(g)^2 + \ldots ) = \f{N}{1+g\, G(g)} \,,
\ea
i.e.\ $G(g) = 1- g\, G(g)^2$. The solution with the correct perturbative expansion is
\be
G(g) = \f{-1+\sqrt{1+4\, g}}{2 g} = \sum_{n=0}^{+\infty} C_n\, (-g)^n \,, \qquad C_n=\f{1}{n+1} \binom{2n}{n}  \underset{n\to\infty}{\sim} \f{4^n}{n^{3/2}\sqrt{\pi}} \,.
\ee
$C_n$ is the $n$-th Catalan number, which, among its many appearances, counts rooted plane trees with $n$ edges, and these are essentially the cactus diagrams. Indeed, using the loop-vertex representation, the equation above can be drawn as
\[
\vcenter{\hbox{% trees-2: the cactus equation drawn as plane rooted trees
\begin{tikzpicture}[scale=0.42, baseline={([yshift=-0.6ex]current bounding box.center)}]
  \def\b{0.3}
  \tikzset{nd/.style={circle, draw, fill=white, line width=0.7pt, inner sep=0pt, minimum size=5pt}}
  % left-hand side
  \draw[prop] (0,-1.2) -- (0,0.4);
  \draw[blob] (0,0.4+\b) circle (\b);
  \node at (1.3,0) {$=$};
  % no children
  \draw[prop] (2.6,-1.2) -- (2.6,0.1);
  \node[nd] at (2.6,0.1) {};
  \node at (3.7,0) {$+$};
  % one child
  \draw[prop] (4.9,-1.2) -- (4.9,0.1) -- (4.9,1.4);
  \node[nd] at (4.9,0.1) {};
  \draw[blob] (4.9,1.4+\b) circle (\b);
  \node at (6.1,0) {$+$};
  % two children
  \draw[prop] (7.8,-1.2) -- (7.8,0.1);
  \draw[prop] (7.8,0.1) -- ++(125:1.4) coordinate (c1);
  \draw[prop] (7.8,0.1) -- ++(55:1.4) coordinate (c2);
  \node[nd] at (7.8,0.1) {};
  \draw[blob] ($(c1)+(125:\b)$) circle (\b);
  \draw[blob] ($(c2)+(55:\b)$) circle (\b);
  \node at (9.5,0) {$+$};
  % three children
  \draw[prop] (11.4,-1.2) -- (11.4,0.1);
  \draw[prop] (11.4,0.1) -- ++(145:1.4) coordinate (d1);
  \draw[prop] (11.4,0.1) -- ++(90:1.4) coordinate (d2);
  \draw[prop] (11.4,0.1) -- ++(35:1.4) coordinate (d3);
  \node[nd] at (11.4,0.1) {};
  \draw[blob] ($(d1)+(145:\b)$) circle (\b);
  \draw[blob] ($(d2)+(90:\b)$) circle (\b);
  \draw[blob] ($(d3)+(35:\b)$) circle (\b);
  \node at (13.6,0) {$+\ \cdots$};
\end{tikzpicture}}}
\]
a representation that becomes natural in the intermediate field formalism of Section~\ref{sec:HS}.
Notice that in the large-$N$ limit the series has a finite radius of convergence, the branch point singularity having moved from $g=0$ to $g=-1/4$. For the convergence properties of the full $1/N$ series, see for example \cite{Ferdinand:2022duk}.
\end{BoxTypeA}

%%%%%%%%%%%%%%%%%%%%%%%%%%%%%%%%%%%%%%%%%%%%%%%%%%%%%%%%
\subsection{Matrix models}
\label{sec:matrix}
%%%%%%%%%%%%%%%%%%%%%%%%%%%%%%%%%%%%%%%%%%%%%%%%%%%%%%%%

Consider now fields $\vph_{a_1 a_2}$ transforming in the fundamental representation of $O(N)^2$, so that $\mba=(a_1,a_2)$ and $\cN=N^2$:
\be
\vph_{a_1 a_2} \to R^{(1)}_{a_1 b_1} R^{(2)}_{a_2 b_2} \vph_{b_1 b_2} \, , \quad R^{(i)}\in O(N) \, .
\ee
The two indices are acted upon by different copies of $O(N)$, hence the matrix field is not symmetric. The invariants are the traces $\tr[(\vph \vph^t)^n] = \vph_{a_1 a_2}\vph_{b_1 a_2} \vph_{b_1 b_2} \vph_{c_1 b_2} \cdots$, together with their products and derivatives (when $d>0$). More commonly, one considers Hermitian (or anti-Hermitian) matrices in the adjoint representation of $U(N)$, because of their realization in gauge theories \cite{Aharony:1999ti}; here, we consider instead real matrices because they fit directly in our general multiscalar framework.
$O(N)^2$ invariance implies $\k_{\mba\mbb} = \k \, \d_{a_1 b_1} \, \d_{a_2 b_2}$ and
\ba
\l_{\mba\mbb\mbc\mbd} = \, &
		\frac{\l_s}{6} \big( \delta_{a_1 b_1} \delta_{c_1 d_1} ( \delta_{a_2 c_2}\delta_{b_2 d_2}+ \delta_{a_2 d_2}\delta_{b_2 c_2})\, + \,
		 \delta_{a_1 c_1} \delta_{b_1 d_1} (\delta_{a_2 b_2} \delta_{c_2 d_2} +\delta_{a_2 d_2} \delta_{c_2 b_2}) \\
		&\qquad + \,
		 \delta_{a_1 d_1} \delta_{c_1 b_1} ( \delta_{a_2 c_2}\delta_{b_2 d_2}+ \delta_{a_2 b_2}\delta_{d_2 c_2}) \big) \\
		& + \, \frac{\l_d}{3} \big( \delta_{a_1b_1} \delta_{a_2b_2} \delta_{c_1d_1} \delta_{c_2d_2} \, + \, \delta_{a_1c_1} \delta_{a_2 c_2} \delta_{b_1d_1} \delta_{b_2d_2} \,+\, \delta_{a_1d_1} \delta_{a_2 d_2} \delta_{c_1b_1} \delta_{c_2b_2}\big) \,,
\ea
so that the action is
\be
S_{\rm int}[\vph]  \, = \,  \int \dd x \, \bigg[ \frac{1}{2}\, \kappa \, \tr[\vph \vph^t] + 	\frac{\l_s}{4!} \, \tr[(\vph \vph^t)^2] + 	\frac{\l_d}{4!} \, (\tr[\vph \vph^t])^2 \bigg] \, .
\ee
As before, we restrict to $d=0$, and set $\k=0$ and $C=1$.

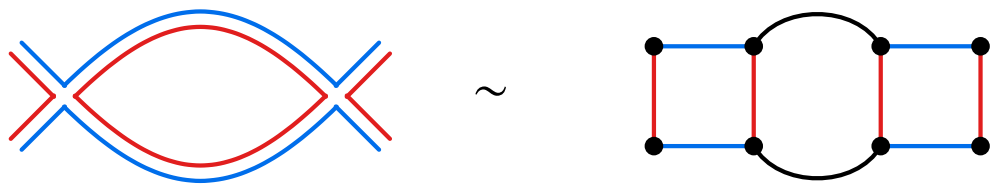
\begin{figure}[hbt]
\centering
% matrix-1loop -- generated by make_ribbons.py (edit the script, not this file)
% one-loop four-point diagram: stranded ~ colored
\begin{tikzpicture}[scale=0.6]
  \draw[strand, strandred]  (-1.614,-0.007) --  (-2.090,0.470);
  \draw[strand, strandblue]  (-1.493,0.114) -- (-1.970,0.590);
  \draw[strand, strandblue]  (-1.493,-0.114) -- (-1.970,-0.590);
  \draw[strand, strandred] (-1.614,0.007) --  (-2.090,-0.470);
  \draw[strand, strandblue] (1.493,0.114) -- (1.970,0.590);
  \draw[strand, strandred]  (1.614,-0.007) -- (2.090,0.470);
  \draw[strand, strandred] (1.614,0.007) -- (2.090,-0.470);
  \draw[strand, strandblue] (1.493,-0.114) -- (1.970,-0.590);
  \draw[strand, strandblue] (-1.499,0.119) -- (-1.503,0.116) -- (-1.447,0.171) -- (-1.391,0.223) -- (-1.336,0.274) -- (-1.281,0.323) -- (-1.227,0.370) -- (-1.173,0.415) -- (-1.120,0.459) -- (-1.067,0.500) -- (-1.014,0.540) -- (-0.962,0.578) -- (-0.910,0.614) -- (-0.858,0.648) -- (-0.807,0.680) -- (-0.755,0.710) -- (-0.704,0.739) -- (-0.654,0.765) -- (-0.603,0.790) -- (-0.552,0.812) -- (-0.502,0.833) -- (-0.452,0.852) -- (-0.401,0.869) -- (-0.351,0.884) -- (-0.301,0.897) -- (-0.251,0.908) -- (-0.201,0.917) -- (-0.150,0.924) -- (-0.100,0.929) -- (-0.050,0.933) -- (-0.000,0.934) -- (0.050,0.933) -- (0.100,0.929) -- (0.150,0.924) -- (0.201,0.917) -- (0.251,0.908) -- (0.301,0.897) -- (0.351,0.884) -- (0.401,0.869) -- (0.452,0.852) -- (0.502,0.833) -- (0.552,0.812) -- (0.603,0.790) -- (0.654,0.765) -- (0.704,0.739) -- (0.755,0.710) -- (0.807,0.680) -- (0.858,0.648) -- (0.910,0.614) -- (0.962,0.578) -- (1.014,0.540) -- (1.067,0.500) -- (1.120,0.459) -- (1.173,0.415) -- (1.227,0.370) -- (1.281,0.323) -- (1.336,0.274) -- (1.391,0.223) -- (1.447,0.171) -- (1.503,0.116) -- (1.499,0.119);
  \draw[strand, strandred] (-1.378,0.000) -- (-1.384,-0.005) -- (-1.329,0.048) -- (-1.275,0.099) -- (-1.222,0.148) -- (-1.169,0.195) -- (-1.116,0.241) -- (-1.065,0.284) -- (-1.014,0.326) -- (-0.963,0.365) -- (-0.913,0.403) -- (-0.864,0.439) -- (-0.815,0.473) -- (-0.766,0.505) -- (-0.718,0.535) -- (-0.671,0.563) -- (-0.624,0.589) -- (-0.577,0.613) -- (-0.531,0.636) -- (-0.485,0.656) -- (-0.440,0.675) -- (-0.395,0.692) -- (-0.350,0.707) -- (-0.305,0.720) -- (-0.261,0.732) -- (-0.217,0.742) -- (-0.174,0.750) -- (-0.130,0.756) -- (-0.087,0.760) -- (-0.043,0.763) -- (0.000,0.764) -- (0.043,0.763) -- (0.087,0.760) -- (0.130,0.756) -- (0.174,0.750) -- (0.217,0.742) -- (0.261,0.732) -- (0.305,0.720) -- (0.350,0.707) -- (0.395,0.692) -- (0.440,0.675) -- (0.485,0.656) -- (0.531,0.636) -- (0.577,0.613) -- (0.624,0.589) -- (0.671,0.563) -- (0.718,0.535) -- (0.766,0.505) -- (0.815,0.473) -- (0.864,0.439) -- (0.913,0.403) -- (0.963,0.365) -- (1.014,0.326) -- (1.065,0.284) -- (1.116,0.241) -- (1.169,0.195) -- (1.222,0.148) -- (1.275,0.099) -- (1.329,0.048) -- (1.384,-0.005) -- (1.378,0.000);
  \draw[strand, strandred] (-1.378,0.000) -- (-1.384,0.005) -- (-1.329,-0.048) -- (-1.275,-0.099) -- (-1.222,-0.148) -- (-1.169,-0.195) -- (-1.116,-0.241) -- (-1.065,-0.284) -- (-1.014,-0.326) -- (-0.963,-0.365) -- (-0.913,-0.403) -- (-0.864,-0.439) -- (-0.815,-0.473) -- (-0.766,-0.505) -- (-0.718,-0.535) -- (-0.671,-0.563) -- (-0.624,-0.589) -- (-0.577,-0.613) -- (-0.531,-0.636) -- (-0.485,-0.656) -- (-0.440,-0.675) -- (-0.395,-0.692) -- (-0.350,-0.707) -- (-0.305,-0.720) -- (-0.261,-0.732) -- (-0.217,-0.742) -- (-0.174,-0.750) -- (-0.130,-0.756) -- (-0.087,-0.760) -- (-0.043,-0.763) -- (0.000,-0.764) -- (0.043,-0.763) -- (0.087,-0.760) -- (0.130,-0.756) -- (0.174,-0.750) -- (0.217,-0.742) -- (0.261,-0.732) -- (0.305,-0.720) -- (0.350,-0.707) -- (0.395,-0.692) -- (0.440,-0.675) -- (0.485,-0.656) -- (0.531,-0.636) -- (0.577,-0.613) -- (0.624,-0.589) -- (0.671,-0.563) -- (0.718,-0.535) -- (0.766,-0.505) -- (0.815,-0.473) -- (0.864,-0.439) -- (0.913,-0.403) -- (0.963,-0.365) -- (1.014,-0.326) -- (1.065,-0.284) -- (1.116,-0.241) -- (1.169,-0.195) -- (1.222,-0.148) -- (1.275,-0.099) -- (1.329,-0.048) -- (1.384,0.005) -- (1.378,0.000);
  \draw[strand, strandblue] (-1.499,-0.119) -- (-1.503,-0.116) -- (-1.447,-0.171) -- (-1.391,-0.223) -- (-1.336,-0.274) -- (-1.281,-0.323) -- (-1.227,-0.370) -- (-1.173,-0.415) -- (-1.120,-0.459) -- (-1.067,-0.500) -- (-1.014,-0.540) -- (-0.962,-0.578) -- (-0.910,-0.614) -- (-0.858,-0.648) -- (-0.807,-0.680) -- (-0.755,-0.710) -- (-0.704,-0.739) -- (-0.654,-0.765) -- (-0.603,-0.790) -- (-0.552,-0.812) -- (-0.502,-0.833) -- (-0.452,-0.852) -- (-0.401,-0.869) -- (-0.351,-0.884) -- (-0.301,-0.897) -- (-0.251,-0.908) -- (-0.201,-0.917) -- (-0.150,-0.924) -- (-0.100,-0.929) -- (-0.050,-0.933) -- (-0.000,-0.934) -- (0.050,-0.933) -- (0.100,-0.929) -- (0.150,-0.924) -- (0.201,-0.917) -- (0.251,-0.908) -- (0.301,-0.897) -- (0.351,-0.884) -- (0.401,-0.869) -- (0.452,-0.852) -- (0.502,-0.833) -- (0.552,-0.812) -- (0.603,-0.790) -- (0.654,-0.765) -- (0.704,-0.739) -- (0.755,-0.710) -- (0.807,-0.680) -- (0.858,-0.648) -- (0.910,-0.614) -- (0.962,-0.578) -- (1.014,-0.540) -- (1.067,-0.500) -- (1.120,-0.459) -- (1.173,-0.415) -- (1.227,-0.370) -- (1.281,-0.323) -- (1.336,-0.274) -- (1.391,-0.223) -- (1.447,-0.171) -- (1.503,-0.116) -- (1.499,-0.119);
  \node at (3.2,0) {$\sim$};
  \begin{scope}[shift={(5.0,0)}]
  \coordinate (a1) at (0,0.55); \coordinate (a2) at (1.1,0.55);
  \coordinate (a3) at (0,-0.55); \coordinate (a4) at (1.1,-0.55);
  \coordinate (b1) at (2.5,0.55); \coordinate (b2) at (3.6,0.55);
  \coordinate (b3) at (2.5,-0.55); \coordinate (b4) at (3.6,-0.55);
  \draw[strand, strandblue] (a1) -- (a2) (a3) -- (a4) (b1) -- (b2) (b3) -- (b4);
  \draw[strand, strandred] (a1) -- (a3) (a2) -- (a4) (b1) -- (b3) (b2) -- (b4);
  \draw[prop] (a2) to[out=60, in=120] (b1);
  \draw[prop] (a4) to[out=-60, in=-120] (b3);
  \node[vtx] at (a1) {};
  \node[vtx] at (a2) {};
  \node[vtx] at (a3) {};
  \node[vtx] at (a4) {};
  \node[vtx] at (b1) {};
  \node[vtx] at (b2) {};
  \node[vtx] at (b3) {};
  \node[vtx] at (b4) {};
  \end{scope}
\end{tikzpicture}
\caption{The one-loop four-point diagram of the matrix model with single-trace vertices, in the stranded or fatgraph (left) and 3-colored (right) representations.}
\label{fig:matrix-1loop}
\end{figure}

We can use two equivalent graphical representations for the propagator and the single-trace and double-trace vertices. These are represented as
\[
\la  \vph_{a_1 a_2} \vph_{b_1 b_2} \ra_0 =  \d_{a_1 b_1} \d_{a_2 b_2}
= \, \vcenter{\hbox{% matrix-propag: propagator of the O(N)^2 model in the stranded representation
\begin{tikzpicture}[scale=0.5, baseline={([yshift=-0.6ex]current bounding box.center)}]
  \node[vtx] at (-4,0) {};
  \node[vtx] at (-2,0) {};
  \draw[strand] (-4,0) -- (-2,0);
  \node at (-1,0) {$\sim$};
  \draw[strand, strandblue] (0,0.14) -- (2,0.14);
  \draw[strand, strandred] (0,-0.14) -- (2,-0.14);
\end{tikzpicture}}}\,,
\qquad
\tr[(\vph \vph^t)^2]
= \, \vcenter{\hbox{% matrix-vertex-s: single-trace vertex tr[(phi phi^t)^2], colored ~ stranded
\begin{tikzpicture}[scale=0.5, baseline={([yshift=-0.6ex]current bounding box.center)}]
  \coordinate (tl) at (-0.8,0.8); \coordinate (tr) at (0.8,0.8);
  \coordinate (bl) at (-0.8,-0.8); \coordinate (br) at (0.8,-0.8);
  \draw[strand, strandblue] (tl) -- (tr) (bl) -- (br);
  \draw[strand, strandred] (tl) -- (bl) (tr) -- (br);
  \foreach \c in {tl,tr,bl,br} \node[vtx] at (\c) {};
  \node at (2.1,0) {$\sim$};
  \begin{scope}[shift={(4.2,0)}]
    \def\s{0.2}   % corner offset (strand spacing times sqrt 2)
    \draw[strand, strandblue] (-1,1+\s) -- (0,\s) -- (1,1+\s);
    \draw[strand, strandblue] (-1,-1-\s) -- (0,-\s) -- (1,-1-\s);
    \draw[strand, strandred] (-1-\s,1) -- (-\s,0) -- (-1-\s,-1);
    \draw[strand, strandred] (1+\s,1) -- (\s,0) -- (1+\s,-1);
  \end{scope}
\end{tikzpicture}}} \,,
\]
\[
(\tr[\vph \vph^t])^2
= \, \vcenter{\hbox{% matrix-vertex-d: double-trace vertex (tr[phi phi^t])^2, colored ~ stranded
\begin{tikzpicture}[scale=0.5, baseline={([yshift=-0.6ex]current bounding box.center)}]
  \foreach \y in {0.6,-0.6} {
    \coordinate (l) at (-0.9,\y); \coordinate (r) at (0.9,\y);
    \draw[strand, strandblue] (l) to[out=60, in=120] (r);
    \draw[strand, strandred] (l) to[out=-60, in=-120] (r);
    \node[vtx] at (l) {}; \node[vtx] at (r) {};
  }
  \node at (2.1,0) {$\sim$};
  \begin{scope}[shift={(3.2,0)}]
    \foreach \y in {0.6,-0.6} {
      \draw[strand, strandblue] (0,\y+0.14) -- (2.2,\y+0.14);
      \draw[strand, strandred] (0,\y-0.14) -- (2.2,\y-0.14);
    }
  \end{scope}
\end{tikzpicture}}} \,,
\]
where in both representations the two indices in a vertex are associated to two colors (red and blue), while for the propagator the first representation uses a black line. 
After performing the perturbative expansion and Wick contractions, we end up with Feynman graphs having the structure of 3-colored graphs in the first representation, and of 2-colored  stranded graphs (also known as fatgraphs or ribbon graphs) in the second.
The faces of a fatgraph are then the cycles alternating propagators (black) and edges of color $i\in\{1,2\}$ in the corresponding 3-colored graph, as in the one-loop example of Fig.~\ref{fig:matrix-1loop}.
As each face contributes a factor $N$, we are again forced to rescale the couplings.

\begin{figure}[hbt]
\centering
$\vcenter{\hbox{% matrix-8-planar -- generated by make_ribbons.py (edit the script, not this file)
% planar figure-eight: colored ~ stranded
\begin{tikzpicture}[scale=0.55]
  \begin{scope}[shift={(-3.2,0)}]
  \coordinate (tl) at (-0.550,0.550); \coordinate (tr) at (0.550,0.550);
  \coordinate (bl) at (-0.550,-0.550); \coordinate (br) at (0.550,-0.550);
  \draw[strand, strandblue] (tl) -- (tr) (bl) -- (br);
  \draw[strand, strandred] (tl) -- (bl) (tr) -- (br);
  \draw[prop] (tl) .. controls +(-0.5,1.2) and +(0.5,1.2) .. (tr);
  \draw[prop] (bl) .. controls +(-0.5,-1.2) and +(0.5,-1.2) .. (br);
  \node[vtx] at (tl) {};
  \node[vtx] at (tr) {};
  \node[vtx] at (bl) {};
  \node[vtx] at (br) {};
  \end{scope}
  \node at (-1.5,0) {$\sim$};
  \draw[strand, strandblue] (0.000,0.127) -- (0.012,0.134) -- (0.076,0.206) -- (0.133,0.275) -- (0.183,0.340) -- (0.226,0.403) -- (0.262,0.462) -- (0.293,0.519) -- (0.317,0.572) -- (0.336,0.622) -- (0.350,0.669) -- (0.359,0.712) -- (0.363,0.752) -- (0.364,0.789) -- (0.361,0.823) -- (0.355,0.855) -- (0.346,0.883) -- (0.335,0.909) -- (0.321,0.934) -- (0.304,0.956) -- (0.286,0.977) -- (0.264,0.996) -- (0.241,1.013) -- (0.216,1.029) -- (0.189,1.043) -- (0.160,1.054) -- (0.130,1.064) -- (0.098,1.072) -- (0.066,1.077) -- (0.033,1.081) -- (-0.000,1.082) -- (-0.033,1.081) -- (-0.066,1.077) -- (-0.098,1.072) -- (-0.130,1.064) -- (-0.160,1.054) -- (-0.189,1.043) -- (-0.216,1.029) -- (-0.241,1.013) -- (-0.264,0.996) -- (-0.286,0.977) -- (-0.304,0.956) -- (-0.321,0.934) -- (-0.335,0.909) -- (-0.346,0.883) -- (-0.355,0.855) -- (-0.361,0.823) -- (-0.364,0.789) -- (-0.363,0.752) -- (-0.359,0.712) -- (-0.350,0.669) -- (-0.336,0.622) -- (-0.317,0.572) -- (-0.293,0.519) -- (-0.262,0.462) -- (-0.226,0.403) -- (-0.183,0.340) -- (-0.133,0.275) -- (-0.076,0.206) -- (-0.012,0.134) -- (0.000,0.127);
  \draw[strand, strandred] (0.114,-0.000) -- (0.136,0.018) -- (0.205,0.095) -- (0.266,0.169) -- (0.321,0.241) -- (0.368,0.310) -- (0.410,0.378) -- (0.445,0.443) -- (0.474,0.506) -- (0.497,0.568) -- (0.515,0.628) -- (0.526,0.685) -- (0.533,0.741) -- (0.534,0.795) -- (0.529,0.846) -- (0.520,0.896) -- (0.506,0.942) -- (0.487,0.986) -- (0.463,1.026) -- (0.436,1.063) -- (0.406,1.097) -- (0.373,1.127) -- (0.337,1.154) -- (0.299,1.177) -- (0.259,1.197) -- (0.218,1.214) -- (0.176,1.228) -- (0.133,1.238) -- (0.089,1.246) -- (0.045,1.250) -- (0.000,1.252) -- (-0.045,1.250) -- (-0.089,1.246) -- (-0.133,1.238) -- (-0.176,1.228) -- (-0.218,1.214) -- (-0.259,1.197) -- (-0.299,1.177) -- (-0.337,1.154) -- (-0.373,1.127) -- (-0.406,1.097) -- (-0.436,1.063) -- (-0.463,1.026) -- (-0.487,0.986) -- (-0.506,0.942) -- (-0.520,0.896) -- (-0.529,0.846) -- (-0.534,0.795) -- (-0.533,0.741) -- (-0.526,0.685) -- (-0.515,0.628) -- (-0.497,0.568) -- (-0.474,0.506) -- (-0.445,0.443) -- (-0.410,0.378) -- (-0.368,0.310) -- (-0.321,0.241) -- (-0.266,0.169) -- (-0.205,0.095) -- (-0.136,0.018) -- (-0.114,0.000);
  \draw[strand, strandred] (0.114,-0.000) -- (0.136,-0.018) -- (0.205,-0.095) -- (0.266,-0.169) -- (0.321,-0.241) -- (0.368,-0.310) -- (0.410,-0.378) -- (0.445,-0.443) -- (0.474,-0.506) -- (0.497,-0.568) -- (0.515,-0.628) -- (0.526,-0.685) -- (0.533,-0.741) -- (0.534,-0.795) -- (0.529,-0.846) -- (0.520,-0.896) -- (0.506,-0.942) -- (0.487,-0.986) -- (0.463,-1.026) -- (0.436,-1.063) -- (0.406,-1.097) -- (0.373,-1.127) -- (0.337,-1.154) -- (0.299,-1.177) -- (0.259,-1.197) -- (0.218,-1.214) -- (0.176,-1.228) -- (0.133,-1.238) -- (0.089,-1.246) -- (0.045,-1.250) -- (0.000,-1.252) -- (-0.045,-1.250) -- (-0.089,-1.246) -- (-0.133,-1.238) -- (-0.176,-1.228) -- (-0.218,-1.214) -- (-0.259,-1.197) -- (-0.299,-1.177) -- (-0.337,-1.154) -- (-0.373,-1.127) -- (-0.406,-1.097) -- (-0.436,-1.063) -- (-0.463,-1.026) -- (-0.487,-0.986) -- (-0.506,-0.942) -- (-0.520,-0.896) -- (-0.529,-0.846) -- (-0.534,-0.795) -- (-0.533,-0.741) -- (-0.526,-0.685) -- (-0.515,-0.628) -- (-0.497,-0.568) -- (-0.474,-0.506) -- (-0.445,-0.443) -- (-0.410,-0.378) -- (-0.368,-0.310) -- (-0.321,-0.241) -- (-0.266,-0.169) -- (-0.205,-0.095) -- (-0.136,-0.018) -- (-0.114,0.000);
  \draw[strand, strandblue] (0.000,-0.127) -- (0.012,-0.134) -- (0.076,-0.206) -- (0.133,-0.275) -- (0.183,-0.340) -- (0.226,-0.403) -- (0.262,-0.462) -- (0.293,-0.519) -- (0.317,-0.572) -- (0.336,-0.622) -- (0.350,-0.669) -- (0.359,-0.712) -- (0.363,-0.752) -- (0.364,-0.789) -- (0.361,-0.823) -- (0.355,-0.855) -- (0.346,-0.883) -- (0.335,-0.909) -- (0.321,-0.934) -- (0.304,-0.956) -- (0.286,-0.977) -- (0.264,-0.996) -- (0.241,-1.013) -- (0.216,-1.029) -- (0.189,-1.043) -- (0.160,-1.054) -- (0.130,-1.064) -- (0.098,-1.072) -- (0.066,-1.077) -- (0.033,-1.081) -- (-0.000,-1.082) -- (-0.033,-1.081) -- (-0.066,-1.077) -- (-0.098,-1.072) -- (-0.130,-1.064) -- (-0.160,-1.054) -- (-0.189,-1.043) -- (-0.216,-1.029) -- (-0.241,-1.013) -- (-0.264,-0.996) -- (-0.286,-0.977) -- (-0.304,-0.956) -- (-0.321,-0.934) -- (-0.335,-0.909) -- (-0.346,-0.883) -- (-0.355,-0.855) -- (-0.361,-0.823) -- (-0.364,-0.789) -- (-0.363,-0.752) -- (-0.359,-0.712) -- (-0.350,-0.669) -- (-0.336,-0.622) -- (-0.317,-0.572) -- (-0.293,-0.519) -- (-0.262,-0.462) -- (-0.226,-0.403) -- (-0.183,-0.340) -- (-0.133,-0.275) -- (-0.076,-0.206) -- (-0.012,-0.134) -- (0.000,-0.127);
\end{tikzpicture}}}
$
\hspace{0.2\textwidth}
$\vcenter{\hbox{\input{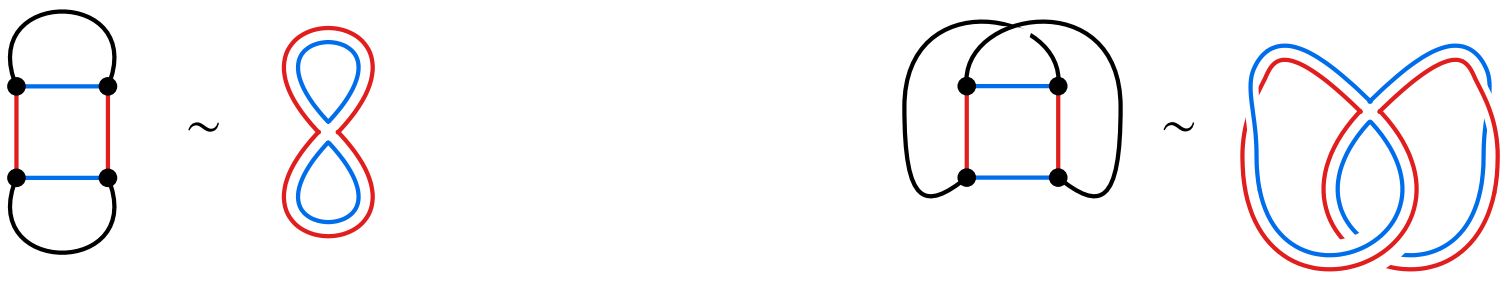}}}
$
\caption{Left: a planar vacuum diagram, in the 3-colored and stranded representations ($F=3$, hence $V-E+F=2$ and $h=0$), which can be drawn on the sphere. Right: a non-planar diagram, whose two ribbons are twisted ($F=2$, hence $V-E+F=1$ and $h=1/2$), which can be drawn on the real projective plane $\mathbb{RP}^2$.}
\label{fig:planar}
\end{figure}

Anticipating the good scaling, we introduce the 't\,Hooft couplings $g_s=N\l_s$ and $g_d=N^2\l_d$. As the double-trace interaction leads to a vector-like combinatorics, we set for the moment $g_d=0$. After rescaling $\vph\to \sqrt{N}\vph$, the zero-dimensional partition function reads
\be
 Z[0] = \int [d\vph] \, e^{-N \big(\frac{1}{2} \, \tr[\vph \vph^t] + 	\frac{g_s}{4!} \, \tr[(\vph \vph^t)^2]\big) } \,,
\ee
so that each propagator brings a factor $1/N$, each vertex a factor $N$ and each face a factor $N$. 
Therefore, we find the celebrated genus expansion \cite{tHooft:1973alw}
\be \label{eq:F-matrix}
\cF = \sum_{\cG\, \text{connected}} N^{V-E+F} g_s^V A(\cG) = \sum_{h\in \tfrac{1}{2}\mathbb{N}_0} N^{2-2h} f_{h}(g_s) \,,
\ee
where $V-E+F=2-2h$ is the Euler characteristic of the surface on which the ribbon graph is embedded. Since the $O(N)^2$ model generates also non-orientable surfaces, the non-orientable genus $k=2h$ can take any value in $\mathbb{N}_0$.
The leading order ($h=0$) is given by the \emph{planar} diagrams, i.e.\ those that can be drawn on the sphere $S^2$; two examples at the same perturbative order, one planar and one non-planar, are shown in Fig.~\ref{fig:planar}. With $g_d\neq 0$, the leading order includes also cactus-like combinations of planar diagrams joined at double-trace vertices, which can then be associated to nodal surfaces \cite{Eynard:2016counting}.

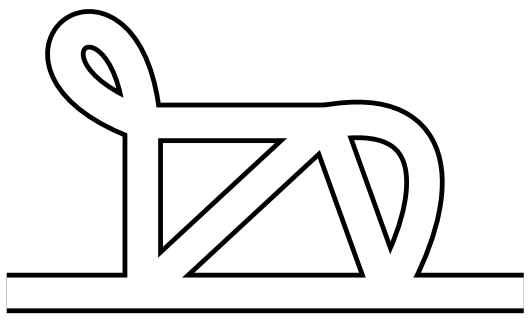
\begin{figure}[hbt]
\centering
% matrix-2pt-planar: a generic planar two-point ribbon graph.
% Each ribbon is drawn as a thick black stroke covered by a slightly thinner
% white one, so that ribbons merge cleanly at the vertices.
\begin{tikzpicture}[scale=0.45]
  \useasboundingbox (-0.1,-0.35) rectangle (7.7,4.0);
  \coordinate (v1) at (2,0);   \coordinate (v2) at (5.6,0);
  \coordinate (u1) at (2,2.5); \coordinate (u2) at (4.7,2.5);
  \foreach \col/\wid in {black/7.6pt, white/5.8pt} {
    \begin{scope}[draw=\col, line width=\wid, line cap=butt, line join=round]
      \draw (0,0) -- (v1) -- (v2) -- (7.6,0);          % external line and base
      \draw (v1) -- (u1) -- (u2) -- (v2);
      \draw (v1) -- (u2);
      \draw (v2) .. controls +(60:1.6) and +(10:1.8) .. (u2);
      \draw (u1) .. controls +(160:2.6) and +(95:2.6) .. (u1);   % tadpole loop
    \end{scope}
  }
\end{tikzpicture}
\caption{A generic planar two-point diagram.}
\label{fig:matrix-2pt-planar}
\end{figure}

Planar diagrams have been counted by various methods, and their number grows only exponentially with the loop order, so that the planar series has a finite radius of convergence. In $d=0$, analytic summation is possible in many models (by reduction to eigenvalues, saddle-point methods, etc.), leading to a beautiful development of the subject which we will not cover here; see for example \cite{Eynard:2016counting} and references therein. For $d>0$, however, the Feynman integrals of generic planar diagrams, such as the one in Fig.~\ref{fig:matrix-2pt-planar}, are very complicated, and the planar limit cannot be solved in closed form in general.

%%%%%%%%%%%%%%%%%%%%%%%%%%%%%%%%%%%%%%%%%%%%%%%%%%%%%%%%
\subsection{Tensor models}
\label{sec:tensor}
%%%%%%%%%%%%%%%%%%%%%%%%%%%%%%%%%%%%%%%%%%%%%%%%%%%%%%%%

\begin{figure}[hbt]
 \centering
 \includegraphics[width=9cm]{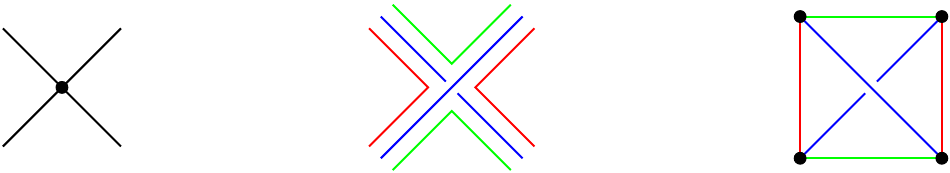}
 \caption{The tetrahedral vertex in three different representations; from left to right: the standard Feynman diagram representation, the stranded representation, and the 3-colored graph representation. In the last two, the colors label the different indices of a tensor.} \label{fig:tensorVertex}
 \end{figure}

Going up with the order (or rank) of the tensor, one might expect things to get worse. Surprisingly, in some respects they get easier.
For simplicity we restrict to tensors of order three; higher-order tensors can be treated similarly, and they do not introduce new large-$N$ classes.
Let $\vph_{a_1 a_2 a_3}$ transform in the fundamental representation of $O(N)^3$, so that $\mba=(a_1,a_2,a_3)$ and $\cN=N^3$:
\be
\vph_{a_1 a_2 a_3} \to R^{(1)}_{a_1 b_1} R^{(2)}_{a_2 b_2}R^{(3)}_{a_3 b_3} \vph_{b_1 b_2 b_3} \, , \quad R^{(i)}\in O(N) \, .
\ee
As in the matrix case, the indices are distinguished by the action of different copies of $O(N)$, so that the tensor field is not invariant under permutation of its indices.
There is still a unique quadratic invariant, but there are five quartic ones, reduced to three if we impose a symmetry of the model under permutations of the three indices (colors).
Writing them explicitly is tedious, and so is the corresponding expression of $\l_{\mba\mbb\mbc\mbd}$; it is convenient to use instead a graphical representation, in which the interaction reads
\be \label{eq:int-action-graph}
\begin{split}
S_{\rm int}[\vph] = & \int \dd x  \left(\f{\k}{2} \,\vcenter{\hbox{\includegraphics[width=1.15cm]{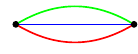}}}
+ \f{\l_t}{4 N^{3/2}} \,\vcenter{\hbox{\includegraphics[width=1.15cm]{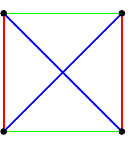}}}  
%\right.\\ &\qquad\left.  
+ \f{\l_p}{12 N^2}  \sum_{\substack{\text{color}\\ \text{permutations}}} \vcenter{\hbox{\includegraphics[width=1.15cm]{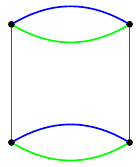}}}
 +\f{\l_d}{4 N^3} \, \vcenter{\hbox{\includegraphics[width=1.15cm]{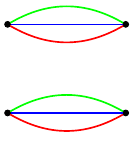}}}\right)\,,
\end{split}
\ee
where we have already introduced the scaling in $N$ that is appropriate to the large-$N$ limit \cite{Carrozza:2015adg}.
Each tensor is represented by a vertex and each contraction of two indices of the same color $i\in\{1,2,3\}$ by an edge of color $i$ (red, green, blue in our drawing). 
Therefore, each invariant interaction term is represented by a 3-colored graph, often also called bubble.
The first invariant is the mass term, and the second is the \emph{tetrahedron},
\be \label{eq:I-tetr}
\vcenter{\hbox{\includegraphics[width=1.15cm]{figures/tetrahedron-scalar.pdf}}} = \vph_{a_1 a_2 a_3} \vph_{a_1 b_2 b_3}  \vph_{b_1 a_2 b_3} \vph_{b_1 b_2 a_3} \,,
\ee
the only connected invariant of order four in which each pair of tensors shares exactly one index. The third and fourth invariants are known as \emph{pillow} and \emph{double-trace}, respectively. There are actually three pillow invariants, distinguished by the color of the vertical edges: summing over the color permutations with the same coupling $\l_p$ (and dividing by a factor three for convenience) enforces the color symmetry.
In analogy with the matrix case, invariants made of one or several connected components are referred to as single-trace or multi-trace, respectively.
The tetrahedral vertex is shown in different representations in Fig.~\ref{fig:tensorVertex}.

\begin{figure}[hbt]
\centering
\includegraphics[width=0.5\textwidth]{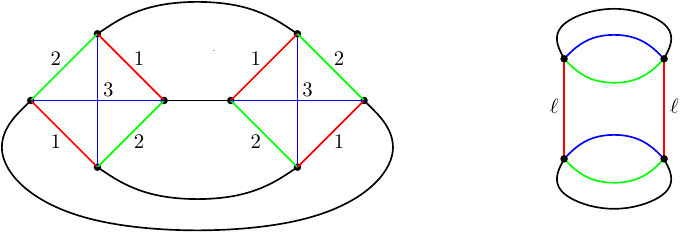}
\caption{Two vacuum 4-colored graphs, with propagators drawn in black. The left one, built on two tetrahedral bubbles, is the fundamental melon.}
\label{fig:fund-melon}
\end{figure}

\begin{figure}[hbt]
\centering
\includegraphics[width=0.3\textwidth]{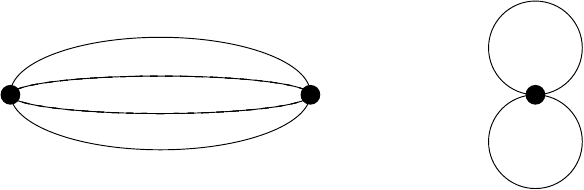}
\caption{The ordinary Feynman diagrams obtained from the 4-colored graphs of Fig.~\ref{fig:fund-melon} by shrinking the interaction bubbles to points.}
\label{fig:shrink}
\end{figure}

We restrict once more to  $d=0$. The free propagator is
\[
\la  \vph_{a_1 a_2 a_3} \vph_{b_1 b_2 b_3} \ra_0 = \d_{a_1 b_1} \d_{a_2 b_2} \d_{a_3 b_3}
= \, \vcenter{\hbox{% tensor-propag: propagator of the O(N)^3 model in the stranded representation
\begin{tikzpicture}[scale=0.5, baseline={([yshift=-0.6ex]current bounding box.center)}]
  \node[vtx] at (-4,0) {};
  \node[vtx] at (-2,0) {};
  \draw[strand] (-4,0) -- (-2,0);
  \node at (-1,0) {$\sim$};
  \draw[strand, strandblue] (0,0) -- (2,0);
  \draw[strand, strandgreen] (0,0.2) -- (2,0.2);
  \draw[strand, strandred] (0,-0.2) -- (2,-0.2);
\end{tikzpicture}}} \, .
\]
Representing each Wick contraction by a black edge (of color 0), the perturbative expansion of the interacting theory leads to \emph{4-colored graphs}, as in Fig.~\ref{fig:fund-melon}, or stranded graphs, which are more clumsy to draw. The colored graphs are the convenient objects for keeping track of the powers of $N$, and thus for identifying the graphs dominating at large $N$, because each face, i.e.\ each cycle of alternating colors $0$ and $i\in \{1,2,3\}$, gives a factor $N$. Ordinary Feynman diagrams, needed for the evaluation of Feynman integrals in $d>0$, are recovered by shrinking each interaction bubble to a point, as in Fig.~\ref{fig:shrink}.

\begin{figure}[hbt]
\centering
\includegraphics[width=0.6\textwidth]{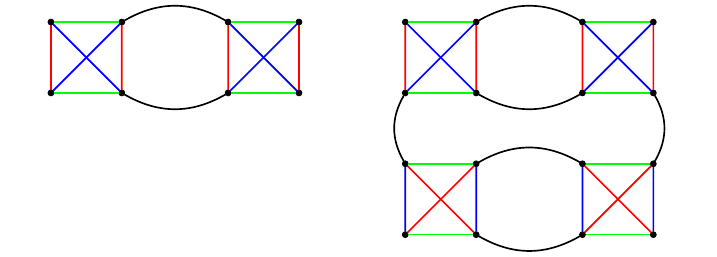}\\[2mm]
\includegraphics[width=0.6\textwidth]{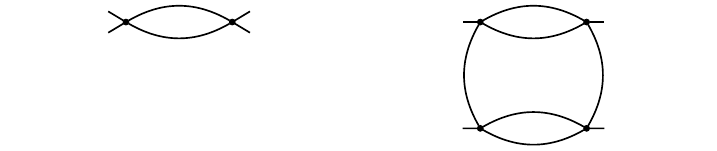}
\caption{Top: two 4-colored graphs in the perturbative expansion of the four-point function, with tetrahedral bubbles drawn with red, green and blue edges, and propagators in black. The index contractions of their external legs reproduce the pillow (left) and double-trace (right) invariants. Bottom: the corresponding Feynman diagrams, obtained by shrinking the colored edges.}
\label{fig:4color-ex}
\end{figure}

Two 4-colored graphs contributing to the four-point function are shown in Fig.~\ref{fig:4color-ex}, together with the corresponding Feynman diagrams: the index structure of the external tensor indices reproduces, respectively, the pillow and the double-trace invariants.

%\subsubsection{Gurau degree.}
Consider first $\k=\l_d=\l_p=0$. With the scaling of \eqref{eq:int-action-graph}, the free energy is
\be
\cF = \sum_{\cG\, \text{connected}} N^{F-\f32 V_t} \l_t^{V_t} A(\cG) \,,
\ee
with $V_t$ the number of tetrahedral vertices and $F$ the number of faces.
From a 4-colored graph $\cG$ one can build three \emph{jackets} \cite{Gurau:2010ba,Carrozza:2015adg} $\cJ^i$, i.e.\ the ribbon graphs obtained by ignoring the faces of colors $0i$.\footnote{The ribbon graphs are made evident in the stranded representation, where a jacket $\cJ^i$ is obtained by simply deleting color $i$.}
Each jacket has a non-orientable genus $k(\cJ^i) \ge 0$ and number of faces
$F(\cJ^i) =  V_t(\cG) + 2 - k(\cJ^i)$, as follows from $2-k=V-E+F$ and from the fact that $E=2V$ for a 4-valent graph.
As every face belongs to two jackets, the total number of faces of $\cG$ is
\be
 F(\cG) = \f12 \sum_i F(\cJ^i) = \frac{3}{2} V_t(\cG) + 3 - \frac{1}{2} \sum_{i} k(\cJ^i) \; .
\ee
Introducing the \emph{Gurau degree} \cite{Gurau:2010ba} of $\cG$,
\be \label{eq:degree_k}
\omega(\cG) = \frac{1}{2} \sum_{i} k(\cJ^i) \in \f12 \mathbb{N}_0 \,,
\ee
a connected vacuum graph scales as $N^{3 - \omega(\cG)}$, and therefore the free energy has an expansion in powers of $1/\sqrt{N}$:
\be \label{eq:F-tensor}
\cF = \sum_{\omega\in \tfrac{1}{2}\mathbb{N}_0} N^{3-\omega} f_{\omega}(\l_t) \,.
\ee
%

%\paragraph{The melonic limit.}
The graphs dominating at large $N$ are the \emph{melonic} graphs (or melon-tadpole graphs when $\l_d,\l_p\neq 0$). We follow here \cite{Carrozza:2015adg,Klebanov:2016xxf}.

\begin{figure}[hbt]
\centering
\includegraphics[width=0.5\textwidth]{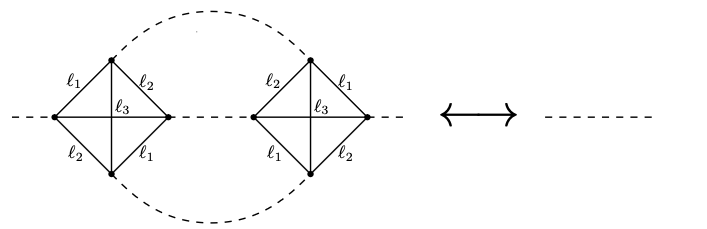}
\caption{The melonic insertion (from right to left) and contraction (from left to right).}
\label{fig:Melon-contract}
\end{figure}

\begin{figure}[hbt]
\centering
\includegraphics[width=0.2\textwidth]{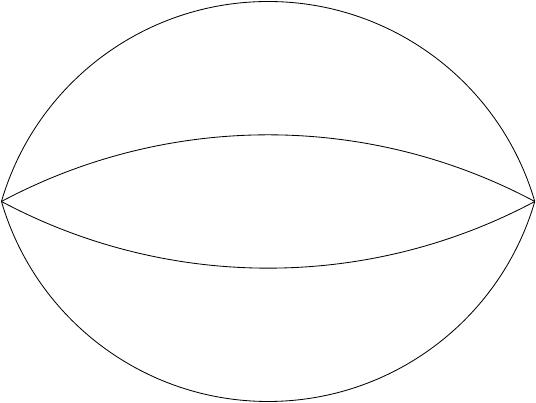} \quad \raisebox{1.3cm}{$\longrightarrow$} \quad \includegraphics[width=0.2\textwidth]{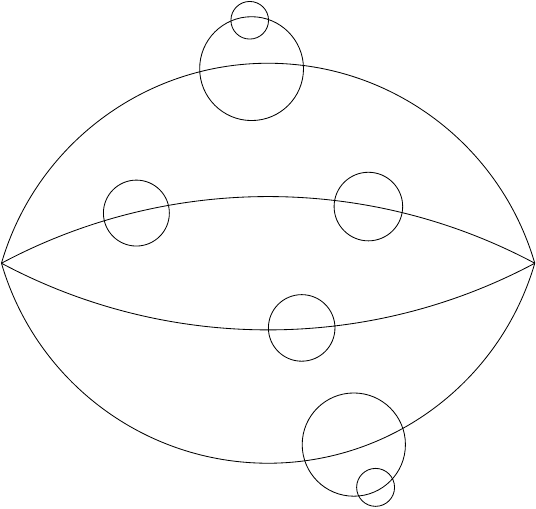}
\caption{The fundamental melon (left), as an ordinary Feynman diagram, and a vacuum melonic diagram obtained from it by repeated melonic insertions (right).}
\label{fig:repeatMelon}
\end{figure}

\begin{definition}
The family of vacuum melonic graphs is the set of graphs generated from the fundamental melon, shown on the left of Fig.~\ref{fig:fund-melon}, by arbitrary repetitions of the melonic insertion of Fig.~\ref{fig:Melon-contract}.
\end{definition}
An example of a vacuum melonic diagram obtained by repeated insertions is shown in Fig.~\ref{fig:repeatMelon}.

\begin{lemma}
The Gurau degree $\omega$ is invariant under melonic insertions and contractions.
\end{lemma}

\begin{proof}
From the definition, we have
\be \label{eq:degree_VF}
\omega(\cG) = 3 + \f32 V_t(\cG) -F(\cG) \, ,
\ee
and a melonic contraction changes $V_t\to V_t-2$ and $F\to F-3$ (and $E\to E-4$), thus leaving the Gurau degree unchanged.
\end{proof}

\begin{proposition}
The vacuum graphs of the quartic tetrahedral model at leading order in $1/N$ are the vacuum melonic graphs.
\end{proposition}

\begin{figure}[hbt]
 \centering
 \includegraphics[width=.6\textwidth]{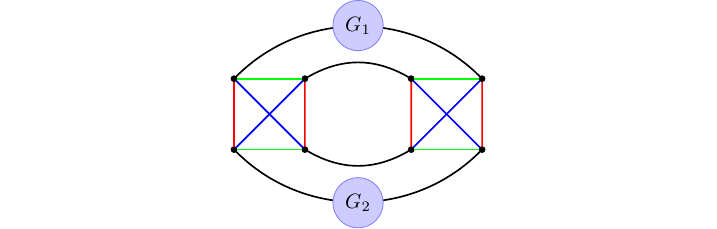}
 \caption{A face of length two (the internal black and red cycle) in a leading-order diagram, with its two-particle reducible structure.} \label{fig:MelonProof}
\end{figure}

\begin{proof}
We proceed in four steps.

(i) By definition of the degree, $\omega(\cG) = 0$ if and only if all the jackets are planar.

(ii) If $\omega(\cG) = 0$, then $\cG$ has at least one face of length two, i.e.\ for some color $i$ a cycle of colors $0i$ passing through exactly two propagators, and no faces of length one or three. Indeed, there are no faces of length one (tadpoles), because deleting a tadpole vertex changes $V_t\to V_t-1$ and $F\to F-1$, hence by \eqref{eq:degree_VF} $\omega\to\omega-1/2$, so the starting degree could not be zero. There are no faces of length three either: the only way to have a closed loop of an internal index passing through three vertices is the one shown in Fig.~\ref{fig:F3-twist}, in which one of the jackets is non-planar due to a twisted propagator, so that $\omega(\cG)>0$. Finally, denoting $F_i$ the number of faces of length $i$, we have $F=F_2+\sum_{i\geq 4} F_i$, and since each vertex is visited six times by faces, $2 F_2+\sum_{i\geq 4} i F_i = 6 V_t$. Combining these with \eqref{eq:degree_VF} at $\omega(\cG) = 0$ to eliminate $V_t$, we obtain
\be
2 F_2 = 12 + \sum_{i\geq 4} (i-4) F_i \geq 12 \, .
\ee

(iii) A graph with $\omega(\cG) = 0$ is two-particle reducible (i.e.\ it can be split in two disconnected components by cutting two color-0 lines) on two pairs of the four remaining edges coming out of the two vertices of a face of length two, as in Fig.~\ref{fig:MelonProof}. To see this, notice that the loop in the figure is the same as on the left of Fig.~\ref{fig:4color-ex}, i.e.\ it is equivalent to a pillow (two factors $N^{-3/2}$ from the vertices and one factor $N$ from the face give the factor $N^{-2}$ appropriate for a pillow). Pillow interactions lead at large $N$ to cactus diagrams \cite{Bonzom:2012hw}, with the double line of the pillow playing the role of the single line of the vector model, hence the reducibility.

(iv) The two-point subgraphs $G_1$ and $G_2$ of Fig.~\ref{fig:MelonProof} must themselves be leading-order two-point graphs; cutting and closing them, they remain leading-order vacuum graphs, and the analysis can be repeated. By iteration, at some point $G_1$ and $G_2$ reduce to two vertices, as in Fig.~\ref{fig:Melon-contract}, and the reduction to the melonic structure is completed.
\end{proof}
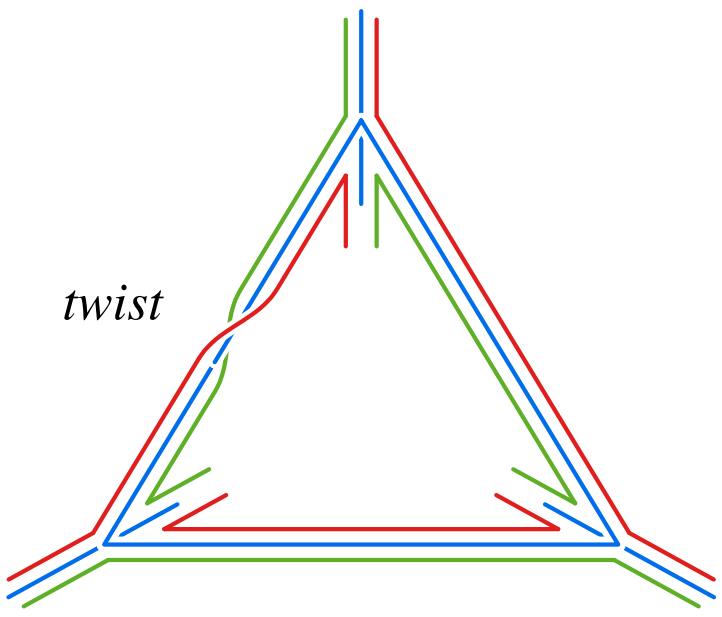
\begin{figure}[hbt]
 \centering
 % F3-twist -- generated by make_ribbons.py (edit the script, not this file)
% a face of length three requires a twisted propagator
\begin{tikzpicture}[scale=0.85]
  \draw[strand, strandblue] (0.000,2.950) -- (0.000,1.450);
  \draw[strand, strandblue] (-2.745,-1.610) -- (-1.430,-0.887);
  \draw[strand, strandblue] (2.745,-1.610) -- (1.430,-0.887);
  \draw[strand, white,line width=3pt] (-0.002,2.097) -- (-0.360,1.506);
  \draw[strand, white,line width=3pt] (-1.640,-0.606) -- (-1.998,-1.197);
  \draw[strand, white,line width=3pt] (-1.996,-1.200) -- (-1.280,-1.200);
  \draw[strand, white,line width=3pt] (1.280,-1.200) -- (1.996,-1.200);
  \draw[strand, white,line width=3pt] (1.998,-1.197) -- (1.640,-0.606);
  \draw[strand, white,line width=3pt] (0.360,1.506) -- (0.002,2.097);
  \draw[strand, strandblue] (0.000,2.100) -- (-2.000,-1.200) -- (2.000,-1.200) -- (0.000,2.100);
  \draw[strand, strandgreen] (-0.120,2.134) -- (-0.120,2.884);
  \draw[strand, strandred] (0.120,2.134) -- (0.120,2.884);
  \draw[strand, strandred] (-0.120,1.670) -- (-0.120,1.120);
  \draw[strand, strandgreen] (0.120,1.670) -- (0.120,1.120);
  \draw[strand, strandred] (-2.086,-1.110) -- (-2.743,-1.472);
  \draw[strand, strandgreen] (-1.969,-1.320) -- (-2.626,-1.681);
  \draw[strand, strandgreen] (-1.665,-0.879) -- (-1.183,-0.614);
  \draw[strand, strandred] (-1.533,-1.080) -- (-1.051,-0.815);
  \draw[strand, strandgreen] (1.969,-1.320) -- (2.626,-1.681);
  \draw[strand, strandred] (2.086,-1.110) -- (2.743,-1.472);
  \draw[strand, strandred] (1.533,-1.080) -- (1.051,-0.815);
  \draw[strand, strandgreen] (1.665,-0.879) -- (1.183,-0.614);
  \draw[strand, strandgreen] (-0.120,2.134) -- (-0.703,1.172) -- (-0.723,1.139) -- (-0.743,1.106) -- (-0.763,1.073) -- (-0.783,1.040) -- (-0.803,1.007) -- (-0.823,0.974) -- (-0.843,0.941) -- (-0.863,0.908) -- (-0.883,0.875) -- (-0.903,0.842) -- (-0.923,0.809) -- (-0.943,0.776) -- (-0.961,0.742) -- (-0.978,0.707) -- (-0.991,0.670) -- (-1.003,0.632) -- (-1.013,0.593) -- (-1.020,0.553) -- (-1.027,0.511) -- (-1.032,0.469) -- (-1.036,0.427) -- (-1.040,0.384) -- (-1.044,0.341) -- (-1.048,0.299) -- (-1.053,0.257) -- (-1.060,0.215) -- (-1.067,0.175) -- (-1.077,0.136) -- (-1.089,0.098) -- (-1.102,0.061) -- (-1.119,0.026) -- (-1.137,-0.008) -- (-1.157,-0.041) -- (-1.177,-0.074) -- (-1.197,-0.107) -- (-1.217,-0.140) -- (-1.237,-0.173) -- (-1.257,-0.206) -- (-1.277,-0.239) -- (-1.297,-0.272) -- (-1.665,-0.879);
  \draw[strand, white,line width=2.4pt] (-0.940,0.549) -- (-1.140,0.219);
  \draw[strand, strandblue] (-0.940,0.549) -- (-1.140,0.219);
  \draw[strand, white,line width=2.4pt] (-0.597,0.883) -- (-0.617,0.850) -- (-0.637,0.817) -- (-0.657,0.784) -- (-0.679,0.752) -- (-0.702,0.721) -- (-0.729,0.692) -- (-0.757,0.664) -- (-0.787,0.637) -- (-0.820,0.611) -- (-0.853,0.587) -- (-0.888,0.563) -- (-0.924,0.539) -- (-0.960,0.516) -- (-0.996,0.493) -- (-1.032,0.469) -- (-1.067,0.445) -- (-1.100,0.421) -- (-1.133,0.395) -- (-1.163,0.368) -- (-1.191,0.340) -- (-1.218,0.311) -- (-1.241,0.280) -- (-1.263,0.248);
  \draw[strand, strandred] (-0.597,0.883) -- (-0.617,0.850) -- (-0.637,0.817) -- (-0.657,0.784) -- (-0.679,0.752) -- (-0.702,0.721) -- (-0.729,0.692) -- (-0.757,0.664) -- (-0.787,0.637) -- (-0.820,0.611) -- (-0.853,0.587) -- (-0.888,0.563) -- (-0.924,0.539) -- (-0.960,0.516) -- (-0.996,0.493) -- (-1.032,0.469) -- (-1.067,0.445) -- (-1.100,0.421) -- (-1.133,0.395) -- (-1.163,0.368) -- (-1.191,0.340) -- (-1.218,0.311) -- (-1.241,0.280) -- (-1.263,0.248);
  \draw[strand, strandred] (-0.120,1.670) -- (-0.497,1.048) -- (-0.517,1.015) -- (-0.537,0.982) -- (-0.557,0.949) -- (-0.577,0.916) -- (-0.597,0.883);
  \draw[strand, strandred] (-1.263,0.248) -- (-1.283,0.215) -- (-1.303,0.182) -- (-1.323,0.149) -- (-1.343,0.116) -- (-1.363,0.083) -- (-1.383,0.050) -- (-1.403,0.017) -- (-1.423,-0.016) -- (-1.443,-0.049) -- (-1.463,-0.082) -- (-1.483,-0.115) -- (-1.503,-0.148) -- (-2.086,-1.110);
  \node[anchor=east, font=\small\itshape] at (-1.385,0.683) {twist};
  \draw[strand, strandgreen] (-1.969,-1.320) -- (1.969,-1.320);
  \draw[strand, strandred] (-1.533,-1.080) -- (1.533,-1.080);
  \draw[strand, strandred] (2.086,-1.110) -- (0.120,2.134);
  \draw[strand, strandgreen] (1.665,-0.879) -- (0.120,1.670);
\end{tikzpicture}
 \caption{The only possible configuration with a face of length three, which requires a twisted propagator and thus a non-planar jacket.} \label{fig:F3-twist}
\end{figure}

The two-point melonic diagrams can be counted rather easily with the help of a bijection with rooted trees  \cite{Bonzom:2011zz}. Their generating function satisfies a generalization of the Catalan equation we encountered  in Box~\ref{box:catalan}, and thus the number of two-point melonic diagrams with $2n$ vertices of degree $q$ is given by the $q$-Catalan numbers 
\be
C_n^{(q)} = \f{1}{qn+1}\binom{qn+1}{n} \,.
\ee
As the $q$-Catalan numbers grow exponentially with $n$, once again the large-$N$ perturbative series has a finite radius of convergence.

%%%%%%%%%%%%%%%%%%%%%%%%%%%%%%%%%%%%%%%%%%%%%%%%%%%%%%%%
\section{Intermediate field method for the \texorpdfstring{$O(N)$}{O(N)} model}
\label{sec:HS}
%%%%%%%%%%%%%%%%%%%%%%%%%%%%%%%%%%%%%%%%%%%%%%%%%%%%%%%%

We return to the $O(N)$ model in $d>0$, that is, a $d$-dimensional Euclidean field theory of $N$ real scalar fields $\vph_a(x)$ with quartic interaction and $O(N)$ global invariance, constructed as in Section~\ref{sec:general}, with the free covariance \eqref{eq:cov-zeta}, which we denote here $C_\vph$:
\be \label{eq:freeC}
C_\vph(x,y) = \frac{c(\D_\vph)}{|x-y|^{2\D_\vph}} \,,  \qquad \tilde{C}_\vph(p) = \f{1}{p^{2\z}} \,, \qquad \D_\vph=\f{d}{2}-\z>0 \,, \quad 0<\z\leq 1\,.
\ee
Although $C_\vph(x,y)$ only depends on $|x-y|$, we keep the two-argument notation, which makes the matrix-like compact notation more transparent; for example, $\Tr[C\cdot D]=\int \dd x\, \dd y\, C(x,y) D(y,x)$.
The interaction is as in \eqref{eq:S-ON} and we will tune the renormalized mass to zero, so that the bare mass $\k$ is a pure counterterm. As in Section~\ref{sec:vector}, we introduce the bare 't\,Hooft coupling $g_0 =\l N$.

\subsection{Mixed and pure intermediate field representations}
\label{sec:HS-repr}

\begin{figure}[hbt]
    \centering
    \begin{tikzpicture}[scale=0.8]
    \draw (0,2.5)--(3,2.5);
    \node at (-0.3,2.5) {$a$};
    \node at (3.3,2.5) {$b$};
    \node at (1.5,2.8) {$\vec{p}$};
    \node at (4.5,2.5) {$:=\frac{\delta_{ab}}{p^{2\z}}$};
    \draw[dashed] (0,0.5)--(3,0.5);
    \node at (4.5,0.5) {$:=\frac{g_0}{2}$};
    \node at (6.8,2.5) {$a$};
    \node at (6.8,0.5) {$a$};
    \draw (7.2,2.5) node[cross=2pt] { };
    \draw (7.2,0.5) node[cross=2pt] { };
    \draw (10.5,1.5) node[cross=2pt] { };
    \draw (7.2,2.5)--(9.2,1.5);
    \draw (7.2,0.5)--(9.2,1.5);
    \draw[dashed](9.2,1.5)--(10.5,1.5);
    \node at (11.5,1.5) {$:= \frac{2\im}{\sqrt{N}}$};
\end{tikzpicture}
\caption{Feynman rules for the $O(N)$ model in the mixed $\vph$-$\s$ representation. The $\vph$ propagators are depicted as solid lines, the $\sigma$ propagators as dashed lines, and crosses denote amputated legs. The factor 2 at the vertex comes from the two ways of attaching the identical fields $\vph_a$.}
\label{fig:feynman-rules}
\end{figure}
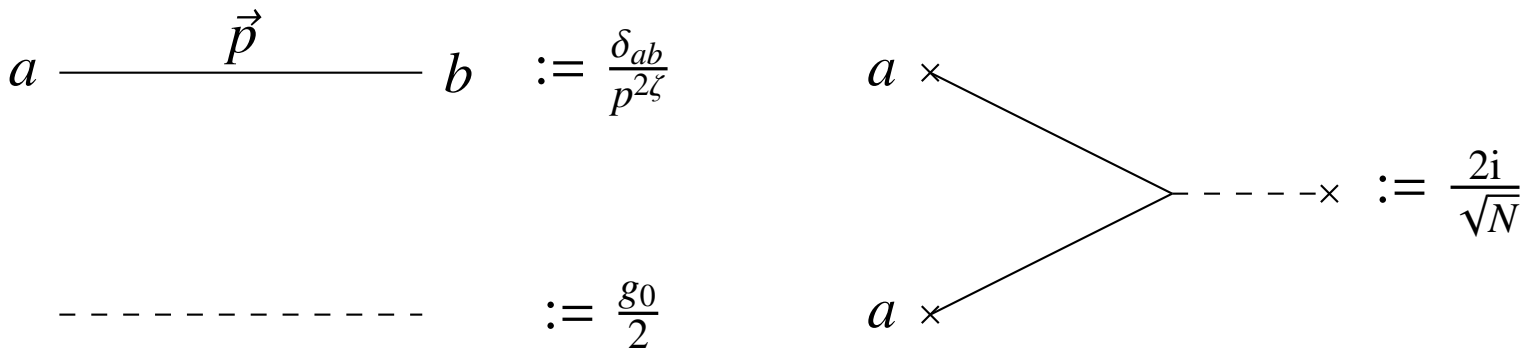

The large-$N$ limit is best studied by introducing an intermediate scalar field $\s(x)$ by means of the Hubbard--Stratonovich (HS) transformation, in which we include for convenience also the mass counterterm. 
Adding a field-independent term to the action, we rewrite the interaction as
\be
S_{\rm int}[\vph] = \f{g_0}{4N}  \int \dd x \,  \left(\vph^2+ \f{\k N}{g_0} \right)^2  \,.
\ee
The HS trick is based on using the following identity:
\be \label{eq:HS-trick}
e^{-S_{\rm int}[\vph]} = \int d\m_{C_\s} [\sigma]\ e^{ \f{\im}{\sqrt{N}} \, \sigma \cdot \left(\vph^2+ \f{\k N}{g_0} \right)} \;,
\qquad C_\s(x,y)= \f{g_0}{2} \d(x-y) \,,
\ee
which is a simple consequence of the Gaussian integration rule \eqref{eq:Gauss-norm}.
Substituting it in $ Z[0]$, we obtain the \emph{mixed $\vph$-$\s$ representation}
\be \label{eq:Z_phi-sigma}
 Z[0] = \int d\m_{C_\vph} [\vph]   d\m_{C_\s} [\sigma]\, e^{ \f{\im}{\sqrt{N}} \, \sigma \cdot \left(\vph^2+ \f{\k N}{g_0} \right)} = \int [d\vph] [d\s]\, e^{-S[\vph,\s]}\,,
\ee
where, absorbing normalizations in the measures, we introduced the action
\begin{equation} \label{eq:S_phi-sigma}
S[\vph,\s]= \f12 \vph \cdot C_\vph^{-1} \cdot \vph + \f12 \s \cdot C_\s^{-1} \cdot \s - \f{\im}{\sqrt{N}} \, \sigma \cdot \left(\vph^2+ \f{\k N}{g_0} \right) \, .
\end{equation}
The corresponding Feynman rules are shown in Fig.~\ref{fig:feynman-rules}; the term linear in $\s$ gives in addition a univalent vertex.

\begin{BoxTypeA}[box:polynomial]{Box 2: Intermediate field method for general polynomial interactions}

\noindent For a general polynomial interaction
\[
V(\vph^2) = \sum_k \f{g_k}{N^{k-1}} (\vph^2)^k \, ,
\]
one can use a Faddeev-Popov-like trick, inserting in the path integral the identity written as (with appropriately normalized measures and contours of integration)
\[
1 = \int [d \r]\, \d\left( N \r -  \vph^2\right)  = \int  [d \r] [d\s] \, e^{-\im \s \cdot \left( N \r -  \vph^2\right)} \, .
\]
Using the delta function in the potential, we obtain
\[
 Z[0] =\int [d\vph][d \r] [d\s] \,  e^{-\f12 \vph\cdot C^{-1}\cdot\vph + \im   \s\cdot \vph^2 -N \int (\im \s\r +  \sum_k g_k \r^k)}\ .
\]
For a purely quartic interaction, the integral over $\r$ is Gaussian, and performing it we recover the $\vph$-$\s$ representation above. Integrating out $\vph$ we find instead
\[
 Z[0] =\int [d \r] [d\s] \,  e^{-\f{N}{2} \Tr\left[\ln \left(\id-2\im C_\vph \s\right)\right] -N \int (\im \s\r +  \sum_k g_k \r^k)}\,,
\]
so that the problem is reduced to two scalar fields, and the dependence on $N$ factorizes in front of the action.
\end{BoxTypeA}

In \eqref{eq:Z_phi-sigma} the integral over $\vph$ is Gaussian. Performing it, we obtain the \emph{pure-$\s$ representation}
\be \label{eq:Z-pure-sigma}
 Z[0]
=  \int  d\m_{C_\s} [\sigma]\ e^{-\f{N}{2}\Tr\left[\ln \left(\id-\f{2\im}{\sqrt{N}} C_\vph \s\right)\right] + \im  \f{\k\sqrt{N}}{g_0} \int \sigma }\,,
\ee
where $C_\vph\s$ (with no dot) stands for the kernel $C_\vph(x,y)\s(y)$, treated as a matrix in the evaluation of the logarithm and of the functional trace.
Rescaling $\s\to \sqrt{N} \s$, we can write it as $ Z[0] = \int [d\s]\, e^{-N S[\s]}$, with
\be \label{eq:Seff-sigma}
S[\s] =  \int \dd x\, \left( \f{1}{g_0} \s^2 - \im \f{\k}{g_0} \s\right) + \f{1}{2}\Tr\left[\ln \left(\id-2\im  C_\vph \s\right)\right]  \,.
\ee
In this representation it is evident that the large-$N$ limit is a saddle-point approximation, as only one field is left and $N$ factorizes in front of the action.

\subsection{Saddle point and the large-\texorpdfstring{$N$}{N} propagator of the intermediate field}
\label{sec:HS-saddle}

The saddle-point equation is
\be \label{eq:saddle}
0= \f{\d S[\s]}{\d\s} =\f{2}{g_0} \s(x) - \im \f{\k}{g_0} - \im  \int \dd y\, \left(\id-2\im  C_\vph \s\right)^{-1}_{x,y} C_\vph(y,x) \,,
\ee
which admits the trivial solution ${\s}=0$ only if we choose $\k=-g_0 C_\vph(x,x)$, a quantity that of course requires regularization. With an analytic regularization (dimensional regularization, or analytic continuation in $\z$), $C_\vph(x,x)$ is a scaleless integral which vanishes, so that $\k=0$ and all tadpole contributions vanish.
For a different choice of $\k$, $\s$ acquires a nontrivial vacuum expectation value, which in \eqref{eq:S_phi-sigma} translates into a mass term for the $\vph$ fields.

Expanding the action around the trivial saddle point, with the choice above for $\k$, the linear terms cancel, and we have
\be \label{eq:Seff-sigma-series}
N\, S[\s] =  N\, \int \dd x\, \dd y\,   \s(x) \left( \f{1}{g_0} \d(x-y) + C_\vph(x,y)^2 \right) \s(y) -N\, \sum_{k\geq 3} \f{(2\im)^k}{2k } \Tr\left[ \left( C_\vph \s\right)^k\right] \,.
\ee
From the quadratic part we read off the free covariance of the fluctuation field, i.e.\ the full two-point function of $\s$ in the large-$N$ limit:
\be
\lim_{N\to\infty} N \la\s(x)\s(y)\ra =  \f12 \left( \f{1}{g_0} \d(x-y) +  C_{\vph}(x,y)^2 \right)^{-1} \equiv G_\s^{(0)}(x,y) \,,
\ee
where the superscript $(0)$ stands for leading order in $1/N$.
In the mixed representation, expanding in $C_{\vph}(x,y)^2$, this is interpreted as a geometric sum of bubble diagrams, all contributing at leading order:
\begin{equation}
    %\f1N 
    G^{(0)}_\sigma(p)=\vcenter{\hbox{
\begin{tikzpicture}[scale=0.8]
    \draw[decorate, decoration=snake] (1,0)--(2.5,0);
    \node at (3,0) {$=$};
    \draw[dashed] (3.5,0)--(5,0);
    \node at (5.5,0) {$+$};
    \draw[dashed] (6,0)--(6.5,0);
    \filldraw[fill=white](7,0) circle (0.5);
    \draw[dashed] (7.5,0)--(8,0);
    \node at (8.5,0) {$+$};
    \draw[dashed] (9,0)--(9.5,0);
    \filldraw[fill=white](10,0) circle (0.5);
    \draw[dashed] (10.5,0)--(11,0);
    \filldraw[fill=white](11.5,0) circle (0.5);
    \draw[dashed] (12,0)--(12.5,0);
    \node at (13.3,0){$+\dots$};
\end{tikzpicture}
}}
\end{equation}
In momentum space, the full $\sigma$ propagator is
\begin{equation}
    \label{full p sigma prop}
    G^{(0)}_\sigma(p)=\frac{g_0}{2(1+g_0 B(p,\z))} \, ,
\end{equation}
where the bubble function $B(p,\z)$ is given by the one-loop integral
\begin{equation} \label{eq:bubble}
    B(p,\z)=\int\frac{d^d q}{(2\pi)^d}\frac{1}{q^{2\z}(p+q)^{2\z}} =  \f{c(\D_\vph)^2}{c(2\D_\vph)} |p|^{d-4\z} \; .
\end{equation}

The interaction vertices of \eqref{eq:Seff-sigma-series}, known as \emph{loop vertices} (Fig.~\ref{fig:loop-vertex}), are nonlocal, as
\be
\Tr\left[ \left( C_\vph \s\right)^k\right] = \int \prod_{j=1}^k \dd x_j  \, C_\vph(x_j,x_{j+1}) \s(x_{j+1}) \, , \qquad x_{k+1}=x_1\,.
\ee
\begin{figure}[htb]
\centering
\begin{tikzpicture}[scale=0.9]
    \filldraw[fill=white](0,0) circle (0.5);
    \draw[decorate, decoration=snake] (-1,0)--(-0.5,0);
    \draw[decorate, decoration=snake] (0.5,0)--(1,0);
    \draw[decorate, decoration=snake] (0,0.5)--(0,1);
    \draw[decorate, decoration=snake] (0,-0.5)--(0,-1);
    \draw (-1,0) node[cross=2pt] { };
    \draw (1,0) node[cross=2pt] { };
    \draw (0,1) node[cross=2pt] { };
    \draw (0,-1) node[cross=2pt] { };
    \node at (4,0) {$:= \; N\, \f{(2\im)^k}{2} \prod_{j=1}^k  C_\vph(x_j,x_{j+1})$};
\end{tikzpicture}
 \caption{A loop vertex with $k=4$. As before, the crosses denote amputation of the corresponding external legs, which are thus drawn only as a visual reminder of the nature of the vertex.}
 \label{fig:loop-vertex}
\end{figure}
As in $d=0$, in the pure-$\s$ representation each loop vertex brings a factor $N$ and each $\s$ propagator a factor $1/N$, hence a vacuum diagram scales as $N^{\cV-\cE}=N^{1-\om}$, with $\om\geq 0$ the cyclomatic number of the graph: the $1/N$ expansion is a loop expansion for the pure-$\s$ representation, with $1/N$ playing the role of $\hbar$, consistently with the factorization of $N$ in front of the action.

We can also keep the source term of \eqref{eq:Z} through the HS transformation, and using \eqref{eq:Gauss-norm} we find
\be \label{eq:ZJ-sigma}
 Z[J] =  \int [d\s]\, e^{-N S[\s] +\f12 J\cdot \left(C_{\vph}^{-1}-2\im  \id \s\right)^{-1} \cdot J} \,.
\ee
The propagator of $\vph$ is then
\be
\la\vph_a(x) \vph_b(y)\ra = \d_{ab} \left\la \left(C_{\vph}^{-1}-2\im  \id \s\right)^{-1}(x,y)  \right\ra \,.
\ee
Expanding the right-hand side in powers of $\s$, we obtain a series of $\s$ insertions on a $\vph$ line. Since at large $N$ only tree diagrams ($\om=0$) contribute, each such insertion must be the root of a tree, and we recover the cactus diagrams of Fig.~\ref{fig:cactus}, which only give mass corrections. However, having chosen $\k$ so that there is no univalent vertex in \eqref{eq:Seff-sigma-series}, such trees cannot be formed; in other words, at leading order we can evaluate the average by replacing $\s$ with its saddle-point value $\s=0$, finding $\la\vph_a(x) \vph_a(y)\ra = N C_{\vph}(x,y) +O(N^0)$.

\subsection{Effective Feynman rules}
\label{sec:HS-effective}

Although conceptually enlightening, the pure-$\s$ representation is not the most convenient in practice: its nonlocal loop vertices carry the $\vph$ propagators, as do the derivatives with respect to $J$, so that its diagrammatics is effectively that of the mixed representation. Moreover, composite operators of interest are more easily accessible if we do not integrate out $\vph$. On the other hand, we do not want to lose one advantage of the pure-$\s$ representation, namely the fact of having easily resummed the bubbles into the full (leading-order) propagator of $\s$.
It is therefore convenient to go back to the mixed representation, while keeping as free covariance of $\s$ its full large-$N$ propagator rather than the ultralocal one. This is achieved by adding and subtracting the quadratic part of the Taylor series of the logarithm in \eqref{eq:Seff-sigma}, i.e.\ by rewriting the mixed action as
\be
S[\vph,\s] = \f12 \vph \cdot C_{\vph}^{-1} \cdot \vph + \f12 \s \cdot \big(G_\s^{(0)}\big)^{-1} \cdot \s - \f{\im}{\sqrt{N}} \, \sigma \cdot \left(\vph^2+ \f{\k N}{g_0} \right) -   \s \cdot C_{\vph}^2 \cdot \s\,,
\ee
where the last term is treated as a counterterm canceling all the bubble insertions in the $\s$ propagators.\footnote{Since the tuning of $\k$ also cancels all the tadpole insertions, this suffices to keep the $\s$ propagator unaltered at large $N$.}
Notice that in the mixed representation we do not rescale $\s$, which thus differs from the one in the pure-$\s$ representation by a factor $\sqrt{N}$.
The resulting effective Feynman rules are as in Fig.~\ref{fig:feynman-rules}, but with $G_\s^{(0)}$ as $\s$ propagator, and with no univalent vertices and no $\vph$-bubble insertions on the dashed lines.

\subsection{Renormalization and conformal limit}
\label{sec:HS-RG}

The connected four-point function is obtained from \eqref{eq:ZJ-sigma} in a similar way as the two-point function. At leading order in $1/N$, for $a\neq b$ (no summation), we find
\be
\la\vph_a(x_1)\vph_a(x_2) \vph_b(x_3)\vph_b(x_4)\ra_{\rm c} =  - \f{4}{N} \int \dd y_1\,\dd y_2\, C_{\vph}(x_1,y_1) C_{\vph}(x_2,y_1) G_\s^{(0)}(y_1,y_2) C_{\vph}(y_2,x_3) C_{\vph}(y_2,x_4) +O(N^{-2}) \,.
\ee
With the covariance \eqref{eq:freeC}, $G_\s^{(0)}(x,y)$ becomes conformal in the limit $g_0\to\infty$:
\ba \label{eq:Gsigma-conf}
G_\s^{(0)}(x,y) \to  & \f12 \left(  \frac{c(\D_\vph)^2}{|x-y|^{4\D_\vph}} \right)^{-1} = \f{c(2\D_\vph)}{2\, c(\D_\vph)^2} \left(  \frac{c(2\D_\vph)}{|x-y|^{4\D_\vph}} \right)^{-1}
 = \f{b(\D_\vph)}{|x-y|^{4\z}} \,, \qquad   b(\D) = \f{c(2\D) c(d-2\D)}{2\,c(\D)^2} \,.
\ea
As a consequence, the four-point function above also becomes conformal.\footnote{This follows from the conformal transformation properties of the two-point functions and of the integration measure, together with the finiteness of the tree-level diagram.}

That the limit $g_0\to\infty$ corresponds to tuning the model to a fixed point can be checked explicitly. In momentum space, the amputated connected four-point function is proportional to
\be
\tilde{G}_\s^{(0)}(p) = \f12 \left(\f{1}{g_0} +  \f{c(\D_\vph)^2}{c(2\D_\vph)} p^{d-4\z}\right)^{-1} \,.
\ee
For $d<4$ and $d/4<\z\leq 1$, the bubble is finite and proportional to a negative power of $p$. We can therefore define the renormalized dimensionless coupling at the scale $p=\m$ as
\be
g= 2\, \m^{d-4\z} \tilde{G}_\s^{(0)}(\m)  \,,
\ee
whose beta function is\footnote{For $4\z-d=\eps$ (i.e.\ either for $\z=1$ and $d=4-\eps$, or for $\z=(d+\eps)/4<1$) the second term is finite and positive in the limit $\eps\to0$, because $c(2\D_\vph)\sim1/\G(\eps/2)$. However, the first term vanishes in this limit, and there is no nontrivial fixed point; in $d=4$ we recover the standard result $\b(g)=g^2/(8\pi^2)$.}
\be
\b(g)= \m\f{d g}{d\m} = -(4\z-d) g +  \f{c(\D_\vph)^2}{ c(2\D_\vph)} (4\z-d) g^2 \,,
\ee
and we notice that it is one-loop exact in the large-$N$ limit.
The beta function vanishes at the nontrivial fixed point $g_\star=  c(2\D_\vph)/c(\D_\vph)^2$. Inverting the relation between bare and renormalized couplings,
\be
\m^{d-4\z} g_0 = \f{g}{1-\f{c(\D_\vph)^2}{c(2\D_\vph)} g}\,,
\ee
we see that $g_0$ is infinite at the fixed point.

%%%%%%%%%%%%%%%%%%%%%%%%%%%%%%%%%%%%%%%%%%%%%%%%%%%%%%%%
\section{Functional methods at large \texorpdfstring{$N$}{N}}
\label{sec:functional}
%%%%%%%%%%%%%%%%%%%%%%%%%%%%%%%%%%%%%%%%%%%%%%%%%%%%%%%%

The Hubbard--Stratonovich transformation is specific to vector models with quartic interactions. In this section we discuss a method that applies also to tensor models, and that provides many insights on the perturbative and nonperturbative structure of field theories in the large-$N$ limit: the two-particle-irreducible (2PI) effective action. General references are \cite{Berges:2004yj,Benedetti:2018goh,Gurau:2019qag,Benedetti:2023mli}.

\subsection{The 1PI effective action}
\label{sec:1PI}

We return to the general multiscalar field theory, with the understanding that the collective indices below can be vector, matrix or tensor indices.
Besides the generating functionals $ Z[J]$ and $W[J]=\ln  Z[J]$ of full and connected correlation functions, defined in \eqref{eq:Z}, we have the one-particle-irreducible (1PI) effective action, defined by the Legendre transform
\be
\G[\phi] = J\cdot \phi - W[J] \,, \qquad \f{\d W}{\d J_\mba(x)} = \phi_\mba(x) \,,
\ee
with $J=J[\phi]$ the solution of the second equation. It generates 1PI correlators and satisfies $\d \G/\d \phi_\mba(x) = J_\mba(x)$, so that the mean field $\la \vph \ra = \d W/\d J |_{J=0}$ is a solution of the field equations $\d \G/\d \phi = 0$. Moreover,
\be \label{eq:1PI-hessians}
\f{\d^2 \G}{\d \phi_\mba(x) \d\phi_\mbb(y)} = \f{\d J_\mba[\phi](x)}{\d\phi_\mbb(y)} = \left(\f{\d^2 W}{\d J_\mba(x) \d J_\mbb(y)} \right)^{-1}\Big|_{J=J[\phi]}\,.
\ee
In the functional renormalization group, $W$ and $\G$ satisfy the Polchinski and Wetterich equations, respectively, which become soluble in the large-$N$ limit \cite{Tetradis:1995br,DAttanasio:1997yph}; we will not cover this approach here.

\subsection{The 2PI effective action}
\label{sec:2PI}

We introduce a modified generating functional, depending also on a bilocal source $H_{\mba\mbb}(x,y)$:
\be \label{eq:Wjk}
e^{W[J,H]} =  \int [d\vph] \; \exp\bigg\{  - S[\vph]  +J\cdot  \vph + \f12  \vph \cdot H \cdot \vph  \bigg \}\; ,
\ee
which generates the connected moments of a theory with shifted inverse covariance $ \d^2 S/\d\vph \d\vph [0] - H$.
As $W[J,H]$ depends only on the symmetric part of $H$, we assume the latter to be symmetric.
The off-shell connected one- and two-point functions are
\ba\label{eq:1pt-2pt}
    \phi_\mba=\frac{\delta W[J,H]}{\delta J_\mba} \,,\qquad
    G_{\mba\mbb}=2\frac{\delta W[J,H]}{\delta H_{\mba\mbb}}-\frac{\delta W[J,H]}{\delta J_\mba}\frac{\delta W[J,H]}{\delta J_\mbb},
\ea
and they reduce to their on-shell values at vanishing sources. The sources are thus conjugate variables to the one- and two-point functions.
The \emph{2PI effective action} is defined as the Legendre transform of $W$ with respect to both sources \cite{Cornwall:1974vz}:
\ba
\label{eq:2PI}
    \Gamma[\phi,G]&=- W[J,H] +  J\cdot \phi +\f12 \phi\cdot H \cdot \phi  +\frac{1}{2}\Tr[G\cdot {H}],
\ea
where $J$ and $H$ satisfy \eqref{eq:1pt-2pt}, with $\phi$ and $G$ treated as independent variables.
It follows that
\ba
    \label{eq:2PIeom}
    \frac{\delta \Gamma[\phi,G]}{\delta \phi_\mba(x)}=J_{\mba}(x)+\int d^d y\,H_{\mba\mbb}(x,y)\phi_{\mbb}(y),\qquad
    \frac{\delta \Gamma[\phi,G]}{\delta G_{\mba\mbb}(x,y)}=\frac{1}{2} H_{\mba\mbb}(x,y).
\ea
Here, $J$ and $H$ are not independent variables: they are the solutions of \eqref{eq:1pt-2pt}, hence functionals of $\phi$ and $G$. Reversing the logic, we can use \eqref{eq:2PIeom} to determine the $\phi$ and $G$ corresponding to given sources. In particular, setting the right-hand sides to zero is equivalent to setting the sources to zero, and the solutions $\phi$ and $G$ are then the connected one- and two-point functions of the theory without sources.

The 2PI effective action can be evaluated in a loop expansion. Isolating the tree-level and one-loop terms (see Box~\ref{box:2PI-1loop}), and discarding a constant, we find
\be \label{eq:1loop+rest}
\G[\phi,G] = S[\phi]  +\f12 \Tr[\ln G^{-1}] + \f12 \Tr[G_0^{-1}G] + \G_2[\phi,G] \;,
\ee
where $G_0 = ( S_{\phi\phi}[\phi] )^{-1}$ is the free covariance of the theory around the field configuration $\phi$, and $\G_2[\phi,G]$ starts at two loops.

\begin{BoxTypeA}[box:2PI-1loop]{Box 3: The one-loop part of the 2PI effective action}

\noindent Substituting \eqref{eq:2PI} into \eqref{eq:Wjk}, we have
\[
 e^{- \Gamma[\phi, G] +J \phi   + \frac{1}{2} \phi H \phi  +  \frac{1}{2}\Tr \left[G  H \right] }
 = \int [d\vph] \; e^{    - S[\vph]  +  J \vph  +  \frac{1}{2} \vph H \vph     } \;,
\]
where the sources are understood to be $J [ \phi, G]$ and $H[\phi,G]$.
We translate $\varphi \to \phi+ \varphi$ and expand
$S [\phi + \varphi ] = S [\phi] + S_{\phi} [\phi] \cdot \varphi + \frac{1}{2} \varphi  \cdot S_{\phi\phi} [\phi] \cdot \varphi  + S_{\rm int}[\phi,\varphi]$,
where $S_{\rm int}[\phi,\vph]$ contains all higher powers of $\vph$. We obtain
 \be\label{eq:start}
   e^{- \G [\phi, G]   + \frac{1}{2} \Tr\left[G  H \right] }
 = e^{   - S [\phi] } \int [d\vph] \; e^{ \left( J + H \phi - S_{\phi}[\phi]   \right)\vph    -\frac{1}{2} \vph \left(   S_{\phi\phi}[\phi] - H  \right) \vph -  S_{\rm int}[\phi,\varphi] } \;,
 \ee
which is exact.
At the classical level $\G [\phi, G]  \approx  S [\phi]$, hence $J + H \phi - S_{\phi}[\phi]  = \G_{\phi }  - S_{ \phi }$ is already of one-loop order, and thus the linear term in the Gaussian integral yields a two-loop effect. 
In fact, it can be shown that to all orders, the role of the univalent vertex $( J + H \phi - S_{\phi})\vph$, with $J$ and $H$ solutions of \eqref{eq:1pt-2pt}, is to 
act as a counterterm that subtracts the contribution of one-particle reducible diagrams.
Therefore, we can ignore the univalent vertex and restrict to 1PI diagrams.
Thus, at one loop,
\be\label{eq:gamaoneloop}
 \G_1 [\phi, G]   =  S [\phi]  + \frac{1}{2} \Tr\left[G  H_1 \right]   +  \frac{1}{2}\Tr\ln \big(S_{\phi\phi}[\phi] - H_1  \big) \;,
 \ee
 where $H_1$ is the functional $H[\phi, G] = 2 \G_G [\phi,G]$ evaluated at one loop. On the other hand, at one loop
\[
 \frac{\d \G_1 [\phi, G]}{\d G} -  \frac{1}{2} H_1 = \frac{1}{2}\left(  G - \frac{1}{ S_{\phi\phi}[\phi] - H_1 } \right) \frac{\d H_1}{ \d G } = 0  \;,
\]
which fixes $H_1 =  S_{\phi \phi}[\phi] - G^{-1}$. Substituting in \eqref{eq:gamaoneloop}, and discarding a constant, we obtain the first three terms of \eqref{eq:1loop+rest}.
For a free theory with covariance $C$, the one-loop result is exact:
\[
\G_{\rm free}[\phi,G] = \f12 \phi_\mba C^{-1}_{\mba \mbb} \phi_\mbb +\f12 \Tr[\ln G^{-1}] + \f12 \Tr[C^{-1}G]  \;.
\]
\end{BoxTypeA}

\subsection{Schwinger--Dyson equation}
\label{sec:SDE}

\begin{figure}[hbt]
\centering
\includegraphics[width=0.9\textwidth]{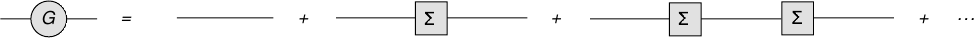}
 \caption{Diagrammatic interpretation of the Schwinger--Dyson equation for the two-point function $G$. The self-energy $\Sigma$ is a sum of 1PI two-point diagrams. On the right-hand side, each line represents a free propagator $G_0$.} \label{fig:SD-usual}
\end{figure}

The field equation of \eqref{eq:1loop+rest} with respect to $G$ reads
\be \label{eq:SDeq-gen}
\f{\d \G[\phi,G] }{\d G_{\mba\mbb} } = 0 \quad \Leftrightarrow  \quad
(G^{-1})_{\mba\mbb} = (G_0^{-1})_{\mba\mbb} +2 \f{\d\G_2[\phi,G]}{\d G_{\mba\mbb} }  \,.
\ee
As $G_0$ is the free covariance in the presence of the background field $\phi$, and $G$ is the connected two-point function, comparison with the standard Schwinger--Dyson equation (SDE) $G^{-1} = G_0^{-1} - \Sigma$ (Fig.~\ref{fig:SD-usual}) shows that
\be
\Si_{\mba\mbb}[\phi,G] = -2 \f{\d \G_2[\phi,G]}{\d G_{\mba\mbb}}
\ee
must be identified with the self-energy, i.e.\ the sum of amputated 1PI two-point diagrams.

\begin{figure}[hbt]
\centering
% Sigma: allowed and excluded two-particle reducible structures in the self-energy
\begin{tikzpicture}[scale=0.5]
  \tikzset{bl/.style={draw, line width=0.7pt, fill=gray!20}}
  \node at (-1,0) {$\Sigma[\phi,G]\ :\ \left\{\vphantom{\rule{0pt}{1.35cm}}\right.$};
  % excluded: a two-point insertion
  \begin{scope}[shift={(2.6,1.1)}]
    \draw[prop] (-1.6,-0.4) -- (1.6,-0.4);
    \draw[prop] (-0.4,-0.4) .. controls (-0.65,0.25) and (-0.65,0.55) .. (-0.4,1.2);
    \draw[prop] (0.4,-0.4) .. controls (0.65,0.25) and (0.65,0.55) .. (0.4,1.2);
    \draw[bl] (0,-0.4) ellipse (0.95 and 0.38);
    \draw[bl] (0,1.2) ellipse (0.95 and 0.38);
    \node[anchor=west] at (2.6,0.3) {: No};
  \end{scope}
  % allowed: two components, each attached to one external point
  \begin{scope}[shift={(2.6,-1.3)}]
    \draw[prop] (-2.0,0) -- (-1.0,0) (1.0,0) -- (2.0,0);
    \draw[prop] (-1.0,0.5) .. controls (-0.4,0.75) and (0.4,0.75) .. (1.0,0.5);
    \draw[prop] (-1.0,-0.5) .. controls (-0.4,-0.75) and (0.4,-0.75) .. (1.0,-0.5);
    \draw[bl] (-1.0,0) ellipse (0.33 and 0.8);
    \draw[bl] (1.0,0) ellipse (0.33 and 0.8);
    \node[anchor=west] at (2.6,0) {: Yes};
  \end{scope}
\end{tikzpicture}
\caption{Two-particle reducible structures in $\Sigma[\phi,G]$: a diagram containing a two-point subdiagram is excluded (top), while one that can be disconnected by cutting two lines in two components that are each attached to an external point, is allowed (bottom).}
\label{fig:Sigma}
\end{figure}
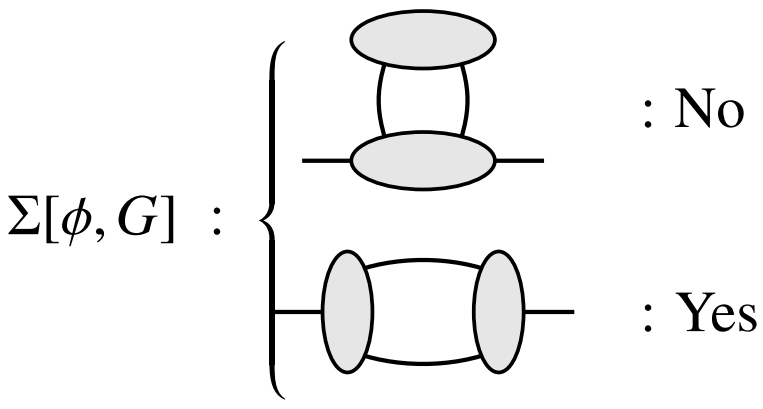

Lastly, we consider the higher-loop contribution.
$\G_2[\phi,G]$ is given by minus the sum of all the 2PI vacuum diagrams (i.e.\ diagrams that do not disconnect when cutting any two edges) with vertices given by the effective interaction $S_{\rm int}[\phi,\varphi]$ and with propagators $G$.
This can be understood as follows. If $\G_2[\phi,G]$ is a sum of 2PI diagrams, then $\Sigma = -2 \d \G_2/\d G$ is a sum of 1PI diagrams, because cutting one edge (i.e.\ differentiating with respect to $G$) weakens the irreducibility by one.
Conversely, since $\Sigma[\phi,G]$ is a sum of diagrams with full propagators $G$, rather than bare ones, it must contain no two-point subdiagrams. Therefore, if a diagram in $\Sigma[\phi,G]$ disconnects upon cutting two edges, each of the two components must be attached to one of the external points (Fig.~\ref{fig:Sigma}), otherwise one of them would be a two-point subdiagram. As $\G_2[\phi,G]$ is reconstructed from $\Sigma[\phi,G]$ by closing it with an additional edge, it follows that $\G_2[\phi,G]$ is 2PI.
In summary, we can write the schematic expression
\be \label{eq:2PI-pathintegral}
   e^{- \G [\phi, G]   }
 = e^{   - S [\phi] - \frac{1}{2} \Tr\left[G_0^{-1} G\right] - \f12 \Tr[\ln G^{-1}]} \int_{\rm 2PI} d\m_{G}[\vph] \; e^{
    -  S_{\rm int}[\phi,\varphi] } \;,
 \ee
where $d\m_{G}[\vph]$ is the normalized Gaussian measure with covariance $G$, and the subscript reminds us that only 2PI diagrams are retained in the perturbative expansion of the functional integral.
Comparing to \eqref{eq:start}, we see that the effect of the sources $J$ and $H$, solutions of \eqref{eq:1pt-2pt}, is to restrict the combinatorial family of diagrams, and change the propagator associated to each edge.

\subsection{Bethe--Salpeter equation}
\label{sec:BSE}

Another important equation is satisfied by the second derivative of the 2PI effective action with respect to $G$:
\begin{equation} \label{eq:Hess-inv}
 \int_{u,v}\cF_{ (\mba , \mbb ) ; ( \mbc , \mbd )}(x,y,u,v) \f{\d^2 \G}{\d G_{\mbc  \mbd}(u,v)\d G_{\mbm \mbn}(w,z)}   = \mathbb{I}_{\mba \mbb ; \mbm \mbn}(x,y,w,z) \,,
\end{equation}
where we introduced the projector on symmetric bilocal matrices
\begin{equation}  \label{eq:symm-proj}
\mathbb{I}_{\mba \mbb ; \mbm \mbn}(x,y,w,z) = \frac{1}{2} \big(\delta_{\mba \mbm} \delta_{\mbb \mbn} \d(x-w)\d(y-z)+\delta_{\mba \mbn} \delta_{\mbb \mbm}\d(x-z)\d(y-w)\big)\,,
\end{equation}
and the \emph{forward four-point function}, i.e.\ the four-point function that is connected and 1PI in the $s$-channel ($\mba\mbb\to \mbc\mbd$):
\be \label{eq:4pt-fwd}
\begin{split}
\cF_{ (\mba , \mbb ) ; ( \mbc , \mbd )}(x,y,w,z)
= & \Braket{ \vph_\mba(x) \vph_\mbb(y) \vph_\mbc(w) \vph_\mbd(z)} - \Braket{ \vph_\mba(x) \vph_\mbb(y)} \Braket{ \vph_\mbc(w) \vph_\mbd(z)} \\
& - \int_{u,v} \Braket{ \vph_\mba(x) \vph_\mbb(y) \vph_\mbe(u)}G^{-1}_{\mbe  \mbf}(u,v) \Braket{ \vph_\mbf(v) \vph_\mbc(w) \vph_\mbd(z)} \,.
\end{split}
\ee
If the expectation values are evaluated at vanishing sources, \eqref{eq:Hess-inv} holds for $G$ on shell, i.e.\ for $G$ solving the SDE. A proof in the simplest case is given in Box~\ref{box:Hess-proof}.

\begin{BoxTypeA}[box:Hess-proof]{Box 4: Proof of the Hessian relation}

\noindent We prove \eqref{eq:Hess-inv} in the case of vanishing one- and three-point functions, $\la\vph\ra=\la \vph \vph \vph\ra=0$; the general case can be proved diagrammatically, or by relations of the type of footnote 11 of \cite{Cornwall:1974vz}.
We start by noticing that
\[
2 \f{\d e^{W[J,H]}}{\d H_{\mba\mbb}(x,y)} =  \f{\d^2 e^{W[J,H]}}{\d J_\mba(x) \d J_\mbb(y)}
\quad \Rightarrow \quad 2 \f{\d W}{\d H_{\mba\mbb}(x,y)} = \f{\d^2 W}{\d J_\mba(x) \d J_\mbb(y)} + \f{\d W}{\d J_\mba(x)}\f{\d W}{ \d J_\mbb(y)} \,.
\]
Differentiating this equation with respect to $H$, and setting $W_J=0$, we obtain
\[
2 \f{\d^2 W}{\d H_{\mba\mbb}(x,y) \d H_{\mbc\mbd}(w,z)} =  \f{\d^3 W}{\d J_\mba(x) \d J_\mbb(y) \d H_{\mbc\mbd}(w,z)} \,,
\]
while differentiating twice with respect to $J$, and again setting $W_J=0$, we have
\[
2 \f{\d^3 W}{\d H_{\mba\mbb}(x,y) \d J_\mbc(w) \d J_\mbd(z)} =  \f{\d^4 W}{\d J_\mba(x) \d J_\mbb(y) \d J_\mbc(w) \d J_\mbd(z)}
+  \f{\d^2 W}{\d J_\mba(x) \d J_\mbc(w)}\f{\d^2 W}{ \d J_\mbb(y) \d J_\mbd(z)}  +  \f{\d^2 W}{\d J_\mba(x) \d J_\mbd(z)}\f{\d^2 W}{ \d J_\mbb(y)  \d J_\mbc(w)}
\,.
\]
Eliminating the mixed derivative $W_{HJJ}$ between the last two equations, we get
\[\begin{aligned}
4 \f{\d^2 W}{\d H_{\mba\mbb}(x,y) \d H_{\mbc\mbd}(w,z)} = &\, \f{\d^4 W}{\d J_\mba(x) \d J_\mbb(y) \d J_\mbc(w) \d J_\mbd(z)}
+  \f{\d^2 W}{\d J_\mba(x) \d J_\mbc(w)}\f{\d^2 W}{ \d J_\mbb(y) \d J_\mbd(z)}  +  \f{\d^2 W}{\d J_\mba(x) \d J_\mbd(z)}\f{\d^2 W}{ \d J_\mbb(y)  \d J_\mbc(w)} \\
= & \, \cF_{ (\mba , \mbb ) ; ( \mbc , \mbd )}(x,y,w,z)
\,.
\end{aligned}\]
Finally, differentiating the second field equation in \eqref{eq:2PIeom} with respect to $G$, we have the analogue of \eqref{eq:1PI-hessians}:
\[
\f{\d^2 \G}{\d G_{\mba\mbb}(x,y) \d G_{\mbc\mbd}(w,z)} = \f12 \f{\d H_{\mba\mbb}(x,y)}{ \d G_{\mbc\mbd}(w,z)}
=\f12 \left( \f{ \d G_{\mbc\mbd}(w,z)}{\d H_{\mba\mbb}(x,y)} \right)^{-1}
= \f14 \left( \f{ \d^2 W}{\d H_{\mbc\mbd}(w,z) \d H_{\mba\mbb}(x,y)} \right)^{-1} \,.
\]
Combining the last two equations, we obtain \eqref{eq:Hess-inv}.
\end{BoxTypeA}

\begin{figure}[hbt]
\centering
\includegraphics[width=0.9\textwidth]{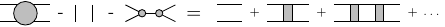}
 \caption{Graphical representation of $\cF$, combining \eqref{eq:4pt-fwd}, on the left-hand side, with \eqref{eq:4pt-fwd-ladder}, on the right-hand side. The grey disks with four and three legs represent the full four-point and three-point functions, respectively, while a grey rectangle, together with the two edges to its left, represents the Bethe--Salpeter kernel $K$. For simplicity, the graphs with crossed edges on the right are omitted.} \label{fig:F-ladder}
\end{figure}

On the other hand, from \eqref{eq:1loop+rest} we find
\be \label{eq:Hess-K}
\f{\d^2 \G}{\d G_{\mba  \mbb}(x,y)\d G_{\mbm \mbn}(w,z)}
   = \f12 \int_{u,v} G^{-1}_{\mba  \mbc}(x,u)G^{-1}_{\mbb \mbd}(y,v) \left(\mathbb{I}-K\right)_{\mbc \mbd ; \mbm \mbn}(u,v,w,z) \,,
\ee
where we introduced the four-point kernel $K$, also known as the \emph{Bethe--Salpeter kernel},
\be \label{eq:K-def}
K_{\mba \mbb ; \mbm \mbn}(x,y,w,z) =\int_{u,v}  G_{\mba  \mbc}(x,u)G_{\mbb \mbd}(y,v) \f{\d \Si_{\mbm\mbn}(w,z) }{\d G_{\mbc \mbd}(u,v)}  \,.
\ee
Combining \eqref{eq:Hess-inv} and \eqref{eq:Hess-K}, we obtain the Bethe--Salpeter equation (BSE):\footnote{More commonly, the name Bethe--Salpeter equation refers to the equation $\la\vph\vph \cO\ra = (\mathbb{I}-K)^{-1}\la\vph\vph \cO\ra_0$.}
\be \label{eq:4pt-fwd-ladder}
\cF_{ (\mba , \mbb ) ; ( \mbm , \mbn )}(x,y,w,z)
 = \int_{u,v} \left(\mathbb{I}-K\right)^{-1}_{\mba \mbb ; \mbc \mbd}(x,y,u,v) \left(G_{\mbc  \mbm}(u,w)G_{\mbd \mbn}(v,z) + G_{\mbc  \mbn}(u,z)G_{\mbd \mbm}(v,w) \right) \,.
\ee
This is an exact equation, with a nice graphical interpretation, shown in Fig.~\ref{fig:F-ladder}, that generalizes Fig.~\ref{fig:SD-usual} to the four-point function: since $\cF$ is 1PI in the $s$-channel, it can be written as a sum of ladders whose rungs are 2PI in the $s$-channel, i.e.\ as a geometric series in the Bethe--Salpeter kernel.

\subsection{Application to the \texorpdfstring{$O(N)$}{O(N)} model}
\label{sec:ON-2PI}

For the $O(N)$ model, the general definitions above then apply with
\be \label{eq:vec-G0}
G_{0,ab}^{-1}(x,y) = C^{-1}(x,y)\d_{ab}+ \f{g_0}{ N} (\phi_c\phi_c) \d_{ab}\d(x-y) + \f{2g_0}{ N} \phi_a\phi_b \d(x-y) \;,
\ee
\be \label{eq:vec-int}
S_{\rm int}[\phi,\vph] = \int_x \left(\f{g_0}{N} \phi_a\vph_a \vph_b\vph_b+ \f{g_0}{4 N} (\vph_a\vph_a)^2 \right)\;.
\ee
We assume that we are in the symmetric phase, and set $\phi=0$ and $G_{ab}(x,y)= \d_{ab} G(x,y)$. The 2PI effective action is then equivalently obtained by starting from $W[J=0,H_{ab}=\d_{ab}H]$ and performing the Legendre transform only with respect to $H$. The Feynman rules are those of the original perturbative expansion, with $G$ replacing $C$ and restricted to 2PI diagrams.
The first two terms of the effective action,
\be
\G[0,G] = \f12 \Tr[\ln G^{-1}] + \f12 \Tr[C^{-1}\cdot G] + \G_2[0,G]  \;,
\ee
both scale like $N$, while the last term can be expanded as
\be \label{eq:vec-expansion}
 \G_2[0,G] =  \G^{(1)}_2[G]  + \G^{(0)}_2[G] + \G^{(-1)}_2[G] +\dots \;,\qquad \text{with}\;\; \G^{(p)}_2[G] \sim N^p \;.
\ee

\begin{figure}[h]
\centering
 \includegraphics[width=3cm]{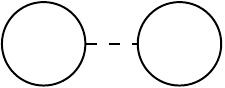}
\caption{The unique leading-order 2PI graph contributing to $\G_2$. Here, the dashed line just keeps track of the original vertex, as in Fig.~\ref{fig:vertex-decomp}, or it can be interpreted as the free HS propagator $C_\s$.}
\label{fig:vectorLO}
\end{figure}

As we have seen, a graph scales as $N^{1-\omega}=N^{\cV-\cE}$, hence the graphs contributing to $\G_2$ scale at most like $N$, and they do so only if they are trees in the intermediate field representation. On the other hand, they must be 2PI with respect to the original propagators, which implies that the tree cannot have loop vertices of degree greater than one, and thus cannot have more than one edge.
Therefore, only one graph contributes at leading order, namely the dumbbell graph (or figure-eight graph in the original representation), shown in Fig.~\ref{fig:vectorLO}.

Applying the Feynman rules for the 2PI effective action, this gives
\be
 \G^{(1)}_2[G] = \f{g_0}{4 N}  \int_x G_{aa}(x,x) G_{bb}(x,x) = N \f{g_0}{4}  \int_x G(x,x)^2 \; .
\ee
The corresponding field equation is the large-$N$ SDE for the two-point function:
\be
G^{-1}_{ab}(x,y) =  \left(C^{-1}(x,y) +  g_0 G(x,x) \delta(x-y)\right) \delta_{ab}\;.
\ee
In $d=0$, with $C=1$, we recover the tree-counting equation of Box~\ref{box:catalan}, while for $d\geq 1$ (with $C^{-1}=-\p^2+m^2$) the SDE simply leads to a renormalization of the mass (a finite one in $d=1$).

\begin{figure}[h]
\centering
 \includegraphics[width=.8\textwidth]{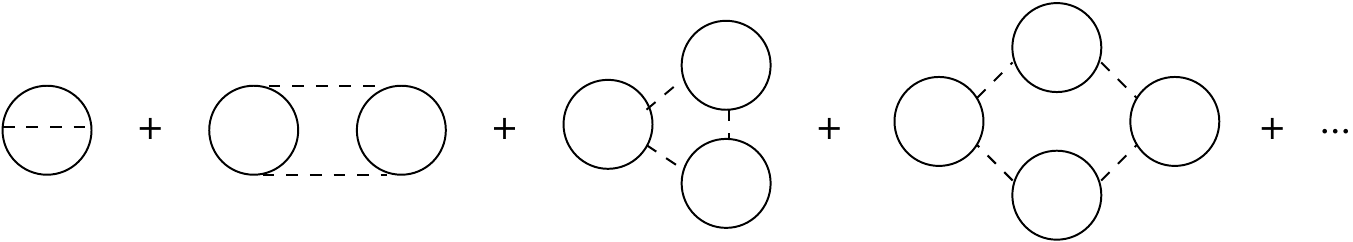}
\caption{The family of  next-to-leading order 2PI graphs contributing to $\G_2$. As before, the dashed line just keeps track of the original vertex, or it can be interpreted as the free HS propagator $C_\s$.}
\label{fig:vectorNLO}
\end{figure}

At next-to-leading order (NLO), we have the graphs with $\cE=\cV$ that satisfy the 2PI condition, i.e.\ the closed chains of bubbles depicted in Fig.~\ref{fig:vectorNLO}.

The NLO graphs form an infinite family, but thanks to their simple structure they can be summed. Introducing the kernel
\be \label{eq:vec-kernel}
\cK(x,y) = \f{g_0}{N} G_{ab}(x,y)G_{ba}(x,y)= g_0 G(x,y)^2\;,
\ee
we find
\be \label{eq:vec-NLO}
 \G^{(0)}_2[G] = \sum_{n\geq 1} \f{(-1)^{n+1}}{2n}  \Tr[\cK^n]= \f12 \Tr[\ln(\id+\cK)] \; .
\ee

\

\subsection{The \texorpdfstring{$\s$-$\vph$}{sigma-phi} representation of the 2PI effective action}
The 2PI formalism can also be applied to the mixed representation \eqref{eq:Z_phi-sigma}, introducing sources only for $O(N)$-invariant composite operators:
\be
e^{W[J_\s,H_\s,H_\vph]} = \int  d\m_{C_\vph} [\vph]   d\m_{C_\s} [\sigma]\,  e^{ \f{\im}{\sqrt{N}} \, \sigma \cdot \left(\vph^2+ \f{\k N}{g_0} \right) + J_\s \cdot\s  + \f12 \s\cdot H_\s \cdot \s + \f12 \vph_a\cdot H_\vph \cdot \vph_a} \,.
\ee
After the Legendre transform, we find
\be \label{eq:2PI-sigma-phi}
\begin{split}
\G[\mbs,G_\s,G_\vph] = & \int \dd x\, \left( \f{1}{g_0} \mbs^2 - \im \f{\k \sqrt{N}}{g_0} \mbs\right) + \f{N}{2} \Tr\Big[\Big(C^{-1}_\vph  -\f{2\,\im}{\sqrt{N}}\id\,\mbs\Big)\cdot G_\vph\Big] + \f{N}{2} \Tr[\ln G_\vph^{-1}] \\
& +\f{1}{g_0}\Tr[\id\cdot G_\s] +\f12\Tr[\ln G_\s^{-1}] +\G_2[G_\vph,G_\s] \,,
\end{split}
\ee
where, from an analogue of \eqref{eq:2PI-pathintegral},
\be
\G_2[G_\vph,G_\s] =
- \ln \int_{\rm 2PI} d\m_{G_\vph} [\vph]\,  d\m_{G_\s} [\sigma]\ e^{  \f{\im}{\sqrt{N}} \, \sigma \cdot \vph^2 } \,,
\ee
which is given diagrammatically by
\be
\G_2 = \; - \;\; \vcenter{\hbox{% vacuum2PI-vector: 2PI vacuum diagrams of the sigma-phi representation, up to order 1/N
\begin{tikzpicture}[scale=0.6, baseline={([yshift=-0.6ex]current bounding box.center)}]
  % leading order
  \draw[phiprop] (0,0) circle (1);
  \draw[sigmaprop] (-1,0) -- (1,0);
  \node at (2,0) {$-$};
  \node at (3.4,0) {$ %\dfrac{1}{N}
  \left[\vphantom{\rule{0pt}{1.0cm}}\right.$};
  % order 1/N: crossed sigma lines
  \begin{scope}[shift={(5,0)}]
    \draw[phiprop] (0,0) circle (1);
    \draw[sigmaprop] (135:1) -- (-45:1);
    \draw[sigmaprop] (45:1) -- (-135:1);
  \end{scope}
  \node at (6.8,0) {$+$};
  % order 1/N: two loops joined by three sigma lines
  \begin{scope}[shift={(10.5,0)}]
    \draw[phiprop] (-1.9,0) circle (1);
    \draw[phiprop] (1.9,0) circle (1);
    \draw[sigmaprop] ($(-1.9,0)+(35:1)$) -- ($(1.9,0)+(145:1)$);
    \draw[sigmaprop] (-0.9,0) -- (0.9,0);
    \draw[sigmaprop] ($(-1.9,0)+(-35:1)$) -- ($(1.9,0)+(-145:1)$);
  \end{scope}
  \node at (14,0) {$\left.\vphantom{\rule{0pt}{1.0cm}}\right]$};
  \node at (16,0) {$+\ O(1/N^2)$};
\end{tikzpicture}}} \;,
\ee
where the first term is of order $N^{0}$ and the terms in bracket are of order $N^{-1}$.
Here and below, the diagrams in this representation have a factor $2\im/\sqrt{N}$ per vertex, as in Fig.~\ref{fig:feynman-rules}, a $G_\s$ for a wiggly line, a $\d_{ab}G_\vph$ for a simple line, and they are divided by the symmetry factor: for example, the first term reads $\int_{x,y} G_\s(x,y) G_\vph(x,y)^2$, because the diagram  has symmetry factor $4$.

An advantage of the mixed representation is that only a finite number of 2PI diagrams contributes at each fixed order in $1/N$, while in the pure $\vph$ representation discussed above an infinite number of diagrams contributes already at order $N^0$.

The field equations $\d \G/\d\mbs = \d \G/\d G_\s  = \d \G/\d  G_\vph = 0$ translate into a set of self-consistent SDEs:
\ba \label{eq:vector-SDE}
& \mbs(x) = \f{\im \sqrt{N}}{2} \big( \k + g_0 \, G_\vph(x,x) \big)\,,\\
& G_\s^{-1}(x,y) =  \f{2}{g_0} \d(x-y) + 2  \f{\d \G_2}{\d G_\s(x,y)}  \,,\\
& G_\vph^{-1}(x,y) = C_\vph^{-1}(x,y) -\f{2\im}{\sqrt{N}} \mbs(x)  \d(x-y) + \f{2}{N}  \f{\d \G_2}{\d  G_\vph(x,y)} \,,
\ea
whose solutions give the basic correlators in the absence of sources,
\be
\mbs(x) = \la \s(x) \ra \,, \quad G_\s(x,y) = \la \s(x)\s(y)\ra - \la \s(x) \ra\la \s(y) \ra \,, \quad G_\vph(x,y) = \f{1}{N} \la \vph_a(x) \vph_a(y) \ra\,,
\ee
where we used $\la \vph_a(x)  \ra=0$.
Translation invariance implies that $\mbs(x)$ and $G_\vph(x,x)$ are constant (and typically divergent), and we can set $\mbs(x)=0$ by choosing $\k =-  g_0 \, G_\vph(x,x)$.
At large $N$ the last equation in \eqref{eq:vector-SDE} gives $G_\vph=C_\vph$, and we recover the condition on $\k$ for a vanishing saddle point found after \eqref{eq:saddle}.
At leading order, the derivatives of $\G_2$ are given by the bubble and the rainbow diagrams, respectively:
\be\label{eq:vecSigma}
2\f{\d \G_2}{\d G_\s} =  \; - \;\; \vcenter{\hbox{% bubble: one-loop phi bubble with two amputated sigma legs
\begin{tikzpicture}[scale=0.42, baseline={([yshift=-0.6ex]current bounding box.center)}]
  \draw[phiprop] (0,0) circle (1);
  \draw[sigmaprop] (-2.1,0) -- (-1,0);
  \draw[sigmaprop] (1,0) -- (2.1,0);
  \node[vtx, minimum size=2.5pt] at (-1,0) {};
  \node[vtx, minimum size=2.5pt] at (1,0) {};
  \draw (-2.1,0) node[cross=2pt] { };
  \draw (2.1,0) node[cross=2pt] { };
\end{tikzpicture}}} +O(1/N)\,,
\qquad
\f{2}{N} \f{\d \G_2}{\d G_\vph} =  \; - \;\; \vcenter{\hbox{% rainbow: phi line with a sigma propagator arc
\begin{tikzpicture}[scale=0.42, baseline={([yshift=-0.6ex]current bounding box.center)}]
  \draw[phiprop] (-2,0) -- (2,0);
  \draw[sigmaprop] (-1.3,0) arc (180:0:1.3);
  \node[vtx, minimum size=2.5pt] at (-1.3,0) {};
  \node[vtx, minimum size=2.5pt] at (1.3,0) {};
  \draw (-2,0) node[cross=2pt] { };
  \draw (2,0) node[cross=2pt] { };
\end{tikzpicture}}} +O(1/N^2)\,.
\ee
Notice that one needs to be careful in representing the derivatives of the 2PI effective action with respect to a propagator as the cutting of a line: symmetry factors (in this case $2$ and $1$ for the bubble and the rainbow diagrams, respectively) and Feynman rules conspire to give an extra factor of $2$.

Substituting \eqref{eq:vecSigma} in the second equation in \eqref{eq:vector-SDE} we reproduce the large-$N$ propagator $G_\s^{(0)}$ of Section~\ref{sec:HS-saddle}.

\subsection{Application to tensor models}
\label{sec:tensor-2PI}

\begin{figure}[hbt]
\centering
\includegraphics[width=0.6\textwidth]{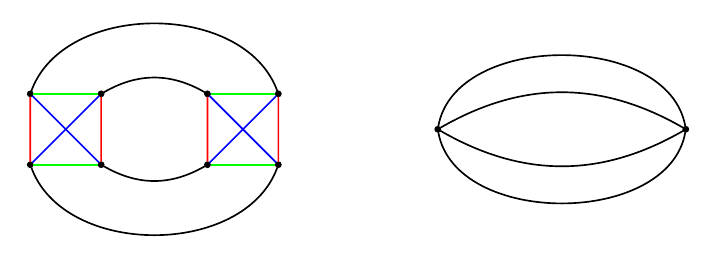}
 \caption{A vacuum 4-colored graph (left) built on two tetrahedral interactions, and the corresponding melonic Feynman diagram (right).} \label{fig:vacuum-2PI-melon}
\end{figure}

\begin{figure}[hbt]
\centering
\includegraphics[width=0.5\textwidth]{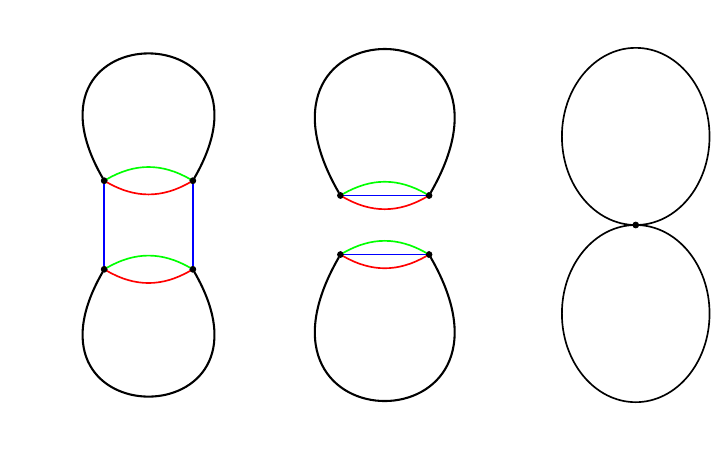}
 \caption{The two types of vacuum 4-colored graphs (left and center) corresponding to the figure-eight Feynman diagram (right) at leading order in $1/N$.} \label{fig:vacuum-2PI-8}
\end{figure}

The 2PI formalism is in general not very powerful for matrix models, as the class of 2PI planar diagrams is still too large.
It is instead particularly useful in the case of tensor models, such as the $O(N)^3$ model with interaction \eqref{eq:int-action-graph}.
In the symmetric phase $\phi=0$ of the $O(N)^3$ model, the full two-point function is diagonal in the tensor indices,
\be \label{eq:G-id}
G_{\mba\mbb}(x,y) = G(x,y)\, \d_{\mba\mbb}\,,
\ee
hence $\Tr\left[C^{-1} G\right]  = N^3 \int_{x,y} C^{-1}(x,y) G(y,x)$, and the one-loop trace is also of order $N^3$. Furthermore, as the propagator has the same index structure as in the free theory, the counting of powers of $N$ is the same as in the original perturbative expansion, and we have
\be \label{eq:KTCT-expansion}
\G_2[G] = \sum_{\omega\in \mathbb{N}_0/2} \G^{(3-\omega)}_2[G]   \,,\qquad \text{with}\;\; \G^{(p)}_2[G] \sim N^p \,.
\ee
As reviewed in Sec.~\ref{sec:tensor}, the leading order diagrams of the model are of the melon-tadpole type. Imposing on them the 2PI condition drastically reduces their number to just five: a melon with two tetrahedral bubbles (Fig.~\ref{fig:vacuum-2PI-melon}), and four figure-eight diagrams, three with one of the pillow bubbles and one with the double-trace bubble (Fig.~\ref{fig:vacuum-2PI-8}).
Moreover, as we do not include the mass term in the free part of the action, we also need the one-loop diagram with one two-valent vertex.\footnote{This might seem to contradict the statement that $\G_2 [G]$ contains only higher loops. That statement holds if $S_{\rm int}[\phi]$ contains only terms of order higher than two in $\phi$, which is not the case here, as the mass term is treated as a perturbation.}
As a result, the 2PI effective action at leading order in $1/N$ is
\be \label{eq:ON3_Gamma_2PI}
\G[G]  = N^3\left(\f12 \Tr[\ln G^{-1}] + \f12 \Tr[C^{-1}\cdot G] + \f{\k}{2} \int_x G(x,x)
+ \f{\l_p+\l_d}{4} \int_x G(x,x)^2 -\f{\l_t^2}{8}\int_{x,y} G(x,y)^4\right) \,.
\ee
Strikingly, at leading order in $1/N$ the full 2PI effective action can be written in closed form. This is another manifestation of the fact that the melonic limit of tensor models lies in between the planar limit of matrix models, for which a closed expression of the effective action is generally not available, and the cactus limit of vector models, for which a closed expression is available but has a less interesting ultralocal structure, lacking the last term of \eqref{eq:ON3_Gamma_2PI}. The melonic contribution is bilocal, and it leads to a physics very different from that of vector models; this is an important feature of melonic theories, which is also at the heart of the most interesting aspects of the Sachdev--Ye--Kitaev (SYK) model \cite{Maldacena:2016hyu}.

\subsubsection{Melonic two-point function}
\label{sec:2pt}

\begin{figure}[hbt]
\centering
\includegraphics[width=0.7\textwidth]{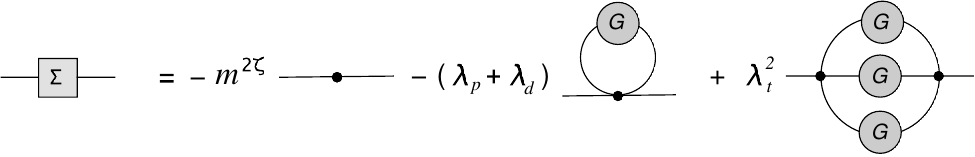}
 \caption{The self-energy $\Sigma(x,y)$ in \eqref{eq:SDE-LO}. As usual, external legs are drawn for pictorial purposes, but they are actually amputated.} \label{fig:full-quartic-Sigma}
\end{figure}

The melonic SDEs for the two-point function of the short-range and long-range quartic $O(N)^3$ models have been studied in \cite{Klebanov:2016xxf,Giombi:2017dtl} and \cite{Benedetti:2019eyl}, respectively.
Plugging \eqref{eq:ON3_Gamma_2PI} into \eqref{eq:SDeq-gen}, we find
\be \label{eq:SDE-LO}
G^{-1}(x,y) = C^{-1}(x,y) - \Sigma(x,y)
=C^{-1}(x,y) + \d(x-y) \left( \k +(\l_d +\l_p) G(x,x)\right) -\l_t^2 G(x,y)^3 \,,
\ee
with the self-energy represented in Fig.~\ref{fig:full-quartic-Sigma}.

In momentum space this becomes
\be\label{eq:SDE-p}
   G(p)^{-1} =   C(p)^{-1} + \k +( \lambda_p + \lambda_d ) \int_{q}    G(q) - \lambda_t^2    \int_{q_1,q_2}    G(q_1)  G(q_2)  G( p +q_1 + q_2  ) \; .
\ee
The bare mass can be tuned to cancel the tadpoles and the  $p=0$ limit of the melon integral.
For $C(p)^{-1}=p^2$ (i.e.\ $\zeta=1$), a simple power-counting argument shows that the solution admits two regimes \cite{Klebanov:2016xxf}: a free scaling regime in the ultraviolet, $G(p)^{-1}\sim p^2$, where $C(p)^{-1}$ dominates over the self-energy, and an anomalous scaling regime in the infrared, $G(p)^{-1}\sim p^{d/2}$, where the self-energy dominates.
Choosing instead $\zeta = d/4$, as in \cite{Benedetti:2019eyl}, to match the infrared conformal behavior, one finds the same scaling at all $p$.
Indeed, with $C(p)^{-1}=p^{d/2}$ and the bare mass tuned at criticality, the SDE is formally solved by $G(p) =  Z p^{-d/2}$, as can be seen by plugging this ansatz into \eqref{eq:SDE-p},
\be\label{eq:formal}
  \f{1}{ Z} p^{d/2} = p^{d/2}
    - \lambda_t^2 Z^3    \int_{q_1,q_2}   \;\frac{1}{q_1^{d/2}} \; \frac{1}{q_2^{d/2}} \; \left( \frac{1}{ ( p +q_1 + q_2  )^{d/2} } - \frac{1}{ ( q_1 + q_2  )^{d/2} }  \right) \; ,
\ee
and noticing that the double integral (the subtracted melon integral) gives, after rescaling $q_1$ and $q_2$ by $|p|$, a global factor $|p|^{2d - 3d/2 } = |p|^{d/2}$. Differently from the $\z=1$ case, there is a single regime, in which $\Sigma(p)$ and $C(p)^{-1}$ are of the same order in $p$.
The integrals in \eqref{eq:SDE-p} are divergent and require regularization and renormalization; the full procedure is detailed in \cite{Benedetti:2019eyl}. The final result is that \eqref{eq:formal} is satisfied in the limit in which the cutoffs are removed, with $ Z$ solving the algebraic equation\footnote{Because of the subtraction of the divergent term in \eqref{eq:formal}, the melon integral, which naively would seem positive, is negative for $d<4$.}
\be\label{eq:wave}
  Z = 1 -   \lambda_t^2 \frac{1}{(4\pi)^d } \;\frac{\Gamma \left( 1 -\frac{d}{4} \right) }{ \frac{d}{4}\Gamma\left( 3 \frac{d}{4}\right)}   Z^4\,.
\ee
For $\z=d/4$ and $d<4$, $ Z$ is finite: it is not a wave function renormalization, but rather the resummation of all the melonic insertions in the propagator.
In fact, the quartic equation \eqref{eq:wave} is well known in combinatorics: its solution is the generating function of the 4-Catalan (or order-4 Fuss-Catalan) numbers, which count rooted quaternary trees:
\be \label{eq:Catalan_series}
 Z(\l_t) = \sum_{n\geq 0} \f{1}{4n+1} \binom{4n+1}{n} u^n \,,  \qquad  u = -   \lambda_t^2 \frac{1}{(4\pi)^d } \;\frac{\Gamma \left( 1 -\frac{d}{4} \right) }{ \frac{d}{4}\Gamma\left( 3 \frac{d}{4}\right)} \,.
\ee
The appearance of 4-Catalan numbers is easily understood. Since the subtracted melon integral with propagators $C(p)=p^{-d/2}$ equals $u\, p^{d/2}$, any melonic insertion in an edge of a diagram simply multiplies its amplitude by $u$. Therefore, the sum of all the melonic two-point diagrams reduces to the combinatorial problem of counting melonic two-point diagrams. As we mentioned at the end of Sec.~\ref{sec:tensor}, the solution is given by the generating function of Fuss-Catalan numbers \cite{Bonzom:2011zz}.
From the known properties of this generating function, the series \eqref{eq:Catalan_series} has a finite radius of convergence, with a singular point at $u_c=3^3/4^4 \simeq 0.105$, reached at the purely imaginary value of $\l_t$
\be \label{eq:lambda_c}
\l_{t,c}^2 = - \f{3^3}{4^4}  \,\frac{ d (4\pi)^d  \Gamma\left( 3 \frac{d}{4}\right)}{4 \,\Gamma \left( 1 -\frac{d}{4} \right) } \,,
\ee
near which
\be\label{eq:singT}
 Z(\l_t) \underset{u \to u_c^-}{\approx} \frac{1}{3} \Bigl(4 -\sqrt{\frac{8}{3}}\sqrt{1-\frac{u}{u_c}}\Bigr) \, .
\ee

\subsubsection{Bethe--Salpeter kernel and fixed points}
\label{sec:tensor-FPs}

\begin{figure}[hbt]
\centering
\includegraphics[width=0.5\textwidth]{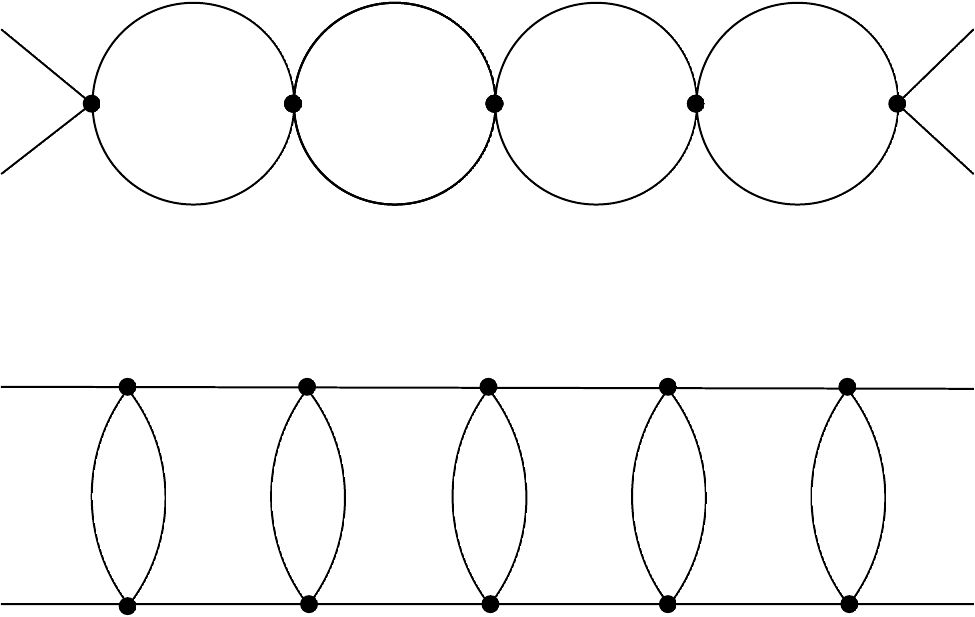}
 \caption{Two four-point diagrams contributing at leading order in $1/N$ for the tensor $O(N)^3$ model: a chain of bubbles built with pillow and double-trace interactions (top) and a ladder built with tetrahedron interactions (bottom). The full model has a mixture of the two.} \label{fig:chain-vs-ladder}
\end{figure}

The Bethe--Salpeter kernel is obtained by opening up one edge in the diagrams appearing in the SDE (Fig.~\ref{fig:full-quartic-Sigma}). Building the four-point function as a geometric series in the kernel, we obtain chains of bubbles from the tadpole, and ladders from the melon (Fig.~\ref{fig:chain-vs-ladder}).

\begin{figure}[hbt]
\centering
\includegraphics[width=0.6\textwidth]{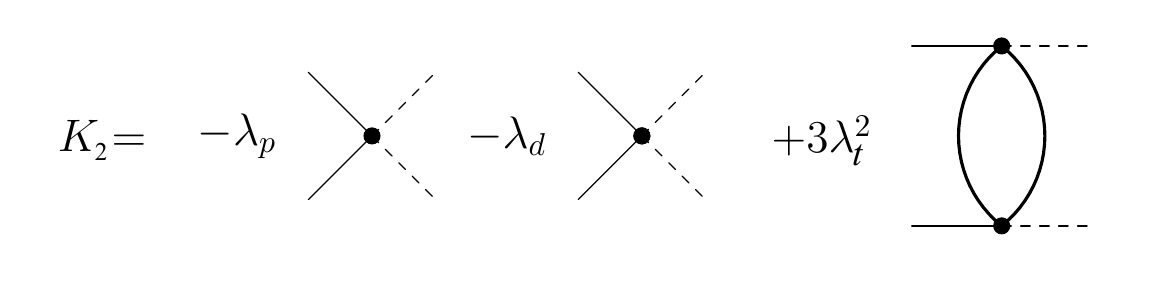}
 \caption{Graphical representation of the kernel $K_2$ in \eqref{eq:full-K}. Solid lines represent full two-point functions $G$, while dashed lines represent amputated external legs. The first two terms are based respectively on pillow and double-trace vertices, while the last one is based on a pair of tetrahedral vertices.} \label{fig:kernel}
\end{figure}

In the $O(N)^3$ model we need to deal with the contributions of the various couplings, and to find a basis of projectors in which the index structure of $\mathbb{I}-K$ can be inverted.
This is achieved by decomposing $K$ as
\be
\begin{split}
\label{eq:full-K}
K_{\mba\mbb; \mbc\mbd}(x_1,x_2,x_3,x_4) & = G(x_1,x_3) G(x_2,x_4) \Big(\l_t^2 \,  G(x_3,x_4)^2 -\lambda_1 \delta(x_3-x_4)\Big) \hat{P}^{(1)}_{\mba\mbb; \mbc\mbd} \\
& \quad + G(x_1,x_3) G(x_2,x_4)  \Big(3\l_t^2 \,  G(x_3,x_4)^2 -\lambda_2 \delta(x_3-x_4)\Big) \hat{P}^{(2)}_{\mba\mbb; \mbc\mbd} \\
& \equiv  K_1(x_1,x_2,x_3,x_4) \hat{P}^{(1)}_{\mba\mbb; \mbc\mbd} + K_2(x_1,x_2,x_3,x_4) \hat{P}^{(2)}_{\mba\mbb; \mbc\mbd}\,,
\end{split}
\ee
where we introduced the couplings $\lambda_1 = \lambda_p/3$ and $\lambda_2 = \lambda_d + \lambda_p$, and the orthogonal projectors
\begin{equation}
	\hat{P}^{(1)}_{\mba\mbb; \mbc\mbd} \, = \, 3 \big(\hat{\delta}^p_{\mba\mbb;\mbc\mbd} - \hat{\delta}^d_{\mba\mbb;\mbc\mbd}\big) \, , \qquad
	\hat{P}^{(2)}_{\mba\mbb; \mbc\mbd} \, = \, \hat{\delta}^d_{\mba\mbb;\mbc\mbd} \, ,
\end{equation}
written in terms of
\be \label{eq:deltas}
\hat{\delta}^p_{\mba\mbb;\mbc\mbd}=\frac{1}{3N^2}  \sum_{i=1}^3  \delta_{a^ic^i} \delta_{b^id^i} \prod_{j\neq i}  \delta_{a^jb^j}  \delta_{c^jd^j}\,,
\qquad \hat{\delta}^d_{\mba\mbb;\mbc\mbd}=\frac{1}{N^{3}} \,  \delta_{\mba \mbb}  \delta_{\mbc \mbd} \, .
\ee
As a consequence, the index structure of \eqref{eq:4pt-fwd-ladder} can be resolved:
\be \label{eq:4pt-fwd-ladder-inv}
\begin{split}
\cF_{ (\mba , \mbb ) ; ( \mbc , \mbd )}(x,y,w,z)
 = & \int_{u,v} \left(\mathbb{I}-K_1\right)^{-1}(x,y,u,v) \left(G(u,w)G(v,z) \hat{P}^{(1)}_{\mba\mbb; \mbc\mbd} + G(u,z)G(v,w) \hat{P}^{(1)}_{\mba\mbb; \mbd\mbc} \right) \\
 &+\hat{P}^{(2)}_{\mba\mbb; \mbc\mbd} \int_{u,v} \left(\mathbb{I}-K_2\right)^{-1}(x,y,u,v) \left(G(u,w)G(v,z) + G(u,z)G(v,w) \right) \,.
\end{split}
\ee
Expanding $(\mathbb{I}-K_i)^{-1}$ as a geometric series in $K_i$, one recognizes that \eqref{eq:4pt-fwd-ladder-inv} expresses the four-point function as a sum of mixtures of ladder and chain diagrams, built on the building blocks of Fig.~\ref{fig:kernel}. For $\l_t=0$ we would have the chain diagrams typical of vector models, while for $\l_p=\l_d=0$ we would have pure ladder diagrams (Fig.~\ref{fig:chain-vs-ladder}); when all couplings are turned on, we have in general ladders inside each bubble of the chains.

The expansion of \eqref{eq:4pt-fwd-ladder-inv} in powers of $K_i$ generates the perturbative expansion of the four-point function, and it is thus useful for renormalization. For example, it yields the all-order relation between the coupling $\l_1$ and its renormalized counterpart $g_1$; we only report the result here, referring to \cite{Benedetti:2019eyl} for the details.

In the long-range model with $\z=d/4$ and $d<4$, the kinetic term is nonlocal and there is no wave function renormalization. At large $N$, the latter would be the only possible source of a renormalization group flow for the tetrahedral coupling, which receives no radiative corrections at leading order; therefore, in the long-range case the tetrahedral coupling is exactly marginal at large $N$.
As a consequence, we can consider $d<4$ and not close to 4, for example $d=3$ or $d=2$, while still having the luxury of a small parameter, namely the marginal coupling. The combination of large $N$ and small tetrahedral coupling gives full control over the fixed points of the theory in any $d<4$.

\begin{figure}[hbt]
\centering
\includegraphics[width=0.45\textwidth]{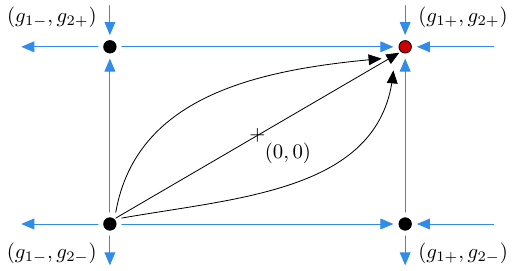}
\caption{Renormalization group trajectories between the fixed points in the $(g_1,g_2)$ plane. The red dot is the IR stable fixed point.}
\label{fig:trajectory}
\end{figure}

The beta functions of the renormalized couplings $g_1$ and $g_2$ associated to $\l_1$ and $\l_2$ decouple, and, as a consequence of the structure of the bare expansion, they can be written as
  \begin{align}
 \beta_{g_1} & =  \beta_0^{g} - 2 \beta_1^{g} \,  g_1 + \beta_2^{g} \, g_1^2 \,,
    \crcr
  \beta_{g_2} & =  \beta_0^{ \sqrt{3} g }- 2 \beta_1^{\sqrt{3} g } \,  g_2 + \beta_2^{ \sqrt{3} g }\,  g_2^2 \,,
  \end{align}
where $\beta_0^{ g}$, $\beta_1^{ g }$ and $\beta_2^{g}$ are power series in $g^2$, with $g=-\im g_t =-\im\l_t  Z(\l_t)^{2}$ and $ Z(\l_t)$ given in \eqref{eq:Catalan_series}.
The fact that the beta functions are quadratic polynomials in $g_i$ is not the result of an approximation: it is the full result at large $N$, the contributions of diagrams with arbitrarily many loops being contained in the $g$-dependent coefficients.
At lowest order in $g$, the coefficients are
\begin{align}
 &\beta_0^{g} =
 - \frac{2}{ (4\pi)^{d/2} \Gamma(d/2)} g^2+  \mathcal{O}(g^4) \,,\crcr
& \beta_1^{ g} =   -
\frac{2}{ (4\pi)^{d} \Gamma(d/2)^2}\bigg[ \psi(1) + \psi(d/2) - 2 \psi(d/4) \bigg] g^2 + \mathcal{O}(g^4) \,, \\
&  \beta_2^{ g} = \frac{2}{ (4\pi)^{d/2} \Gamma(d/2)} + \mathcal{O}(g^2) \,, \nonumber
\end{align}
where $\psi(z)$ denotes the digamma function.
The beta function $\beta_{g_1}$ admits two fixed points,
   \begin{align} \label{eq:FP}
 g_{1\pm} =  \frac{ \beta_1^{g} \pm \sqrt{ (\beta_1^{g})^2 -\beta_0^{g}\beta_2^{g} }  }{\beta_2^{g}}
  = \pm\sqrt{g^2} +  \mathcal{O}(g^2) \; ,
   \end{align}
and $\beta_{g_2}$ admits two fixed points of the same form, with $g^2\to 3g^2$.
 The corresponding critical exponents are
 \begin{align}  \beta'_{g_1}( g_{1\pm}) &= \pm 2\sqrt{ (\beta_1^{g})^2 -\beta_0^{g}\beta_2^{g} }
     = \pm \sqrt{g^2} \frac{4}{ (4\pi)^{d/2} \Gamma(d/2)} +  \mathcal{O}(g^3)\,, \\
     \label{eq:exp}
  \beta'_{g_2}( g_{2\pm}) &= \pm 2\sqrt{ (\beta_1^{\sqrt{3}g})^2 -\beta_0^{\sqrt{3}g}\beta_2^{\sqrt{3}g} }
     = \pm \sqrt{3 g^2} \frac{4}{ (4\pi)^{d/2} \Gamma(d/2)} +  \mathcal{O}(g^3)\,,
 \end{align}
 which are real for $g\in\mathbb{R}$, i.e.\ for purely imaginary $\l_t$.
The model has therefore four fixed points, each of which actually defines a line parameterized by $g$ in the $(g_1,g_2)$ plane.
One of them, namely $(g_{1+},g_{2+})$, is IR stable, one is UV stable, and two are saddles (Fig.~\ref{fig:trajectory}).
For $g\to 0$, they all merge into the trivial fixed point: at $g=0$, nontrivial fixed points can only be obtained by moving away from marginality, i.e.\ by taking $4\zeta-d=\epsilon>0$.

%%%%%%%%%%%%%%%%%%%%%%%%%%%%%%%%%%%%%%%%%%%%%%%%%%%%%%%%
\section{Conformal methods at large \texorpdfstring{$N$}{N}}
\label{sec:conformal}
%%%%%%%%%%%%%%%%%%%%%%%%%%%%%%%%%%%%%%%%%%%%%%%%%%%%%%%%

\subsection{Elements of conformal field theory}
\label{sec:CFT}

A Euclidean conformal field theory (CFT) is a $d$-dimensional Euclidean field theory invariant under the global conformal group $SO(d+1,1)$; general references are \cite{DiFrancesco:1997nk,Rychkov:2016iqz,Simmons-Duffin:2016gjk,Poland:2018epd}.
CFTs in $d=2$ have a much bigger symmetry, unless they are nonlocal CFTs, such as the fixed point of a long-range model \cite{Paulos:2015jfa}, in which case only the global $SO(3,1)$ remains.
In the following we will only use properties associated to the global conformal group, irrespective of dimension.

Local operators in a CFT are organized into primaries and descendants, which we assume to be real; their correlators are real-analytic functions away from coincident points.
A \emph{primary} operator $\cO_i$ is labeled by a scaling dimension $\D_i$ and a finite-dimensional irreducible representation $\r_i$ of $SO(d)$, and transforms under a conformal map as
\be \label{eq:primary}
\cO_i(x) \to \Omega(x)^{-\D_i} \cR_{\r_i} \cO_i(x) \,,
\ee
where $\cR_{\r}$ is the matrix representing the corresponding rotation in the representation $\r$, and $\Omega(x)$ is the local scale factor.
\emph{Descendant} operators are derivatives of primaries, with dimension $\D_i+n$ for $n$ derivatives, and their correlation functions are derivatives of those of the primaries. A primary and its descendants form a lowest-weight representation of the conformal algebra, with the generators of translations $P_\m$ acting as raising operators and those of special conformal transformations $K_\m$ as lowering operators.

Restricting for simplicity to scalar primaries, \eqref{eq:primary} implies that their correlators satisfy
\be
\la \cO_1(x'_1) \ldots \cO_n(x'_n) \ra = \Omega(x_1)^{-\D_1} \ldots \Omega(x_n)^{-\D_n} \la \cO_1(x_1) \ldots \cO_n(x_n) \ra \,,
\ee
which strongly constrains them. The one-point functions must be constant by translation invariance and scale covariant, hence $\la \cO_i(x) \ra = \d_{\D_i,0}$. The two-point functions depend only on $|x_{ij}|$, with $x_{ij}\equiv x_i-x_j$, are power laws by scale invariance, and are diagonal by special conformal invariance:
\be
\la \cO_i(x_1) \cO_j(x_2) \ra = \f{\d_{i,j}}{|x_{12}|^{2\D_i}} \, .
\ee
The three-point functions are fixed up to a constant $c_{ijk}$, the structure constant or OPE coefficient:
\be
\la \cO_i(x_i) \cO_j(x_j) \cO_k(x_k) \ra = \f{ c_{ijk} }{ |x_{ij}|^{\D_i+\D_j-\D_k} |x_{jk}|^{\D_j+\D_k-\D_i} |x_{ki}|^{\D_k+\D_i-\D_j}} \,.
\ee
An undetermined function appears for the first time in the four-point functions, as with four points we can form the conformally invariant cross ratios
\be
u = \f{ x_{12}^2\, x_{34}^2}{x_{13}^2\, x_{24}^2} \, , \qquad v = \f{ x_{14}^2\, x_{23}^2}{x_{13}^2\, x_{24}^2} \, ,
\ee
in terms of which
\be
\la \cO_1(x_1) \cO_2(x_2) \cO_3(x_3) \cO_4(x_4) \ra = F(u,v) \prod_{i<j} |x_{ij}|^{\D/3-\D_i-\D_j} \, , \qquad \D=\sum_{i=1}^4\D_i \,.
\ee
%

%\paragraph{Operator product expansion.}
All the correlators of a CFT can in principle be reconstructed from the spectrum $\{\D_i,\r_i\}$ and the structure constants $\{c_{ijk}\}$, which together form the \emph{CFT data}. This is a consequence of the operator product expansion (OPE), according to which, inside any correlator,
\be
\cO_i(x_1) \cO_j(x_2) = \sum_{k \in \{\text{primaries}\} } c_{ijk}\, C_{ijk}(x_{12},\p_2)\, \cO_k(x_2) \, ,
\ee
where the differential operators $C_{ijk}(x_{12},\p_2)$ are completely fixed by the spectrum.
Importantly, in a CFT the OPE is not just an asymptotic expansion, as in generic quantum field theories, but a convergent one, as long as all the other operators $\cO_n(x_n)$ in the correlator are inserted farther away, i.e.\ $|x_{1n}|>|x_{12}|$.
Using the OPE on the first two and on the last two operators of a four-point function, and the orthogonality of two-point functions, we obtain
\be
\la \cO_i(x_1) \cO_j(x_2) \cO_m(x_3) \cO_n(x_4) \ra = \sum_k  c_{ijk}\, c_{mnk} \,\cG^{\D_i\D_j\D_m\D_n}_{\D_k,J_k}(x_1,x_2,x_3,x_4) \,,
\ee
where $\cG^{\D_i\D_j\D_m\D_n}_{\D_k,J_k}$ is the \emph{conformal block} associated to the exchange of the primary $\cO_k$ of spin $J_k$ and of its descendants.

%\paragraph{Unitarity.}
Unitarity puts several constraints on the CFT data. In particular, it requires the OPE coefficients to be real and it implies lower bounds on the conformal dimensions. For a scalar, the bound is $\D\geq (d-2)/2$: the free scalar has the lowest dimension allowed for a scalar in a unitary CFT, and thus the anomalous dimension of an interacting scalar must be positive.

%\paragraph{Shadow transform.}
The \emph{shadow} of a primary $\cO$ of dimension $\D$ is a fictitious operator $\tilde{\cO}$ of dimension $\wtD = d-\D$. It is unphysical, in the sense that in general it does not belong to the CFT spectrum: it does not appear in the OPE of other operators, and for a CFT constructed from a Lagrangian field theory one can typically check that there is no local operator of such dimension.
However, we have seen that $d-\D$ is the scaling exponent of the functional inverse of $1/|x|^{2\D}$. Therefore, if the full two-point function of $\vph$ is conformal, with appropriate normalization, we have
\be
G(x,y) = \la \vph(x)\vph(y)\ra = \f{c(\D_\vph)}{|x-y|^{2\D_\vph}} \quad \Rightarrow \quad G^{-1}(x,y) = \f{c(d-\D_\vph)}{|x-y|^{2(d-\D_\vph)} } \equiv \la \vpht(x)\vpht(y)\ra\,,
\ee
i.e.\ the inverse two-point function can be interpreted as the two-point function of the shadow operator.
Moreover, the amputation of an external leg of a conformal correlator gives another conformal correlator in which the amputated operator is replaced by its shadow,
\be
\int \dd y\, G^{-1}(x_1,y)  \la \vph(y)\vph(x_2) \ldots \vph(x_n)\ra = \la \vpht(x_1)\vph(x_2) \ldots \vph(x_n)\ra \,,
\ee
that is, amputation acts as a shadow transform.

%\paragraph{Double-trace deformations.}
Consider a large-$N$ CFT with a single-trace scalar operator $\cO$ of dimension $\D\in (d/2-1,d/2)$. The lower bound is the unitarity bound, while the upper bound ensures that the double-trace operator $\cO^2$ is relevant at large $N$, as by large-$N$ factorization\footnote{Large-$N$ factorization has recently been shown to fail in tensor models \cite{Gurau:2025evo}, but only for invariants of rather high order, hence irrelevant operators of large dimension.}
\be
\la \cO(x)^2 \cO(y)^2 \ra \sim \la \cO(x) \cO(y) \ra^2 \propto \f{1}{|x-y|^{4\D}} \, .
\ee
Gubser and Klebanov have shown by a simple argument that at large $N$ the renormalization group flow triggered by deforming the CFT by $\cO^2$ ends at an IR fixed point where $\cO$ is replaced by its shadow \cite{Gubser:2002vv}.
This applies in particular to the $O(N)$ model, with $\cO=\vph^2$: perturbing the free theory by $(\vph^2)^2$, we flow in the IR to a fixed point where $\vph^2$ is replaced by its shadow, which in this case is $\s$ (indeed, from the mixed action \eqref{eq:S_phi-sigma}, the dimensions of $\s$ and $\vph^2$ must add up to $d$ at the fixed point).
This can be checked explicitly. The sum of bubbles is a geometric series in Fourier space, hence
\begin{equation}
    \la \vph^2(x_1) \vph^2(x_2) \ra
    \propto \int \f{d^d p}{(2\pi)^d}\, e^{\im p\cdot x_{12}} \f{B(p)}{1+g_0 B(p)} \; ,
\end{equation}
which vanishes for $g_0\to\infty$. The two-point function of $\s$ is instead obtained by replacing $B(p)\to g_0$ in the numerator (it coincides with \eqref{full p sigma prop}), and it remains finite in the limit. Thus $\vph^2$ drops out of the spectrum and is replaced by its shadow $\s$ at the interacting fixed point.

\subsection{Self-consistent solution of the Schwinger--Dyson equations}
\label{sec:SDEsol}

In the strict $N\to\infty$ limit, the SDEs \eqref{eq:vector-SDE} of the $O(N)$ model admit the consistent conformal solution
\be
G_\vph(x,y) = C_\vph(x,y)= \frac{c(d/2-\z)}{|x-y|^{d-2\z}}\,, \qquad G_\s(x,y) = \f{b(d/2-\z)}{|x-y|^{4\z}} \,,
\ee
in the limit $g_0 \to \infty$ (or, equivalently, in the infrared limit $p\to 0$, where $G_\s^{-1}\sim p^{d-4\z}$ dominates over $1/g_0$). That is, $\D_{\vph}=d/2-\z$ and $\D_\s = 2\z$, as found in Section~\ref{sec:HS-RG}.

At next-to-leading order \cite{Vasiliev:1981yc,Vasiliev:1981dg,Vasiliev:1982dc}, we keep the order-$1/N$ term in the SDE for $G_\vph$, i.e.\  the rainbow diagram from \eqref{eq:vecSigma},
and we tune again to the conformal limit taking $g_0 \to \infty$:
\ba
& G_\s^{-1} =  -  \; \vcenter{\hbox{% bubble: one-loop phi bubble with two amputated sigma legs
\begin{tikzpicture}[scale=0.42, baseline={([yshift=-0.6ex]current bounding box.center)}]
  \draw[phiprop] (0,0) circle (1);
  \draw[sigmaprop] (-2.1,0) -- (-1,0);
  \draw[sigmaprop] (1,0) -- (2.1,0);
  \node[vtx, minimum size=2.5pt] at (-1,0) {};
  \node[vtx, minimum size=2.5pt] at (1,0) {};
  \draw (-2.1,0) node[cross=2pt] { };
  \draw (2.1,0) node[cross=2pt] { };
\end{tikzpicture}}} \,,\\
& G_\vph^{-1} = C_\vph^{-1} - \; \vcenter{\hbox{% rainbow: phi line with a sigma propagator arc
\begin{tikzpicture}[scale=0.42, baseline={([yshift=-0.6ex]current bounding box.center)}]
  \draw[phiprop] (-2,0) -- (2,0);
  \draw[sigmaprop] (-1.3,0) arc (180:0:1.3);
  \node[vtx, minimum size=2.5pt] at (-1.3,0) {};
  \node[vtx, minimum size=2.5pt] at (1.3,0) {};
  \draw (-2,0) node[cross=2pt] { };
  \draw (2,0) node[cross=2pt] { };
\end{tikzpicture}}}  \,.
\ea
One then makes the conformal ansatz
\be
G_\vph(x,y) =  \frac{A}{|x-y|^{2\D_\vph}}\,, \qquad G_\s(x,y) = \f{B}{|x-y|^{2\D_\s}} \,, \qquad
\D_{\vph}=\f{d}{2}-\z +\f{\eta}{2} \,, \qquad \D_\s = 2\z - \eta-\chi \,,
\ee
and determines the anomalous dimension $\eta=\sum_{q>0} \eta_q N^{-q}$ by solving the SDEs self-consistently. At this order, we have $\chi=0$, i.e.\ the shadow relation $2\D_{\vph}+\D_\s=d$ between $\vph^2$ and $\s$ is satisfied.
It is convenient to write the inverse of a conformal two-point function as
\be
\left(\f{A}{|x|^{2\D}}\right)^{-1} = \f{q(\D)}{A\, |x|^{2(d-\D)}} \,, \qquad q(\D) = c(\D)\, c(d-\D) \,.
\ee

Two cases must be distinguished. In the short-range model ($\z=1$), a positive $\eta_1$ requires discarding the $C_\vph^{-1}$ term in the SDE for $G_\vph$, which is justified in the infrared, where $p^2\ll p^{2-\eta}$. The SDEs then reduce to the algebraic conditions
\be
q(\D_{\vph})-4\f{A^2B}{N}=0\,, \qquad q(\D_\s)-2\, A^2B=0\,,
\ee
which fix $A^2B$ and $\eta_1$:
\be
\eta_1 = -\f{4\,\G(d-2)}{\G(\f{d}{2}-2)\,\G(2-\f{d}{2})\,\G(\f{d}{2}-1)\,\G(\f{d}{2}+1)} \,,
\ee
giving for example $\eta_1=8/(3\pi^2)$ in $d=3$.
In the long-range model ($d/4<\z<1$), the absence of wave function renormalization implies $\eta=0$, and the $C_\vph^{-1}$ term must be kept. The SDEs become
\be
q(\D_{\vph}) \left(1-\f{A}{c(\D_{\vph})}\right)-4\f{A^2B}{N}=0\,, \qquad q(\D_\s)-2\,A^2B=0\,,
\ee
which fix $A=A_0+A_1/N+\ldots$ and $B$, with
\be
A_0 =c(\D_{\vph})\,, \qquad A_1=\frac{ (d-4 \zeta)\, \Gamma (-\zeta)\, \Gamma (2 \zeta)\, \sin \left(\frac{\pi}{2}   (d-4 \zeta)\right) \Gamma (d-2 \zeta)}{\pi ^{\frac{d}{2}+1}\, 4^{\zeta}\,\Gamma \left(\frac{d}{2}+\zeta\right)} \,.
\ee

\subsection{Conformal partial wave expansion}
\label{sec:CPW}

We now review the conformal partial wave expansion (CPWE), which gives a nonperturbative meaning to the BSE in the conformal limit. The main results on conformal partial waves are due to Dobrev et al.\ \cite{Dobrev:1976vr,Dobrev:1975ru,Dobrev:1977qv} (see also \cite{Simmons-Duffin:2017nub,Liu:2018jhs,Karateev:2018oml}); we mostly follow the notation of \cite{Benedetti:2021qyk}, where a more general and detailed review can be found.

The main point is that, in the conformal limit, the Bethe--Salpeter kernel $K(x_1,x_2,x_3,x_4)$ of scalar fields of dimension $\D$ admits eigenfunctions with the structure of conformal three-point functions:
\be \label{eq:3pt}
\la \vph(x_3) \vph(x_4) \cO_h^{\m_1 \cdots \m_J}(x_0) \ra_{\rm cs} =
\f{  \cS^{\m_1\cdots \m_J}_{\n_1\cdots \n_J} \, Z^{\n_1} \cdots Z^{\n_J} }{ |x_{34}|^{2\D-h} |x_{30}|^{h} |x_{40}|^{h} } \,, \qquad
 Z^{\m} = \f{|x_{30}||x_{40}|}{|x_{34}|} \left(\f{x_{30}^{\m}}{|x_{30}|^2} - \f{x_{40}^{\m}}{|x_{40}|^2}\right) \,,
\ee
where $\cS^{\m_1\cdots \m_J}_{\n_1\cdots \n_J}$ is the projector on the symmetric traceless part of rank-$J$ tensors. The eigenvalue equation reads
\be \label{eq:eigK}
\int_{x_3x_4} \, K(x_1,x_2,x_3,x_4) \, \la \vph(x_3) \vph(x_4) \cO_h^{\m_1 \cdots \m_J}(x_0) \ra_{\rm cs}
= k(h,J) \, \la \vph(x_1) \vph(x_2) \cO_h^{\m_1 \cdots \m_J}(x_0) \ra_{\rm cs} \,.
\ee
The subscript ``cs'' stands for conformal structure: the three-point function is just a notation for the right-hand side of \eqref{eq:3pt}, with no structure constant, and the operator $\cO_h^{\m_1 \cdots \m_J}$, of dimension $h$ and in the spin-$J$ symmetric traceless representation of $O(d)$, is in general not part of the spectrum of the CFT.
Equation \eqref{eq:eigK} follows from the conformal transformation properties of $K$: being amputated on the right, $K$ transforms as $\la \vph(x_1)\vph(x_2) \vpht(x_3) \vpht(x_4)\ra$, hence the left-hand side of \eqref{eq:eigK} transforms as a three-point function at $x_1$, $x_2$ and $x_0$. As the conformal structure of a three-point function is unique, it must be proportional to the right-hand side.

%\paragraph{Completeness.}
With the normalization factor
\be \label{eq:norm3pt}
\cN^{\D}_{h,J} =  \f{2^{(2\D+h+J)/2}}{(2\pi)^{d/2}} \left(  \frac{\G(\tfrac{\htilde+J+2\D-d}{2}) \G(\tfrac{h+J+2\D-d}{2})  }{ \G(\tfrac{\htilde+J-2\D+d}{2}) \G(\tfrac{h+J-2\D+d}{2}) }   \right)^{1/2}\frac{\G(\tfrac{h+J }{2})}{ \G(\tfrac{\htilde+J}{2})  } \,,
\ee
where $\htilde=d-h$ is the dimension of the shadow operator, the three-point functions \eqref{eq:3pt} with ${\rm Re}(\D)\in (d/4,3d/4)$ form a complete and orthonormal basis in an appropriate space of bilocal functions \cite{Dobrev:1976vr,Dobrev:1977qv}. The basis elements are labeled by the spin $J\in \mathbb{N}_0$, the position $x_0\in \mathbb{R}^d$, and the dimension $h\in \cP_+$, where
\be \label{eq:principal-series}
\cP_+ = \left\{ h \Bigm| h=\f{d}{2}+\im r,\, r\in\mathbb{R}_+ \right\}
\ee
labels the so-called principal series representations of $SO(d+1,1)$. The space of bilocal functions $\cV_\D$ consists of the smooth functions $f(x_1,x_2)$ with $(f,f)<\infty$ for the scalar product
\be \label{eq:scalar-prod}
(f_1 , f_2) =  \int_{x_1\ldots x_4 } \overline{f_1(x_1,x_2)}\,  G^{-1}(x_1,x_3) G^{-1}(x_2,x_4)\, f_2(x_3,x_4) \,,
\ee
and satisfying the asymptotic condition $f(x_1,x_2) \sim |x_1|^{-2\D}$ for $|x_1|\to\infty$, and similarly for $|x_2|\to\infty$. Here, $G(x,y) =c(\D) / |x-y|^{2\D}$ is the full two-point function of $\vph$, and the bilocal functions are not assumed to have any symmetry under exchange of their arguments.
Similarly, one introduces the shadow space $\cV_{\wtD}$, with the basis of three-point functions defined as above but with $\D$ replaced by $\wtD=d-\D$, and with $G^{-1}$ replaced by $G$ in the scalar product.
The completeness relation reads
\be \label{eq:res-id-nonsymm}
\mathbb{I}(x_1,x_2,x_3,x_4) \equiv  \d(x_1-x_3)\d(x_2-x_4)
=  \sum_{J\in \mathbb{N}_0}  \int_{\f{d}{2}}^{\f{d}{2}+\im\infty}  \f{{\rm d}h}{2\pi\im}\, \r(h,J) \, \cN^{\D}_{h,J}  \cN^{\wtD}_{\htilde,J} \, \Psi_{h,J}^{\D,\D,\wtD,\wtD}(x_1,x_2,x_3,x_4)  \,,
\ee
in the distributional sense when acting from the left (integrating over $x_3$ and $x_4$) on $\cV_{\D}$, or from the right on $\cV_{\wtD}$.
Here we introduced the Plancherel weight
\be
\r(h,J) = \f{\G(\tfrac{d}{2}+J)}{2 (2\pi)^{d/2} J!} \f{\G(\htilde-1)\G(h-1)}{\G(\f{d}{2}-h)\G(\f{d}{2}-\htilde)} (h+J-1) (\htilde+J-1) \,,
\ee
and the \emph{conformal partial wave}
\be \label{eq:CPW}
 \Psi_{h,J}^{\D,\D,\wtD,\wtD}(x_1,x_2,x_3,x_4) = \int \dd  z \, \la \vph(x_1) \vph(x_2) \cO_h^{\m_1\cdots \m_J}(z) \ra_{\rm cs}\la \vpht(x_3) \vpht(x_4) {\cO}_{\htilde}^{\m_1\cdots \m_J}(z)\ra_{\rm cs} \,,
\ee
and the product of normalization factors simplifies to $\cN^{\D}_{h,J}  \cN^{\wtD}_{\htilde,J} = 2^{3d/2+J}/(2\pi)^{d}$.

Any endomorphism $\cE:\cV_\D \to \cV_\D$ given by a conformal kernel can be diagonalized by convolution with the resolution of the identity:
\be
\cE(x_1,x_2,x_3,x_4)
=  \sum_{J\in \mathbb{N}_0}  \int_{\f{d}{2}}^{\f{d}{2}+\im\infty}  \f{{\rm d}h}{2\pi\im} \r(h,J) \, \L_{\cE}(h,J) \, \cN^{\D}_{h,J}  \cN^{\wtD}_{\htilde,J} \, \Psi_{h,J}^{\D,\D,\wtD,\wtD}(x_1,x_2,x_3,x_4) \,,
\ee
where $\L_{\cE}(h,J)$ is the eigenvalue of $\cE$, defined in a similar way as $k(h,J)$ in \eqref{eq:eigK}.
Using the relation between conformal partial waves and conformal blocks \cite{Simmons-Duffin:2017nub},
\be \label{eq:CPW-block}
\Psi_{h,J}^{\D,\D,\wtD,\wtD} =  \left(-\tfrac{1}{2}\right)^J  \Big(  S_{\htilde,J}\, \cG_{h,J}^{\D,\D,\wtD,\wtD} +    S_{h,J}\, \cG_{\htilde,J}^{\D,\D,\wtD,\wtD} \Big) \,, \qquad
S_{h,J} =\f{\pi^{d/2} \G(h-\f{d}{2}) \G(h+J-1) \G(\f{\htilde+J}{2})^2}{\G(h-1) \G(d-h+J) \G(\f{h+J}{2})^2} \,,
\ee
and the symmetry of $\r(h,J) \, \cN^{\D}_{h,J}  \cN^{\wtD}_{\htilde,J}$ under the shadow reflection $h\to\htilde$, we can extend the integration to the whole principal series and keep only one conformal block:
\be
\cE(x_1,x_2,x_3,x_4) =
 \sum_{J\in \mathbb{N}_0}  \left(-\tfrac{1}{2}\right)^J \int_{\f{d}{2}-\im\infty}^{\f{d}{2}+\im\infty}  \f{{\rm d}h}{2\pi\im} \r(h,J)\, \L_{\cE}(h,J) \, \cN^{\D}_{h,J}  \cN^{\wtD}_{\htilde,J} \, S_{\htilde,J}\, \cG_{h,J}^{\D,\D,\wtD,\wtD}(x_1,x_2,x_3,x_4) \,.
\ee
Convoluting the last two arguments of $\cE$ with the inverse metric, we obtain an operator mapping $\cV_{\wtD}$ to $\cV_{\D}$, with a similar expansion, except that the $\wtD$ labels are replaced by $\D$:
\be \label{eq:4ptCPW}
\begin{split}
\int_{y_3,y_4} \, \cE(x_1,x_2,y_3,y_4)\, G(y_3,x_3) G(y_4,x_4)
&=  \sum_{J\in \mathbb{N}_0}  \int_{\f{d}{2}}^{\f{d}{2}+\im\infty}  \f{{\rm d}h}{2\pi\im} \r(h,J) \, \L_{\cE}(h,J) \, \cN^{\D}_{h,J}  \cN^{\D}_{\htilde,J} \, \Psi_{h,J}^{\D,\D,\D,\D}(x_1,x_2,x_3,x_4) \\
&=\sum_{J\in \mathbb{N}_0}  \left(-\tfrac{1}{2}\right)^J \int_{\f{d}{2}-\im\infty}^{\f{d}{2}+\im\infty}  \f{{\rm d}h}{2\pi\im} \r(h,J)\, \L_{\cE}(h,J) \, \cN^{\D}_{h,J}  \cN^{\D}_{\htilde,J} \, S_{\htilde,J}\, \cG_{h,J}^{\D,\D,\D,\D}(x_1,x_2,x_3,x_4)\,.
\end{split}
\ee
In this case the product of normalization factors contains a ratio of gamma functions, with its own poles:\footnote{These poles do not cross the principal series as long as $\D>d/4$. Similarly, the poles of $\cN^{\wtD}_{h,J}  \cN^{\wtD}_{\htilde,J}$ stay away from $h=d/2$ for $\D<3d/4$. Together, these two conditions explain the condition on $\D$ stated below \eqref{eq:norm3pt}.}
\be \label{eq:prod-cN-2}
\cN^{\D}_{h,J} \cN^{\D}_{\htilde,J}=  \f{2^{(2\D+d/2+J)}}{(2\pi)^{d}}  \frac{\G(\tfrac{\htilde+J+2\D-d}{2}) \G(\tfrac{h+J+2\D-d}{2})  }{ \G(\tfrac{\htilde+J-2\D+d}{2}) \G(\tfrac{h+J-2\D+d}{2}) }  \,.
\ee
For $\cE=\mathbb{I}$, with $\L_{\mathbb{I}}(h,J)=1$, \eqref{eq:4ptCPW} gives the expansion of the inverse metric; a similar expansion holds for the metric itself, with $G$ replaced by $G^{-1}$ and $\D$ by $\wtD$.
For symmetric bilocal functions,\footnote{The corresponding space $\cV_\D^{\rm symm}$ is defined as before, except that the metric is also symmetrized: $g^{\rm symm}_{x_1x_2;x_3x_4 }=\f12 (G^{-1}(x_1,x_3)G^{-1}(x_2,x_4)+G^{-1}(x_1,x_4)G^{-1}(x_2,x_3))$.} the completeness relation has the same form, but only even spins contribute:
\be \label{eq:res-id-symm}
\mathbb{I}_{\rm symm}(x_1,x_2,x_3,x_4) =  \sum_{J\in \mathbb{N}_0^{\text{even}}}  \int_{\f{d}{2}}^{\f{d}{2}+\im\infty}  \f{{\rm d}h}{2\pi\im} \r(h,J) \, \cN^{\D}_{h,J}  \cN^{\wtD}_{\htilde,J} \, \Psi_{h,J}^{\D,\D,\wtD,\wtD}(x_1,x_2,x_3,x_4)  \,,
\ee
with $\mathbb{I}_{\rm symm}(x_1,x_2,x_3,x_4) =  \f12\left( \d(x_1-x_3)\d(x_2-x_4) + \d(x_1-x_4)\d(x_2-x_3) \right)$.

%\paragraph{Non-normalizable contributions and OPE.}
In practical applications, some of the hypotheses above can be violated, typically in one of two ways. First, a four-point kernel $\cE$ with the correct conformal transformation properties might not be an endomorphism of $\cV_{\D}$ (or a map $\cV_{\wtD}\to \cV_{\D}$), because its action on an element of $\cV_{\D}$ (or $\cV_{\wtD}$) is not square integrable with respect to \eqref{eq:scalar-prod}. Second, the dimension of the scalar field might lie outside the range $(d/4,3d/4)$, as for the standard free theory (or the critical $O(N)$ model at large $N$), with $\D=d/2-1<d/4$ for $d<4$.
In both cases the conformal partial wave machinery can still be used, provided one deforms the contour of integration over $h$, or isolates the non-normalizable contributions of the four-point kernel \cite{Simmons-Duffin:2017nub}. We discuss here only the first case; for the second, see \cite{Benedetti:2021wzt}.

The typical example of a four-point kernel that is not an endomorphism is a physical four-point function of a scalar field $\vph$ whose $s$-channel OPE contains operators of dimension smaller than $d/2$.
The identity operator is one of them and it is always present, hence we always need to subtract the contribution that is disconnected in the $s$-channel, $G(x_1,x_2)G(x_3,x_4)$, before applying the expansion \eqref{eq:4ptCPW}.\footnote{Convoluting $G(x_1,x_2)G(x_3,x_4)$ with $f(x_3,x_4)\in\cV_{\D}$, we obtain a function proportional to $G(x_1,x_2)$, which is not square integrable with respect to \eqref{eq:scalar-prod}, and therefore not in $\cV_{\D}$, regardless of whether the proportionality constant is finite.} Similarly, if $\D<d/2$ and the three-point function of $\vph$ with itself does not vanish, we need to subtract the $s$-channel one-particle reducible contribution.
Interestingly, these are the same terms that are subtracted in the definition of the forward four-point function \eqref{eq:4pt-fwd}, which appears naturally in the 2PI formalism.
Since in the conformal limit the Bethe--Salpeter kernel, being amputated on the right, is an endomorphism of $\cV_\D$ (or $\cV_\D^{\rm symm}$), we recognize in \eqref{eq:4pt-fwd-ladder} an expression of the type appearing on the left-hand side of \eqref{eq:4ptCPW}.
We can thus apply to $\cF$ the expansion in the last line of \eqref{eq:4ptCPW} and, pushing the integration contour to the right, reduce the integral to a sum over the residues at the poles of the integrand, which are now the solutions of $k(h,J)=1$:
\be \label{eq:cF-CPW}
\cF(x_1,x_2,x_3,x_4)
=  \sum_{J\in \mathbb{N}_0}  \int_{\f{d}{2}-\im\infty}^{\f{d}{2}+\im\infty}  \f{{\rm d}h}{2\pi\im} \f{\mu_\D(h,J)}{1-k(h,J)} \, \cG_{h,J}^{\D,\D,\D,\D}(x_1,x_2,x_3,x_4)
=  \sum_{m,J} c_{m,J}^2  \; \cG^{\D,\D,\D,\D}_{h_{m,J},J}(x_1,x_2,x_3,x_4) \,,
\ee
where
\be
\mu_\D(h,J) =  \left(-\tfrac{1}{2}\right)^J \r(h,J)\, \cN^{\D}_{h,J}  \cN^{\D}_{\htilde,J} \, S_{\htilde,J} \,.
\ee
In the last expression of \eqref{eq:cF-CPW}, the dimensions $h_{m,J}$ of the spin-$J$ operators are the poles of $(1-k(h,J))^{-1}$, and the squared OPE coefficients are the residues:
\begin{equation}\label{eq:OPE coef}
c_{m,J}^2=- \text{Res}\left[\frac{\mu_{\Delta}(h ,J)}{1-k(h,J)}\right]_{h=h_{m,J} }
=\frac{\mu_{\Delta}(h_{m,J},J)}{ k'( h_{m,J},J) }  \;.
\end{equation}
This reproduces the $s$-channel OPE of the four-point function, provided no other physical operator has dimension smaller than $d/2$. If other primaries have dimension smaller than $d/2$, then on the right of the principal series we pick the poles of their shadows; this must be corrected by deforming the contour in the conformal block representation so as to keep only the physical poles, or equivalently, because of \eqref{eq:CPW-block}, by adding the appropriate $\Psi$ contributions to the expansion:
\be \label{eq:cF-extra}
\begin{split}
\cF(x_1,x_2,x_3,x_4)
&=  \sum_{J\in \mathbb{N}_0}  \int_{\f{d}{2}}^{\f{d}{2}+\im\infty}  \f{{\rm d}h}{2\pi\im} \f{\r(h,J)}{1-k(h,J)}  \, \cN^{\D}_{h,J}  \cN^{\D}_{\htilde,J} \, \Psi_{h,J}^{\D,\D,\D,\D}(x_1,x_2,x_3,x_4) \\
&\quad - \sum_{i,J} {\rm Res}\left[  \f{\r(h,J) }{1-k(h,J)}  \, \cN^{\D}_{h,J}  \cN^{\D}_{\htilde,J} \, \Psi_{h,J}^{\D,\D,\D,\D}(x_1,x_2,x_3,x_4) \right]_{h=h_i(J)<d/2}\,,
\end{split}
\ee
where $h_i(J)$ are the physical solutions of $k(h,J)=1$ on the left of the principal series.
These isolated contributions are the exact analogue of the contributions subtracted from the four-point function in the definition of $\cF$: if such operators are present, we first subtract them from $\cF$, then decompose the subtracted $\cF$ by means of the resolution of the identity, and finally add them back as in \eqref{eq:cF-extra}.

\subsection{CFT data of the long-range tensor model}
\label{sec:OPE-CPW}

We now return to the long-range $O(N)^3$ model with quartic interactions.
Its spectrum of bilinear operators of arbitrary spin, their OPE coefficients, and some OPE coefficients of quartic operators have been computed in \cite{Benedetti:2019eyl,Benedetti:2019ikb,Benedetti:2020yvb}, by applying the conformal partial wave method outlined above to the Bethe--Salpeter kernel \eqref{eq:full-K}.
The eigenvalues of $K_2$ and $K_1$ are \cite{Gurau:2019qag}
\begin{equation}
k_2(h,J)=3 k_1(h,J)= - \f{3g^2}{(4\pi)^d}
 \frac{\Gamma(-\frac{d}{4}+\frac{h+J}{2})\Gamma(\frac{d}{4}-\frac{h-J}{2})}{\Gamma(\frac{3d}{4}-\frac{h-J}{2})\Gamma(\frac{d}{4}+\frac{h+J}{2})} \,.
\label{eq:k(h,J)}
\end{equation}
They are expressed in terms of the effective tetrahedral coupling $g= -\im \l_t\,  Z(\l_t)^2 $, which resums all the melonic two-point insertions. These are absent by construction in the 2PI effective action, but reappear when going on shell, i.e.\ when replacing $G$ by the solution of the SDE, $G_\star(x,y) =  Z(\l_t) C(x,y)$. Writing all quantities in terms of $g$, we can keep ignoring the melonic insertions and use the free propagator.

A striking feature of the kernel eigenvalues is that they are only sensitive to the ladder part of the kernel.
This might seem puzzling, as the diagrams with $\l_1$ or $\l_2$ vertices are necessary at the perturbative level: once $\l_1$ is expressed as a series in the renormalized coupling $g_1$ and in $g$, they cancel the UV divergences of the ladder diagrams \cite{Benedetti:2019eyl,Benedetti:2020yvb}.
Nevertheless, the resummed series, evaluated at the fixed point, where $g_1$ takes a specific $g$-dependent value, turns out to be expressible in terms of ladder diagrams only. This is because in the conformal limit the local part of the kernel has vanishing eigenvalues.\footnote{This is straightforward for ${\rm Re}(h)>d/2$, as \eqref{eq:3pt} is proportional to $|x_{34}|^{h-d/2}$ (recall that $\D=d/4$) and thus vanishes when acted upon by $\d(x_{34})$. The result is then extended by analytic continuation to the principal series and beyond.}

As explained above, the OPE spectrum and coefficients of the product of two fundamental fields are obtained from \eqref{eq:cF-CPW} by computing the poles and residues of the integrand; in the application to \eqref{eq:4pt-fwd-ladder-inv}, by symmetry only even spins contribute.
We concentrate on the part of $\cF$ proportional to $\hat{P}^{(2)}$, which has the index structure of the double-trace invariant and allows the study of the OPE of $\vph_{abc}(x)\vph_{abc}(y)$, involving only singlet operators. The part proportional to $\hat{P}^{(1)}$ is instead relevant for the OPE of $\hat{P}^{(1)}_{\mba\mbb; \mba'\mbb'} \vph_{\mba'}(x)\vph_{\mbb'}(y)$, which contains operators in the symmetric traceless matrix representation of one of the $O(N)$ factors and singlets of the other two.
As $K_1$ and $K_2$ are simply related by the mapping $g^2\to3g^2$, we only consider the spectrum of singlet operators.

At small $g$, the equation $k_2(h,J)=1$ has two types of solutions \cite{Benedetti:2019ikb}. The first type,
\begin{equation} \label{eq:h_pm}
h_{\pm} = \frac{d}{2} \pm  \frac{2}{ (4\pi)^{d/2} \Gamma(d/2)} \sqrt{ 3g^2  } + {\cal O}(g^3) \, ,
\end{equation}
only exists for spin $J=0$, and it is real (at all orders in $g$) only for real $g$, i.e.\ for purely imaginary tetrahedral coupling $\l_t$.
We recognize that $h_{\pm} =\f{d}{2}+\f12 \beta'_{g_2}( g_{2\pm})$, which is the expected dimension of the composite operator $\vph_{abc} \vph_{abc}$ at large $N$, i.e.\ half the dimension of $(\vph_{abc} \vph_{abc})^2$.
Since $h_-<d/2$, at the two fixed points with $g_2=g_{2-}$ (both UV fixed points from the point of view of the double-trace perturbation) we need to deform the contour of the conformal partial wave representation, so as to pick $h_-$ rather than its shadow $h_+$; on the contrary, at the two fixed points with $g_2=g_{2+}$  (both IR fixed points from the point of view of the double-trace perturbation) no deformation is needed. That the dimensions at the UV and IR fixed points are related by $h_{-}=d-h_{+}$ is expected on general grounds for large-$N$ flows triggered by double-trace deformations \cite{Gubser:2002vv}, as explained before.
The second type of solution,
\begin{equation} \label{eq:h_mJ}
 h_{m,J} = \frac{d}{2} + J + 2m +  \frac{
     \Gamma(m + J)  \Gamma(m+1 - \frac{d}{2}) \sin\left(\frac{\pi d}{2} \right)  }{ \Gamma(\frac{d}{2} + J + m ) \Gamma(m+1) \; (4\pi)^d  \pi }\, 6g^2  +
     {\cal O}(g^4) \, ,
\end{equation}
with $m,J \in \mathbb{N}_0$ not both zero, exists for both $J=0$ and $J>0$, and it is real (at all orders in $g$) for both real and purely imaginary tetrahedral coupling.
In the free limit $g=0$, we recover the classical dimensions $\frac{d}{2}+J+2m$ of the primary bilinear operators of spin $J$, schematically of the form
$\vph_{abc}\, \partial_{\mu_1}\cdots \partial_{\mu_J} (\partial^2)^{m}\vph_{abc}$.

For $g$ real and small enough, the solutions \eqref{eq:h_pm} and \eqref{eq:h_mJ} are all real and above the unitarity bounds (e.g.\ \cite{Poland:2018epd})
\be \label{eq:unit_bounds}
h_{\pm}, h_{m,0} \geq \f{d}{2}-1\,, \qquad h_{m,J} \geq d+J-2 \,,
\ee
and the associated OPE coefficients are also real \cite{Benedetti:2019ikb}.
Therefore, despite the imaginary coupling and the unbounded potential, for which we expect the full model to be non-unitary, at large $N$ and small $g$ the model is actually unitary. The non-unitarity of the full model manifests itself in the form of complex operator dimensions, with imaginary parts suppressed at large $N$, $h\simeq \a_0 + \im \a_1/\sqrt{N} +\mathcal{O}(1/N)$, or by violations of the bounds \eqref{eq:unit_bounds}, which can occur at large $g$.

\begin{figure}[hbt]
\centering
\includegraphics[width=0.4\textwidth]{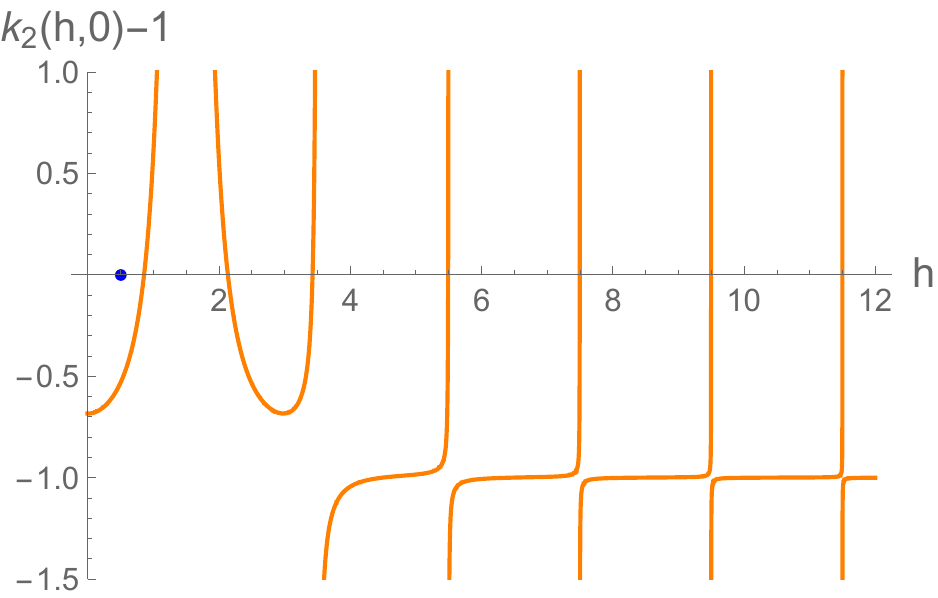}
\hspace{0.03\textwidth}
\includegraphics[width=0.4\textwidth]{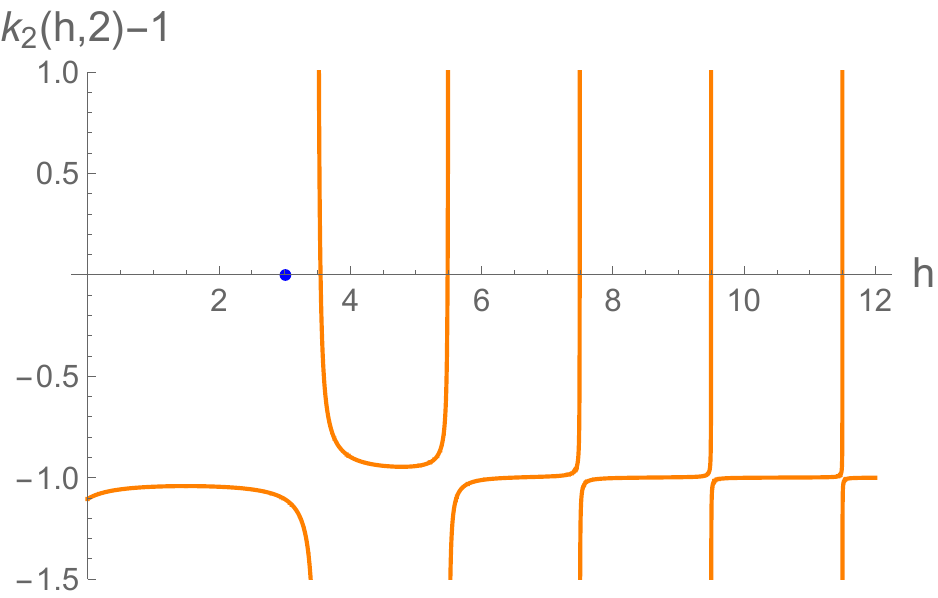}
 \caption{Plots of $k_2(h,0)-1$ (left) and $k_2(h,2)-1$ (right) for $d=3$ and $g=7$.
 The zeros on the left panel correspond (from left to right) to $h_{-}$, $h_{+}$, and $h_{1,0}$ to $h_{5,0}$, while on the right panel they correspond to $h_{0,2}$ to $h_{4,2}$. The blue dot marks the lower bound from unitarity.} \label{fig:BSeq-sol}
\end{figure}

An important advantage of having an exact expression of the Bethe--Salpeter kernel at large $N$ is that we do not need to restrict to infinitesimal $g$: we can find numerical solutions also at finite coupling. They can be visualized by plotting $k_2(h,J)-1$ at various values of $d$ and $J$, and looking at its zeros, as in Fig.~\ref{fig:BSeq-sol}. As expected, there is no solution corresponding to a local energy-momentum tensor, which would have $J=2$ and $h=d$.

%%%%%%%%%%%%%%%%%%%%%%%%%%%%%%%%%%%%%%%%%%%%%%%%%%%%%%%%
\section{Oddities of the large-\texorpdfstring{$N$}{N} limit}
\label{sec:oddities}
%%%%%%%%%%%%%%%%%%%%%%%%%%%%%%%%%%%%%%%%%%%%%%%%%%%%%%%%

We conclude by reviewing some cases in which the strict large-$N$ limit gives results that are either inconsistent or in contradiction with general expectations. They serve as cautionary tales on the need to go beyond the leading order of the $1/N$ expansion.

\subsection{Accidental unitarity}
\label{sec:unitarity}

A first example is the one we have just encountered: the $O(N)^3$ model with purely imaginary tetrahedral coupling satisfies all the unitarity constraints at large $N$. This is very surprising for a model with complex coupling, as Feynman diagrams with an odd number of tetrahedral vertices should lead to complex critical exponents and OPE coefficients. However, only diagrams with an even number of tetrahedral vertices survive in the melonic limit, hence everything is real, and by chance it even satisfies the unitarity bounds. This is accidental: as soon as $1/N$ corrections are included, diagrams with an odd number of vertices contribute, and the theory becomes complex \cite{Benedetti:2020sye}, hence non-unitary.

\subsection{Lines of fixed points}
\label{sec:lines}

We have seen that the long-range $O(N)^3$ model at large $N$ has four lines of fixed points parameterized by $g$ (Fig.~\ref{fig:trajectory}). This is not the only model displaying lines of fixed points at large $N$; a much simpler example is the vector $\vph^6$ model in $d=3$, with action
\be \label{eq:vec-phi6}
S [\vph]=   \int \rmd^3 x \left[ \f12 \p_\m \vph_a \p_\m\vph_a  +\f{\l_2}{2} (\vph_a\vph_a)
+\f{\l_4}{4 N} (\vph_a\vph_a)^2 +\f{\l_6}{6 N^2} (\vph_a\vph_a)^3 \right] \;.
\ee
In perturbation theory at large $N$, the beta function of the sextic coupling vanishes at leading order, $\beta_{\l_6}=0$. Therefore, setting the renormalized $\l_2$ and $\l_4$ to zero, one seems to find a line of CFTs parameterized by $\l_6$.
This is a rather exotic result, as in the absence of a symmetry protecting an operator we expect all couplings to be renormalized and to flow. Indeed, the property does not survive $1/N$ corrections: in $d=3-\eps$ one finds \cite{Pisarski:1982vz,Osborn:2017ucf}
\be
\beta_{\l_6}= - 2 \eps \l_6  +\f{1}{N} \left( \f{3 \l_6^2}{2\pi^2}- \f{ \l_6^3}{128 \pi^2}\right) + O(1/N^2) \, .
\ee
At $\eps=0$ the line of fixed points collapses to a trivial IR fixed point at $\l_6=0$ and a nontrivial UV fixed point at $\l_6^\star = 192$: the line of fixed points found at large $N$ in $d=3$ is a mirage. It can however be extended to $\eps>0$, if the parameter $\a\equiv \eps N$ is kept small but finite \cite{Fleming:2020qqx}.

\subsection{Unstable conformal solutions of the Schwinger--Dyson equations}
\label{sec:unstable}

Sometimes the SDEs admit conformal solutions which are however unstable, a situation that may be described as a spontaneous breaking of conformal invariance.
To clarify the meaning of instability in this context, it is useful to compare it with a more familiar one. Consider a single scalar field in $d\geq 2$ with quartic interaction and $\mathbb{Z}_2$ invariance. By tuning the renormalized mass, the model goes through a phase transition, which can be seen from the effective potential $V(\phi)$, i.e.\ the 1PI effective action at constant field configuration: its stationary point $V'(\phi_\star)=0$ gives the one-point function, $\phi_\star=\la \varphi \ra$, while $V(\phi_\star)$ is the free energy in the absence of sources. At negative squared mass, the symmetric solution $\phi_\star =0$ becomes a local maximum of the potential, and nontrivial minima with lower free energy appear: the symmetric solution is unstable.
Similarly, in the cases discussed below the conformal solution of the SDE is not a local minimum of the free energy. We make no claim on the existence and properties of other solutions: whether such models admit a stable solution with spontaneously broken conformal invariance, or are fully unstable and pathological, is a hard and possibly model-dependent question.

\subsubsection{The Bardeen-Moshe-Bander phenomenon}
\label{sec:BMB}

Bardeen, Moshe and Bander (BMB) \cite{Bardeen:1983rv} (see also \cite{Amit:1984ri}) showed that, even ignoring the $1/N$ corrections, the large-$N$ beta function of the $\vph^6$ model does not vanish for $\l_6>(4\pi)^2$, where the effective potential for the composite field $\vph_a\vph_a$ develops an instability. The UV fixed point found at order $1/N$ lies inside this unstable region, so that even its existence is doubtful.

Starting from the partition function with action \eqref{eq:vec-phi6}, we introduce collective fields by a Faddeev-Popov-like trick, inserting in the functional integral the identity
\be
1 = \int [d \tG]\, \d\left( N \tG(x,y) -  \vph_a(x) \vph_a(y)\right)
 = \int  [d \tG] [d\tilde\Sigma] \, e^{-\f12\int_{x,y}\tilde\Sigma(x,y)\left( N \tG(x,y) -  \vph_a(x) \vph_a(y)\right)} \;.
\ee
This is a bilocal version of what we have done in Box~\ref{box:polynomial}.
Using the delta function to write the interaction in terms of $\tG$, and integrating out $\vph$, we obtain
\be\label{eq:Z-vec}
Z  = \int  [d \tG] [d\tilde\Sigma] \, e^{ - N\left\{ \f12 \Tr[\tilde\Sigma \tG]  + \f12 \Tr[\ln (-\p^2-\tilde\Sigma) ]
+ \int_x [\f{\l_2}{2} \tG(x,x)+\f{\l_4}{4 } \tG(x,x)^2 +\f{\l_6}{6 } \tG(x,x)^3] \right\} }
\equiv \int  [d \tG] [d\tilde\Sigma]  \, e^{ - N S_{\rm eff}[\tG,\tilde\Sigma] } \;.
\ee
The large-$N$ limit is the saddle-point approximation, with saddle point $G$, $\Sigma$ satisfying
\begin{align} \label{eq:SDE}
G^{-1}(x,y)  = -\p^2\d(x-y) -\Sigma(x,y) \;,\qquad
\Sigma(x,y) = - (\l_2 + \l_4 G(x,x) + \l_6 G(x,x)^2) \d(x-y) \;.
\end{align}
As the self-energy is ultralocal, it can be interpreted as minus a mass term, $G^{-1}(x,y)  = (-\p^2 +m^2)\d(x-y)$, with $m^2$ the renormalized mass, which can be set to zero by an appropriate choice of $\l_2$.
We define a mass parameter $\m$ by
\be
\l_2 = \m^2 -\l_4 G_0 - \l_6 G_0^2 \;,
\ee
where $G_0\equiv G_0(x,x)$, with $G_0^{-1}(x,y)  = -\p^2\d(x-y)$ the massless inverse propagator.
In general, $\m$ differs from the true mass $m$, because we subtracted the tadpoles with massless propagators.
The case $\m=0$ is an exception, and it corresponds to the massless solution with $m=0$. 
The crucial question is whether such a massless solution is a stable solution of the SDE.

With a sharp cutoff $\L$ on the momentum, the two-point function at coinciding points is
\be \label{eq:Gxx}
G(x,x) = \int_p \frac{1}{p^2+m^2} = \f{1}{2\pi^2} \left(  \L -m \arctan \left(\f{\L}{m}\right) \right)\;,
\ee
whose massless limit at finite $\L$ is $G_0=\L/(2\pi^2)$, and we define $G_m \equiv \lim_{\L\to\infty}\left(G(x,x)-G_0\right)=-m/(4\pi)$.
The effective four-point vertex at leading order is also divergent, and its renormalized version, $g_4 = \l_4 + 2\l_6  G_0$, can be set to zero by choosing $\l_4=-2\l_6  G_0$. In terms of $g_4$, we have $\l_2 = \m^2 - g_4 G_0 +\l_6 G_0^2$.
Using the field equation for $\tilde\Sigma$ to eliminate it from the effective action, and discarding an infinite constant, we obtain
\be \label{eq:S_G}
S_{\rm eff}[\tG] = \f12 \Tr\left[-\p_x^2 \tG(x,y)\right]  + \f12 \Tr\left[\ln \tG^{-1}\right ]
+ \int_x \left[\f{\l_2}{2} \tG(x,x)+\f{\l_4}{4 } \tG(x,x)^2 +\f{\l_6}{6 } \tG(x,x)^3\right]
\;,
\ee
which for $g_4=\m=0$ becomes
\be
S_{\rm eff}[\tG] = \f12 \Tr\left[-\p_x^2 \tG(x,y)\right]  + \f12 \Tr\left[\ln \tG^{-1}\right ]
+ \int_x \left[\f{\l_6 G_0^2}{2} \tG(x,x)  -\f{\l_6  G_0}{2 } \tG(x,x)^2 +\f{\l_6}{6 } \tG(x,x)^3\right] \;.
\ee
Going on shell, and using $G(x,x)=G_0+G_m + O(1/\L)$, we find
\be
S_{\rm eff}[G]/{\rm Vol} =\f12 \int_p \frac{p^2}{p^2+m^2} + \f12 \int_p \ln (p^2+m^2) +\f{\l_6}{6 } (G_0^3+G_m^3)
= f(\L,\l_6) + \f{m^3}{24\pi} \left( 1 -\f{\l_6}{(4\pi)^2}\right) + O(1/\L)\;,
\ee
where $f(\L,\l_6)$ is divergent but independent of $m$.
For $\l_6>(4\pi)^2$ the effective potential for $m$ changes sign, and $m=0$ becomes unstable.

To find the true vacuum, BMB reintroduced the subleading corrections in $1/\L$ from \eqref{eq:Gxx}, which turn out to be important, as the solution for $m$ is of order $\L$. To all orders in $\L$, we have
\be \label{eq:S_allorders}
\begin{split}
S_{\rm eff}[G]/{\rm Vol} =& f(\L,\l_6) + \f{1}{36 \pi^2} \left( 3 m^3 \arctan\left(\f{\L}{m}\right) +3\L^3 \log\left(1+\f{m^2}{\L^2}\right) -3 m^2 \L  \right)
 -\f{\l_6}{6 } \f{m^3}{(2\pi^2)^3} \left(\arctan \left(\f{\L}{m}\right) \right)^3 \\
=&  f(\L,\l_6) +\f{m^3}{24\pi} \left( 1 -\f{\l_6}{(4\pi)^2} \right) + \left(\f{\l_6}{8\pi^2}-1\right) \f{m^4}{8\pi^2 \L} + O(m^5/\L^2)\;.
\end{split}
\ee
Its stationarity condition with respect to the mass is
\be \label{eq:station}
\begin{split}
0=\f{\p}{\p m} S_{\rm eff}[G]/{\rm Vol} =& \frac{m^2 \left(\left(1+m^2/\Lambda^2\right) \arctan\left(\frac{\Lambda }{m}\right)-  m/\Lambda\right) \left(4 \pi^4-\lambda_6  \arctan\left(\frac{\Lambda }{m}\right)^2\right)}{16   \pi^6 \left(1+m^2/\Lambda^2\right)} 
\;,
\end{split}
\ee
which, besides $m=0$, admits for $\l_6>(4\pi)^2$ the nontrivial solution\footnote{BMB give the solution $\L \f{\pi }{2} \left( 1- \f{4\pi}{\sqrt{\l_6}} \right)$, which is the expansion of the solution in \eqref{eq:BMB-mass} for $4\pi/\sqrt{\l_6}$ close to one. It seems more natural to expand directly in $\l_6$ near $(4\pi)^2$.}
\be \label{eq:BMB-mass}
m = \f{ \L }{ \tan\left( \f{2\pi^2}{\sqrt{\l_6}} \right) } \simeq  \f{\L}{64 \pi} \left(\l_6-(4\pi)^2\right)\;.
\ee
While for generic $\l_6$ this solution is of order $\L$, it can be made small, and independent of the cutoff, by taking the scaling limit $\l_6=(4\pi)^2 + \bar{m}/\L$. 
This solution is stable for $\l_6>(4\pi)^2$, as can be verified by evaluating the second derivative of \eqref{eq:S_allorders} at the solution and expanding near $(4\pi)^2$:
\be
\f{\p^2}{\p m^2} S_{\rm eff}[G]/{\rm Vol} \simeq \f{\L}{32 (4\pi)^4} \left(\l_6-(4\pi)^2\right)^2 > 0\;.
\ee
Finally, choosing a UV scheme, the beta function for $\l_6>(4\pi)^2$ is obtained by demanding that the physical mass be independent of the cutoff:
\be
0= \L \p_{\L} m \simeq \f{\L}{64 \pi} \left(\l_6-(4\pi)^2\right) + \f{\L}{64 \pi} \b_{\l_6}\;,
\qquad \Rightarrow \qquad
\b_{\l_6} \simeq (4\pi)^2 - \l_6 \;.
\ee
We derived these results by the collective field method, but they can equally be obtained in the 2PI formalism: indeed, the 2PI effective action at $\phi=0$ (i.e.\ assuming no spontaneous breaking of the $O(N)$ symmetry) takes exactly the form \eqref{eq:S_G}.

The fate of the stable BMB solution at subleading orders in $1/N$ has been questioned in \cite{David:1984we,David:1985zz}, but to the best of our knowledge the question remains open (see however \cite{Litim:2017cnl,Kvedaraite:2025lgi,Yabunaka:2026lag}).

\subsubsection{CFTs with physical operators on the principal series}
\label{sec:principal}

We now come to another general situation in which the SDEs admit unstable conformal solutions, and where the CPWE  reviewed above plays an important role. Here, the large-$N$ limit is not inherent to the construction or to the argument, but it is essential in two respects: it provides examples in which the SDEs can be solved and the instability exhibited, and it leads to CFTs containing operators whose dimensions have real part equal to $d/2$, which is not expected at finite $N$, where such simple expressions for scaling dimensions are unlikely.
The precise statement is informally summarized as follows \cite{Benedetti:2021qyk}.

\begin{proposition}\label{claim1} Consider a Euclidean quantum field theory whose Schwinger--Dyson equations admit a conformal solution. If the OPE of two fundamental scalar fields includes the contribution of a primary operator $\cO_{h_\star}$ of dimension $h_\star=\f{d}{2}+\im  r_\star$, with nonvanishing $ r_\star\in\mathbb{R}$, then the conformal solution is unstable.
\end{proposition}

\begin{figure}[hbt]
\centering
\includegraphics[width=0.7\textwidth]{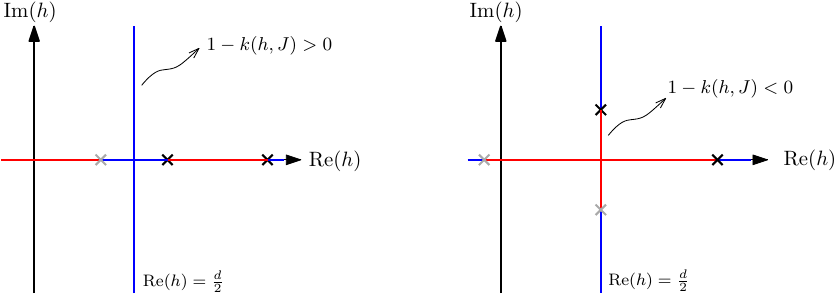}
 \caption{Some hypothetical solutions of $k(h,J)=1$ in the complex $h$ plane. Physical solutions are represented by black crosses, and their shadows by gray crosses. On the principal series (vertical line) and on the real line, the intervals with $1-k(h,J)>0$ are marked in blue, and those with $1-k(h,J)<0$ in red.
 On the left panel all solutions are real, while on the right panel the smallest physical one has merged with its shadow to form a complex pair, leading to a negative interval on the principal series. Sign changes can also occur at poles of $k(h,J)$, which are ignored here for simplicity.}
 \label{fig:merge-transition}
\end{figure}

The argument goes as follows.
In the 2PI formalism, the field equations of the effective action are the SDEs for the two-point function $G(x,y)$ of the fundamental fields $\phi(x)$, and the first main hypothesis is that they admit a conformal solution, $G_\star(x,y)\sim1/|x-y|^{2\D}$.
The 2PI effective action evaluated on shell is the free energy in the absence of sources, which we denote $\mathbf{F}$. To test the stability of the conformal solution, we expand the effective action to quadratic order in the fluctuations $\d G= G-G_\star$. Schematically,
\be
\G[G] \simeq \mathbf{F} + \f14\, \d G_{12} \cdot G_\star^{-1}{}_{11'} G_\star^{-1}{}_{22'}  (1-K[G_\star])_{1'2'34} \cdot \d G_{34}\,,
\ee
where $K[G_\star]$ is the Bethe--Salpeter kernel and the subscripts stand for the points $x_1$, $x_2$, etc.\ (and possibly indices), which are integrated over $\mathbb{R}^d$.
The fluctuations $\d G(x,y)$ form a Hilbert space of bilocal functions,\footnote{For a free theory, i.e.\ for $\G_2 [G]=0$, the part of $\G[G]$ quadratic in the fluctuations takes the form of the scalar product \eqref{eq:scalar-prod}, with $f_1$ and $f_2$ replaced by $\d G$. Therefore, we naturally have $\d G\in \mathcal{V}_\D$, and this property is promoted to the interacting theory.} for which, as reviewed in Section~\ref{sec:CPW}, a complete orthonormal basis is given by the conformal three-point structures $\Braket{\phi(x) \phi(y) \cO_{h}^{\m_1\cdots \m_J}(z)}_{\rm cs}$ with $h$ on the principal series, $h=\f{d}{2}+\im r$. These are also eigenfunctions of the Bethe--Salpeter kernel, with eigenvalues $k(h,J)$.
In this basis we can write
\be \label{eq:Gamma-quadr-sketch}
\G[G] - \mathbf{F} \simeq   \, \f18  \sum_{J\in \mathbb{N}_0}   \int_{\frac{d}{2}-\im\infty}^{\frac{d}{2}+\im\infty} \frac{{\rm d}h}{2\pi \im}
   \, \r(h,J)\, (1-k(h,J))    \int \dd  z \, \overline{F}_{h}^{\m_1\cdots \m_{J}}(z)  F_{h}^{\m_1\cdots \m_{J}}(z)  \,,
\ee
where $F_{h}^{\m_1\cdots \m_{J}}(z)$ are the coefficients of the expansion of $\d G$ on the basis:
\be  \label{eq:f-transform-real}
\d G(x_1,x_2) = \f12 \sum_{J\in \mathbb{N}_0}  \int \dd  z \int_{\cP}
  \f{{\rm d}h}{2\pi\im}\, \r(h,J)\, \cN^{\D}_{h,J}  \Braket{\phi(x_1) \phi(x_2) \cO_{h}^{\m_1\cdots \m_J}(z)}_{\rm cs} F_{h}^{\m_1\cdots \m_{J}}(z) \,.
\ee
The eigenvalues of the Bethe--Salpeter kernel enter also the conformal partial wave expansion of the four-point function, which is essentially the inverse of the Hessian of $\G[G]$, and the equation $k(h,J)=1$ determines the poles leading to the OPE.
The second main hypothesis of the claim is that, for some $J$, the equation $k(h,J)=1$ has a simple root $h_\star$ on the principal series. If $r_\star\neq 0$, then the integrand in \eqref{eq:Gamma-quadr-sketch} is negative for ${\rm Im}(h)$ either just above or just below $r_\star$, and there is an instability (Fig.~\ref{fig:merge-transition}).
For example, if $1-k(h,J)<0$ for ${\rm Im}(h)< r_\star$, choosing $F_{h}^{\m_1\cdots \m_{J}}(z)$ such that the integral of its squared modulus over $z$ is peaked around $h_\star-\im \eps$, for some $\eps>0$, leads to a negative quadratic fluctuation of the effective action.

%This and the previous steps rely heavily on the work of Dobrev et al.\ \cite{Dobrev:1976vr,Dobrev:1975ru,Dobrev:1977qv} and on the more recent literature on conformal partial waves \cite{Simmons-Duffin:2017nub,Liu:2018jhs,Karateev:2018oml}.
%

Examples of theories that satisfy the hypotheses of Proposition~\ref{claim1} are reviewed in \cite{Benedetti:2021qyk}, and they are all large-$N$ theories: tensor models like the $O(N)^3$ model reviewed here, with tetrahedron coupling, the Amit-Roginsky model \cite{Amit:1979ev,Benedetti:2020iku}, tensor or SYK-like fermionic models \cite{Kim:2019upg}, and fishnet (matrix) models \cite{Kazakov:2018qbr}.

\subsection{Violations of the Coleman-Mermin-Wagner-Hohenberg theorem}
\label{sec:MW}

The Coleman-Mermin-Wagner-Hohenberg (CMWH) theorem \cite{Mermin:1966fe,Hohenberg:1967zz,Coleman:1973ci} states that in a classical statistical model with only short-range interactions continuous symmetries cannot be spontaneously broken at finite temperature in $d\leq 2$ dimensions.
Consider a theory with a continuous global symmetry, and a set of covariant operators $\cO_A$ whose expectation values vanish by symmetry, but whose two-point functions $\la \cO_A(x) \cO_B(0) \ra$ can be nonzero, because of the existence of an invariant tensor $C_{AB}$. By cluster decomposition, if the symmetry is not broken by the vacuum (i.e.\ if the one-point functions vanish), then
\be
\lim_{|x|\to\infty}  \la \cO_A(x) \cO_B(0) \ra = \la \cO_A\ra \la \cO_B \ra = 0\;.
\ee
Conversely, if the limit is nonzero, it means that the symmetry is spontaneously broken, with $\la \cO_A\ra = \r_A\neq 0$. In that case, by Goldstone's theorem there must be massless modes associated to the broken symmetries. In the deep infrared only these are relevant, so it makes sense to freeze all the other (massive) modes and consider only the massless fluctuations around the vacuum. In $d>2$ these lead to
\be
\la \cO_A(x) \cO_B(0) \ra \underset{|x|\to\infty}{\simeq}  \r_A \r_B + \f{C_{AB}}{|x|^{d-2}}\;,
\ee
consistently with the symmetry breaking picture, the constant term coming from the disconnected contribution.
In $d=2$, however, we obtain
\be \label{eq:2pt-log}
\la \cO_A(x) \cO_B(0) \ra \underset{|x|\to\infty}{\simeq}  \r_A \r_B  + C_{AB} \ln|x|\;,
\ee
and since the logarithm diverges at large distances, the expansion breaks down: the massless modes fluctuate wildly at large distances and cannot be treated perturbatively. Their nonperturbative treatment generally leads to symmetry restoration; this happens, for example, if \eqref{eq:2pt-log} is actually the first-order expansion in $\a$ of $|x|^{-\a} = e^{-\a \ln |x|}$, in which case the perturbative expansion gives a misleading result, while the nonperturbative behavior is in agreement with the CMWH theorem.

At large $N$, however, the symmetry can appear to be spontaneously broken in $d=2$.
In the chiral version of the Gross-Neveu model \cite{Gross:1974jv}, the discrete chiral symmetry is enhanced to a global $U(1)$ symmetry, which seems to be broken at large $N$ by the spontaneously generated mass. Witten showed that this impression follows from the incorrect assumption that the chiral angle has a well-defined expectation value in the broken vacuum \cite{Witten:1978qu}. He found that the relevant two-point function decays as $|x|^{-1/N}$, which explains why one finds a nonzero constant in the limit $N \to \infty$, while the CMWH theorem is obeyed at any finite $N$. In particular, the $U(1)$ chiral symmetry is preserved, and although the theory has an infrared massless mode (the so-called $\theta$ particle), it is not a Goldstone boson.
A similar phenomenon occurs in the tensorial version of the Gross-Neveu model with $U(N)^3$ symmetry \cite{Benedetti:2017fmp}, where the pillow interaction seems to lead to the spontaneous breaking of one of the $U(N)$ factors; in this case, however, an analysis along the lines of \cite{Witten:1978qu} is harder, due to the non-abelian nature of the group.

%%%%%%%%%%%%%%%%%%%%%%%%%%%%%%%%%%%%%%%%%%%%%%%%%%%%%%%%
\section{Conclusions}
\label{sec:conclusions}
%%%%%%%%%%%%%%%%%%%%%%%%%%%%%%%%%%%%%%%%%%%%%%%%%%%%%%%%

We have reviewed the large-$N$ limit of scalar quartic field theories through the lens of combinatorial, functional and conformal methods. The combinatorics of index contractions selects cactus diagrams for vector models, planar diagrams for matrix models and melonic diagrams for tensor models. Vector models are solved by the intermediate-field method, which turns the large-$N$ limit into a saddle-point approximation. The 2PI effective action, together with the Bethe--Salpeter equation, treats vectors and tensors on the same footing; for tensors it yields a closed-form leading-order effective action that, unlike the one for the vector case, is bilocal, and exact beta functions for the couplings. In the long-range $O(N)^3$ model the tetrahedron coupling is exactly marginal, and the combination of large $N$ and small marginal coupling gives control over fixed points in any $d<4$. Finally, the conformal partial wave expansion converts the knowledge of the Bethe--Salpeter kernel, available at large $N$, into CFT data (dimensions and OPE coefficients of bilinear operators at all spins) even at finite coupling.

The last part of the review emphasized that strict large-$N$ results must be handled with care. Unitarity of the melonic CFT data, lines of fixed points, conformal solutions of the SDE and apparent symmetry breaking in two dimensions can each be an artifact of the leading order, and are modified, or shown to be unstable, once $1/N$ effects or the stability of the solution are taken into account.

Many topics related to large-$N$ quantum field theory have been left out of this review, most notably gauge theories, fermionic models (besides a few excursions), instantons, and holography.
Even within the selected topics, this is far from a comprehensive review, having left out in particular many model-specific developments, the analysis of subleading corrections in $1/N$, and the large-$N$ treatment of the functional renormalization group equations.
Nevertheless, we hope that the unified presentation of combinatorial, functional and conformal methods will help to make the large-$N$ toolbox more accessible.

%%%%%%%%%%%%%%%%%%%%%%%%%%%%%%%%%%%%%%%%%%%%%%%%%%%%%%%%
\section*{Acknowledgments}

This review is based on a series of lectures that I gave at the 55th Heidelberg Physics Graduate Days, in Heidelberg, October 2025.
I thank Astrid Eichhorn for inviting me to give such lectures and to write this review as a chapter for the book project ``Comprehensive Quantum Physics" by Elsevier.
I also thank my collaborators over the years, who helped shape my understanding of this subject; in particular I thank Razvan Gurau, Sabine Harribey, Kenta Suzuki, Davide Lettera, Nicolas Delporte and Sylvain Carrozza.
I acknowledge use of AI tools in helping to reformat my lecture notes and draw some of the figures.

%%%%%%%%%%%%%%%%%%%%%%%%%%%%%%%%%%%%%%%%%%%%%%%%%%%%%%%%

%\bibliographystyle{JHEP}
%\bibliography{Refs,Refs-LR}

%%%%%%%%%%%%%%%%%%%%%%%%%%%%%%%%%%%%%%%%%%%%%%%%%%%%%%%%

\providecommand{\href}[2]{#2}\begingroup\raggedright\endgroup

\end{document}